\documentclass[11pt,a4paper]{article}
\usepackage{jheppub}
\usepackage[T1]{fontenc}
\usepackage[utf8]{inputenc}
\usepackage{lmodern,booktabs,longtable,array,tabularx,microtype,xcolor,enumitem,placeins}
\usepackage{amsfonts,slashed}
\providecommand{\doi}[1]{\href{https://doi.org/#1}{#1}}
\newcolumntype{Y}{>{\raggedright\arraybackslash}X}
\newcommand{\eps}{\varepsilon}
\newcommand{\dd}{\mathrm{d}}

\newcommand{\GeV}{\,\mathrm{GeV}}
\newcommand{\MeV}{\,\mathrm{MeV}}
\newcommand{\keV}{\,\mathrm{keV}}
\newcommand{\eV}{\,\mathrm{eV}}
\newcommand{\Tr}{\operatorname{Tr}}
\newcommand{\Br}{\operatorname{Br}}
\newcommand{\Neff}{N_{\mathrm{eff}}}

\newcommand{\lesson}[2]{\par\medskip\noindent\textbf{#1.} #2\par\medskip}
\newcommand{\originalfig}[4]{\begin{figure}[tbp]\centering\includegraphics[width=#2\textwidth]{#1}\caption{#3}\label{fig:#4}\end{figure}}
\newcommand{\sourcefig}[4]{\begin{figure}[tbp]\centering\includegraphics[width=#2\textwidth]{#1}\caption{#3}\label{fig:#4}\end{figure}}
\setlist[itemize]{topsep=4pt,itemsep=2pt,leftmargin=1.6em}
\setlist[enumerate]{topsep=4pt,itemsep=2pt,leftmargin=1.8em}
\hypersetup{pdftitle={Millicharged particles: a pedagogical review},pdfauthor={Fayez Abu-Ajamieh},pdfsubject={Theory, searches, astrophysics, cosmology, and future prospects}}
\title{Millicharged particles:\\a review of theory, searches,\\cosmology, and future prospects}

\author[a]{Fayez Abu-Ajamieh,}
\author[b]{Iyad Mahmoud}

\affiliation[a]{Formerly at the Indian Institute of Science, Bangalore, India}
\affiliation[b]{Amman, Jordan}

\emailAdd{fayezabuajamieh@gmail.com}
\emailAdd{iyad\_ma@yahoo.com}

\preprint{Review manuscript v1.1 --- updated 23 November 2026}
\abstract{Particles carrying an electric charge much smaller than the electron charge provide a simple, experimentally distinctive window on physics beyond the Standard Model. Their study connects gauge symmetry and charge quantization with accelerator physics, condensed-matter response, stellar evolution, the early Universe, and precision electromagnetic measurements. This review develops these connections for readers entering the field. We explain the origin of millicharges, distinguish genuine long-range electric charge from interactions mediated by a massive dark photon, derive the principal production and scattering mechanisms, and describe how actual detectors convert these interactions into observables. We survey laboratory searches, stellar and supernova bounds, cosmological production and thermal-history constraints, dark-matter searches, and proposed future experiments. Particular attention is given to the assumptions behind exclusion curves, propagation and screening effects, dark-sector abundance, and the difference between observed limits and projected reach. Worked examples, comparison tables, analytic illustrations, and attributed published figures accompany the discussion.}
\begin{document}
\maketitle
\section{Orientation: what is a millicharged particle?}\label{sec:orientation}
\subsection{A small charge is a physical possibility, not a decimal prediction}
A millicharged particle (mCP) is a hypothetical freely propagating particle whose electric charge is small compared with the magnitude of the electron charge. We write
\begin{equation}
 q_\chi=\eps e,\qquad e>0,\qquad |\eps|\ll1.\label{eq:definition}
\end{equation}
The electron has charge $-e$. The word ``milli'' does not require $\eps=10^{-3}$: the literature includes charges many orders of magnitude smaller. ``Minicharged'' is often used with the same meaning. Most exclusion plots show $|\eps|$, because pair production and ordinary scattering depend on even powers of the charge. Its sign matters for capture, binding to nuclei, and motion in an electric field.

There is no experimental discovery of an elementary mCP established by the searches discussed here. The purpose of a search is to determine which combinations of mass, charge, and other properties remain possible. The classic synthesis by Davidson, Hannestad, and Raffelt provides a useful historical starting point; modern accelerator reviews and dark-sector surveys describe the subsequent expansion of experimental approaches \cite{ahep-ph0001179,a2307.07855,a2011.02157}. Their exclusion plots belong to the assumptions and dates of those analyses. They are not timeless statements that every model below a particular mass is excluded.

The object of interest is different from a quark. Quarks have fractional electric charges, but confinement prevents an isolated low-energy quark from traversing a detector as a free particle. It is also different from a fractionally charged quasiparticle in a material: a quasiparticle is a collective excitation of a particular many-body system, not a new asymptotic particle of vacuum quantum field theory. Searches for free charges such as $e/3$ overlap experimentally with mCP searches but need not probe the same theoretical regime. Recent work emphasizes the relation between such particles and the global form of the Standard Model gauge group \cite{a2406.17850}.

\subsection{Why study them?}
The first motivation is structural. Two Abelian gauge fields permit a dimension-four kinetic-mixing operator. This coupling can exist even when no familiar particle is charged under the second gauge group. When appropriate massless gauge fields and hidden charged matter are present, it produces an effective small electric charge. Holdom's analysis makes this mechanism especially economical \cite{Holdom1986}. A discovery would therefore reveal more than an unusually weak interaction: it could identify another gauge sector.

A second motivation is empirical. Gravitational evidence for dark matter motivates particles outside the Standard Model, but does not specify their electric charge to be mathematically zero. A small charged component is possible in some models even when a dominant charged component is strongly constrained. Conversely, an accelerator-produced mCP need not constitute any appreciable dark matter. A collider experiment manufactures its own particles; it does not wait for a Galactic population.

A third motivation is experimental accessibility. Electromagnetism is extraordinarily well understood, and its interactions leave several qualitatively different signatures. A fast mCP can make sparse ionization deposits. A slowly moving population can be deflected or accumulated by electric fields. A sufficiently light species can be produced in a plasma, and an ultralight bosonic field can act collectively. The same charge enters all these effects, but their source populations and response functions differ.

A fourth motivation is methodological. mCP phenomenology is a particularly instructive example of why a two-parameter plot can conceal a many-parameter problem. It connects particle production, transport, detector thresholds, and astrophysical modeling. Understanding where a limit comes from is often more useful than memorizing its numerical value.

\subsection{The three questions behind every search}
The basic experimental questions are: where do the particles come from, how do they reach the detector, and what do they do there? For a dilute flux, a schematic event count is
\begin{equation}
 N_{\rm sig}=\int \dd E\,\dd\Omega\,\dd t\;
 \Phi_\chi(E,\Omega,t)\,A_\perp(\Omega)\,
 P_{\rm transport}\,P_{\rm signal}\,\eta_{\rm selection}.\label{eq:masterflux}
\end{equation}
Here $\Phi_\chi$ is differential in energy, solid angle, area, and time; $A_\perp$ is the projected detector area; and the probabilities account for propagation and detection. If the flux has already been evaluated at the detector, transport must not be applied again. If it is integrated over time, another exposure-time factor must not be inserted. These conventions sound mundane, but mistakes in them can shift a claimed sensitivity by orders of magnitude.

For a beam source, production often scales as $\eps^2$. A single rare detector scatter adds another $\eps^2$, yielding $N_{\rm sig}\propto\eps^4$. Requiring two rare scatters can produce $\eps^6$. In contrast, a missing-energy experiment observes the recoiling ordinary particle, so the leading signal rate can scale as $\eps^2$. For halo dark matter, the flux depends on the local density rather than on accelerator production. There is consequently no universal rule that all mCP signals scale with the fourth power of charge.

\begin{table}[tbp]\centering\small
\begin{tabularx}{\textwidth}{lYYY}\toprule
Source & What fixes the incident population? & Typical observable & Main additional assumption\\\midrule
Accelerator & Beam energy, luminosity or proton/electron exposure & Sparse hits or missing momentum & Production and detector response\\
Reactor & Photon and nuclear-transition spectrum & Few-electron ionization & Reactor emission and transport\\
Atmosphere & Cosmic-ray collisions and showers & One or several recoils & Hadronic production and overburden\\
Star & Temperature and plasma response & Changed evolution or luminosity & Stellar structure and free escape\\
Dark matter & Cosmological abundance and local phase space & Recoils, currents, capture & Density, velocity, and survival\\
Strong field & Field invariants, duration, geometry & Pair current or field discharge & Validity of background-field treatment\\\bottomrule
\end{tabularx}
\caption{Sources and observables. These categories organize assumptions; they are not disjoint regions of mass.}\label{tab:sources}
\end{table}

\subsection{Scope, conventions, and reading routes}
The default benchmark in this review is a stable, pointlike Dirac fermion with mass $m_\chi$ and charge $\eps e$, whose relevant low-energy interactions are electromagnetic. Whenever we discuss additional dark forces, a nonzero mediator mass, scalar or vector spin, a specified dark-matter fraction, or a nonstandard thermal history, we say so. Stability here means stability on the timescale of the process under consideration. Charge conservation guarantees the stability of the lightest state carrying a conserved charge only if no lighter allowed collection of particles carries the same total charge.

The first six sections provide foundations. Readers interested mainly in experiments can then proceed to sections~\ref{sec:production}--\ref{sec:precision}; those interested in cosmology should read sections~\ref{sec:stars}--\ref{sec:ultralight}. Section~\ref{sec:future} compares future opportunities, section~\ref{sec:inference} explains how to combine or reinterpret results, and section~\ref{sec:swampland} treats conditional quantum-gravity constraints. The appendices supply derivations, worked examples, a glossary, a reading guide, and figure provenance.

We use natural units $\hbar=c=k_B=1$ unless restoring units helps interpretation, and rationalized electromagnetic conventions $\alpha=e^2/(4\pi)$. The symbol $\eps$ denotes electric charge fraction; $\kappa$ denotes gauge kinetic mixing; $\epsilon_{\rm med}$ denotes a dielectric function; and $\eta$ denotes a detection efficiency. This separation avoids a common ambiguity in the literature, where the same epsilon is used for all four. Cosmological $M_{\rm Pl}=G^{-1/2}$ is the unreduced Planck mass when it appears in $H=1.66\sqrt{g_*}T^2/M_{\rm Pl}$.

\section{The minimum theoretical toolkit}\label{sec:toolkit}
\subsection{From charge to an interaction vertex}
A free Dirac field has Lagrangian $\bar\chi(i\gamma^\mu\partial_\mu-m_\chi)\chi$. Local electromagnetic gauge invariance replaces the ordinary derivative with a covariant derivative. With the convention $D_\mu=\partial_\mu+i\eps e A_\mu$,
\begin{equation}
 \mathcal L_\chi=\bar\chi(i\gamma^\mu D_\mu-m_\chi)\chi
 =\bar\chi(i\slashed\partial-m_\chi)\chi-\eps e\bar\chi\gamma^\mu\chi A_\mu.\label{eq:qed}
\end{equation}
The associated vertex is proportional to $\eps e$. An amplitude with one such vertex is proportional to $\eps$; its squared magnitude is proportional to $\eps^2$. Pair production does not automatically require two mCP vertices. A virtual photon can create a particle-antiparticle pair at a single vertex. This explains why $e^+e^-\to\chi\bar\chi$ starts at $\eps^2$, whereas $\gamma\gamma\to\chi\bar\chi$ starts at $\eps^4$.

A complex scalar instead has $|D_\mu\chi|^2-m_\chi^2|\chi|^2$. Expanding the square produces both a one-photon interaction and a two-photon contact term. Omitting the contact term in scalar pair production violates the gauge-theory relations among diagrams. A real scalar cannot carry a nonzero charge under an unbroken ordinary $U(1)$: the charged representation requires two real components. Similarly, a particle that is its own antiparticle cannot carry a nonzero conserved electric charge.

\subsection{Kinematics before dynamics}
Energy and momentum conservation determine whether a process is possible before a coupling determines how frequently it occurs. Pair production requires enough invariant mass,
\begin{equation}
 s=(p_1+p_2)^2\geq4m_\chi^2,\qquad
 \beta_\chi=\sqrt{1-\frac{4m_\chi^2}{s}}.\label{eq:threshold}
\end{equation}
A 100 GeV beam does not automatically provide a 100 GeV center-of-mass collision. For a projectile of energy $E_b$ striking a stationary target of mass $M$, $s=m_b^2+M^2+2ME_b$. Furthermore, a meson-decay source stops at $m_\chi<m_M/2$, regardless of the original proton beam energy. The latter may produce heavier mesons or a continuum contribution, but it cannot remove the threshold of a particular decay.

For a particle of energy $E_\chi$ scattering from an initially stationary electron, the maximum electron recoil is
\begin{equation}
 T_{\max}=\frac{2m_e(E_\chi^2-m_\chi^2)}{m_\chi^2+m_e^2+2m_eE_\chi}.\label{eq:tmax}
\end{equation}
For a nonrelativistic projectile and target mass $m_T$, this becomes $E_R^{\max}=2\mu_{\chi T}^2v^2/m_T$, where $\mu_{\chi T}=m_\chi m_T/(m_\chi+m_T)$. A halo particle and a beam particle of the same mass can therefore have completely different detectable recoils. A low threshold is not a decorative detector specification; it can determine whether any event is kinematically possible.

\subsection{Cross section, rate, mean free path}
A cross section has dimensions of area. In natural units it has dimensions of inverse energy squared. A rate requires a target density and a relative velocity:
\begin{equation}
 \Gamma=n_T\sigma v,\qquad \lambda=\frac{1}{n_T\sigma},\qquad
 P(\hbox{at least one interaction})=1-\exp(-L/\lambda).\label{eq:mfp}
\end{equation}
The last expression assumes independent interactions in a homogeneous medium and a cross section appropriate to the relevant observable. The total rate of tiny-angle Coulomb scatters, the rate of above-threshold recoils, and the rate for changing the momentum appreciably are not the same cross section.

In the thin-target limit $L/\lambda\ll1$, the probability is $L/\lambda$. If the detector is thick in the relevant interaction, the probability saturates rather than continuing to grow. Requiring exactly one hit gives $(L/\lambda)e^{-L/\lambda}$, which eventually decreases with coupling. Thus even before considering shielding, a selection can cease to accept a strongly interacting particle. The observable must be specified before predicting the charge dependence.

For a target with several chemical elements, number densities follow from composition, not simply from its mass. A mass $M$ of an element of atomic weight $A$ contains $N_A M/A$ atoms when $M$ and $A$ are expressed consistently in grams and grams per mole. Multiplication by atomic number $Z$ counts electrons, but treating all of them as free is usually invalid at energies comparable to atomic binding or condensed-matter excitations.

\subsection{Relativistic, nonrelativistic, and collective regimes}
Three dimensionless ratios are especially useful:
\begin{equation}
 \frac{E_\chi}{m_\chi},\qquad \frac{|\mathbf q|}{a^{-1}},\qquad
 n_\chi\lambda_{\rm dB}^3.\label{eq:regimes}
\end{equation}
The first indicates whether the projectile is relativistic. The second compares transferred momentum with the inverse size of an atom, bound state, or material length scale. The third estimates the occupation number in a phase-space cell. Large bosonic occupation can require a classical-field or collective description; dilute particles can often be treated as independent arrivals.

A small mass is not synonymous with a relativistic present-day population. A particle produced with low momentum by a nonthermal mechanism may be cold despite its small mass. Conversely, an MeV particle produced in a high-energy beam can be highly relativistic. Temperature describes an equilibrated ensemble; it is not a universal substitute for the energy of an arbitrary flux.

Plasmas introduce another scale, their characteristic electromagnetic response frequency. In a cold nonrelativistic electron plasma,
\begin{equation}
 \omega_p^2=\frac{e^2n_e}{m_e}=\frac{4\pi\alpha n_e}{m_e}.\label{eq:plasmafreq}
\end{equation}
This formula is illustrative: relativistic, degenerate, anisotropic, or multicomponent matter needs the appropriate polarization tensor. A plasma photon can carry timelike invariant mass and decay into a light charged pair even though an isolated real photon in vacuum cannot.

\begin{table}[tbp]\centering\small
\begin{tabularx}{\textwidth}{lYY}\toprule
Quantity & Meaning & Frequent misunderstanding\\\midrule
$m_\chi$ & Rest mass & Not the incident kinetic energy\\
$\eps$ & Charge in units of $e$ & Not automatically kinetic mixing\\
$\alpha_D$ & Hidden gauge coupling squared divided by $4\pi$ & Not fixed by $\eps$\\
$f_\chi$ & Fraction of cosmological dark matter & Not necessarily the local fraction\\
$T$ or $E_R$ & Recoil energy & Not all deposited energy is measured identically\\
$\sigma_T$ & Momentum-transfer cross section & Not the divergent Coulomb total cross section\\
$N_{\rm pe}$ & Detected photoelectrons & Not the number of emitted photons\\
$\Delta\Neff$ & Radiation-equivalent change in expansion & Not a literal count of new species\\\bottomrule
\end{tabularx}
\caption{A notation and interpretation guide. The distinction between kinetic mixing and charge is derived in section~\ref{sec:gauge}.}
\end{table}

\subsection{A first sensitivity estimate}
Suppose a source produces $N_0\eps^2$ particles through the relevant acceptance and each has probability $p_0\eps^2\ll1$ of one visible scatter. Then
\begin{equation}
 N_s=N_0p_0\eps^4,\qquad
 |\eps|_{\rm lim}=\left(\frac{N_{\rm lim}}{N_0p_0}\right)^{1/4}.\label{eq:fourthroot}
\end{equation}
Increasing the accepted flux by a factor of 16 improves the charge reach by only a factor of two under these assumptions. This is why detector improvements can be more valuable than modest increases in beam exposure. Lowering a recoil threshold may increase the integrated scattering cross section sharply. However, it can also admit many more backgrounds, so the event limit $N_{\rm lim}$ need not stay fixed.

For zero observed events, no background, and a simple one-sided Poisson construction, a 90\% upper limit on the mean is $-\ln0.1=2.303$; at 95\% it is $-\ln0.05=2.996$. These numbers are useful teaching benchmarks, not substitutes for likelihood.

\section{Gauge origin, kinetic mixing, and charge quantization}
\label{sec:gauge}

\subsection{Why two Abelian fields can mix}

Gauge field strengths are invariant under Abelian gauge transformations. Consequently, for ordinary and hidden gauge fields $\widehat A_\mu$ and $\widehat X_\mu$, the product $\widehat F_{\mu\nu}\widehat X^{\mu\nu}$ is gauge invariant and has mass dimension four. The most general renormalizable kinetic terms include
\begin{equation}
\mathcal L=-\frac14\widehat F^2-\frac14\widehat X^2
-\frac{\kappa}{2}\widehat F_{\mu\nu}\widehat X^{\mu\nu}
+\widehat e J_{\rm em}^\mu\widehat A_\mu+g_DJ_D^\mu\widehat X_\mu.
\label{eq:kinmix}
\end{equation}
The signs of current couplings are conventional; the physical relative charge is fixed after choosing the convention for the currents. A positive-definite kinetic matrix requires $|\kappa|<1$ in this normalization. The phenomenologically usual regime is $|\kappa|\ll1$.

For two unbroken non-Abelian groups, an analogous trace of a single field strength vanishes, so a dimension-four mixing operator of this simple form is unavailable. Higher-dimensional operators can appear after symmetry breaking. This difference explains why hidden $U(1)$ factors are especially common portals between sectors. Kinetic mixing is not itself a declaration that the hidden matter is dark matter \cite{Holdom1986,ahep-ph9610479}.

\subsection{Canonical normalization step by step}

For two massless gauge fields, set
\begin{equation}
\widehat X_\mu=X_\mu-\kappa\widehat A_\mu,
\qquad A_\mu=\sqrt{1-\kappa^2}\,\widehat A_\mu.
\end{equation}
Substitution diagonalizes and normalizes the kinetic terms. The interactions become
\begin{equation}
\mathcal L_{\rm int}=eJ_{\rm em}^\mu A_\mu+g_DJ_D^\mu X_\mu
-\frac{\kappa g_D}{\sqrt{1-\kappa^2}}J_D^\mu A_\mu,
\qquad e=\frac{\widehat e}{\sqrt{1-\kappa^2}}.
\label{eq:canonical}
\end{equation}
For a hidden particle with unit hidden charge, this basis assigns
\begin{equation}
\eps=-\frac{\kappa g_D}{e\sqrt{1-\kappa^2}}
\simeq-\frac{\kappa g_D}{e}.
\label{eq:epskappa}
\end{equation}
An overall sign can be reversed by redefining the hidden charge. It is the magnitude that controls the simplest pair-production limits.

This derivation resolves two common confusions. First, $\eps$ and $\kappa$ coincide only for a particular relation of gauge couplings and normalization. Second, removing the off-diagonal kinetic term does not remove physical interactions between the sectors when both contain charged matter. It moves the interaction into the current couplings. One can choose a different canonical basis in which visible matter has a small coupling to a hidden gauge boson; scattering amplitudes remain unchanged. Basis independence is discussed explicitly in Ref.~\cite{a1807.11363}.

If there is no hidden charged matter and both gauge fields are exactly massless, the apparent mixing can instead be unobservable in ordinary-sector measurements after coupling normalization. Statements that massless kinetic mixing is ``removable'' usually concern this special situation. Applying them to a theory with a populated hidden charged sector misses the interaction that makes the mCP measurable.

\subsection{Electroweak embedding}

Above electroweak symmetry breaking, the gauge-invariant operator involves hypercharge $B_{\mu\nu}$ rather than the low-energy photon alone. With $Q=T_3+Y$,
\begin{equation}
B_\mu=\cos\theta_W A_\mu-\sin\theta_W Z_\mu.
\end{equation}
For a small hypercharge-hidden mixing parameter $\kappa_Y$, the leading low-energy electric charge is proportional to $\kappa_Yg_D\cos\theta_W/e$, with the sign and exact normalization depending on the field convention. A vectorlike $SU(2)_L$ singlet carrying a small direct hypercharge provides a different ultraviolet completion: it has photon coupling $\eps e$ and $Z$ coupling $-\eps e\tan\theta_W$.

At energies far below $m_Z$, these models can produce nearly identical electromagnetic scattering. Near the weak scale, their full neutral-current structure matters. An exclusion derived for photon-mediated production alone should not be exported to arbitrary electroweak representations. Multiplets can contain additional states, charged-current transitions, and large production channels unrelated to the small electric charge of one component. The low-energy benchmark and the complete gauge theory answer different questions \cite{a1506.04760,a2406.17850}.

\subsection{A massive dark photon is a different infrared theory}

Suppose the hidden gauge boson has mass $m_{A'}$ and the hidden matter has no direct charge under the unbroken electromagnetic generator. At small mixing, the interaction between visible and hidden conserved currents is mediated by a propagator proportional to
\begin{equation}
\mathcal M\propto\frac{\kappa e g_D}{Q^2+m_{A'}^2}
J_{\rm em}\cdot J_D,
\end{equation}
for spacelike transfer $Q^2>0$, up to normalization conventions. Matching this amplitude to photon exchange defines a momentum-dependent effective charge,
\begin{equation}
\eps_{\rm eff}(Q^2)=\frac{\kappa g_D}{e}
\frac{Q^2}{Q^2+m_{A'}^2}.
\label{eq:effectivecharge}
\end{equation}
It approaches a constant at $Q\gg m_{A'}$ but vanishes as $Q\to0$. The force is Yukawa-like, not an additional unscreened Coulomb interaction. Thus an experiment with keV momentum transfer and an experiment with GeV momentum transfer may probe very different effective interactions even when they are presented in a similar coupling plot. The dark-photon review provides the broader mediator context \cite{a2005.01515}.

Mass mixing, several $U(1)$ factors, and direct hypercharge can modify this conclusion. It is not correct to say that every massive-dark-photon model has no electrically charged hidden states; the statement requires the specified charge assignments and unbroken generator. Stueckelberg constructions illustrate the role of a full neutral gauge-boson mass matrix \cite{ahep-ph0702123,ahep-ph0701107}. The safe procedure is to diagonalize both kinetic and mass terms and identify the residue of the massless pole in a physical current-current amplitude.

\begin{figure}[htbp]
\centering
\includegraphics[width=0.88\textwidth]{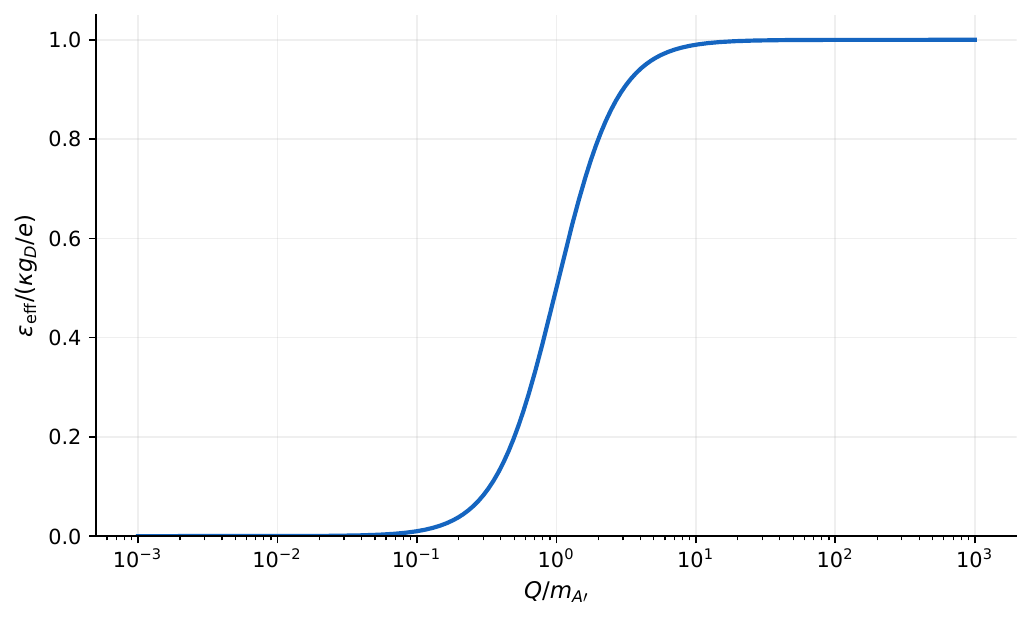}
\caption{Original calculation of $\eps_{\rm eff}/(\kappa g_D/e)=Q^2/(Q^2+m_{A'}^2)$ from eq.~\eqref{eq:effectivecharge}.}
\label{fig:effective_charge}
\end{figure}

\subsection{Radiative origin and technical naturalness}

A heavy field charged under both Abelian groups generates a mixed vacuum-polarization loop. Schematically,
\begin{equation}
\kappa(\mu)\sim\frac{e g_D}{16\pi^2}
\sum_i c_i Q_i q_{D,i}\ln\frac{M_i^2}{\mu^2}+\kappa_{\rm UV},
\label{eq:loopmix}
\end{equation}
where $c_i$ depends on spin and conventions. This equation displays the parametric origin rather than fixing a universal coefficient. Contributions can cancel within complete multiplets or between thresholds. Heavy masses enter logarithmically because the operator is renormalizable. There is no generic $1/M_i^2$ suppression of its coefficient.

A loop factor can make charges around the milli scale plausible, but it does not predict them. Symmetries, high-scale boundary conditions, geometrical separation in extra dimensions, or several-loop generation can yield far smaller mixing. String and brane constructions provide examples, while also imposing consistency conditions absent from a purely low-energy Lagrangian \cite{ahep-th0311051,ahep-ph0512356,a1302.5471}. A phenomenological scan should therefore treat the charge as a parameter unless a particular ultraviolet construction fixes it.

\subsection{Charge quantization and magnetic monopoles}

The empirical pattern of ordinary charges motivates grand unification and magnetic-monopole arguments. In a single compact electromagnetic $U(1)$ with a specified charge lattice, allowed representations are quantized relative to the fundamental charge unit. Introducing an arbitrary irrational charge while leaving the global structure untouched is not an innocuous operation. Conversely, the observed electron charge need not be the smallest charge in a larger consistent theory.

With multiple $U(1)$ factors, electric and magnetic charges are vectors in a lattice. Kinetic normalization can make components of physical interactions look nonintegral without violating the appropriate generalized quantization condition. One must transform both electric and magnetic sectors consistently. A one-field Dirac-quantization argument cannot simply be applied to one component of a multi-field theory \cite{a0902.3615}. Quantum-gravity and string-theory analyses sharpen this distinction \cite{a1302.5471}; studies of Standard Model global structure explain why discovering a free fractionally charged state can rule out particular unification embeddings \cite{a2406.17850}.

Thus, the existence of a small measurable electric coupling is consistent with gauge theory. What it implies about charge quantization depends on the global gauge group, the massless gauge fields, the matter representations, and the spectrum of magnetic objects. It does not by itself disprove every grand unified theory.
\section{A model atlas: what changes beyond the benchmark?}\label{sec:models}
\subsection{Minimal fermions and scalars}
The two-parameter Dirac benchmark is valuable because it connects an interaction directly to mass and charge. It is not a complete cosmological specification. A stable particle with only electromagnetic interactions still needs an initial abundance or a reheating history to predict its density. A kinetic-mixing realization adds at least a hidden gauge coupling and possibly a hidden temperature. Those quantities may have little effect on a laboratory pair-production rate but a large effect on annihilation and dark radiation.

A complex scalar has different threshold behavior, different occupation statistics, and possible self-interactions. Its renormalizable potential may include $\lambda_\chi|\chi|^4$ and a Higgs portal $\lambda_{H\chi}|H|^2|\chi|^2$. Calling a model ``electromagnetically interacting'' does not set these permitted couplings to zero automatically. They must either be specified or shown to be irrelevant. Bose enhancement can matter for highly occupied scalar fields, whereas Pauli exclusion limits occupation of identical fermion states.

For both spins, adding a conserved hidden charge can protect the lightest charged state from decay. A heavier mCP may still decay to a lighter state carrying the same electric charge plus neutral particles. The detector only requires a decay length $\beta\gamma\tau$ longer than the relevant flight path; a dark-matter interpretation usually requires survival on cosmological timescales. Collider stability and cosmological stability should never be used interchangeably.

\subsection{Vector millicharges require more structure}
A massive charged spin-one field written as an isolated Proca particle can have unacceptable high-energy behavior. A controlled completion generally embeds it into a spontaneously broken non-Abelian gauge theory, with the gauge and scalar interactions needed for unitarity. The spin-one construction of Ref.~\cite{a1507.00571} and its photon-collision phenomenology \cite{a1604.00393} illustrate this issue. Treating a vector as a fermion with three polarizations is not a valid reinterpretation of a production limit.

A recent non-Abelian freeze-in study considers a hidden $SU(2)$ broken to a residual $U(1)$, with an effective operator inducing small visible couplings \cite{a2512.08622}. This is a model-specific realization, not a universal abundance relation for every charged vector. The symmetry-breaking scale, dark Higgs, hidden gauge coupling, and thermal history enter the calculation. It also illustrates how one can obtain a massless dark force carrier together with massive millicharged matter.

\subsection{Dark atoms and composite states}
Oppositely charged hidden particles can form bound states under a dark Coulomb force. For a hydrogenic system with reduced mass $\mu_D$ and coupling $\alpha_D$,
\begin{equation}
 a_D=(\alpha_D\mu_D)^{-1},\qquad E_{B,D}=\frac{\alpha_D^2\mu_D}{2}.\label{eq:darkatom}
\end{equation}
These formulas assume a pointlike, nonrelativistic, unscreened two-body system. The atom can be electrically neutral as a whole even when its constituents are millicharged. At momentum transfer $Q\ll a_D^{-1}$, the probe sees a neutral composite object; at $Q\gg a_D^{-1}$, it can resolve individual charges. Elastic scattering then involves a form factor, while excitation and ionization can open new channels.

The cosmological ionization fraction is especially important. A tiny residual population of charged constituents can couple efficiently to ordinary matter while most of the dark mass is neutral. Atomic mCP models and models with massive dark mediators explore this separation \cite{a1201.4858,a1412.0708,a2001.04492}. An accelerator that creates constituents probes a different population from a halo detector that encounters bound atoms. Composite pion-like scenarios offer another possibility, in which confinement sets the masses and the electromagnetic coupling is inherited from charged constituents \cite{a1304.7476}.

\subsection{Several components and asymmetric populations}
Define the cosmological fraction
\begin{equation}
 f_\chi=\frac{\Omega_\chi}{\Omega_{\rm DM}}.\label{eq:fraction}
\end{equation}
It is an additional parameter unless a production calculation fixes it. A symmetric thermal population contains comparable particles and antiparticles, enabling annihilation. An asymmetric population can retain a relic set by a conserved asymmetry even when annihilation is efficient. Electrical neutrality of the Universe requires compensation for net charge, either within the dark sector or elsewhere; assigning a net charged abundance without tracking that compensation is incomplete.

Multi-component models can contain a neutral dominant species interacting with a charged minority. Such a minority can transfer heat between baryons and a much larger dark reservoir. This mechanism has been studied in the context of cosmic-dawn cooling \cite{a1908.06986}. It requires additional couplings and coupled temperature equations. A bound derived for a single collisionally coupled species cannot be applied by merely multiplying it by $f_\chi$.

The fraction relevant underground may differ from the cosmic fraction. Magnetic fields, scattering in the atmosphere, thermalization, gravitational settling, and evaporation can alter the local phase-space distribution. Some models deplete the fast incoming flux and build up a slow terrestrial reservoir. Others prevent an appreciable population from reaching the apparatus. This is a transport question, developed in section~\ref{sec:halo}, rather than a free enhancement factor to be inserted into a rate.

\subsection{Neutrino-mass connections and chiral sectors}
Millicharged particles can occur inside loops that generate neutrino masses. The new particles need not confer electric charge on the external neutrino: electric charge is conserved at every vertex, and the final neutrino mass operator can remain electromagnetically neutral. A radiative model employing millicharged states illustrates the connection \cite{a2406.18641}. Such models bring Yukawa couplings, scalar masses, flavor structure, and additional laboratory constraints; their phenomenology is richer than electromagnetic pair production alone.

Chiral charged sectors must satisfy gauge and mixed gravitational anomaly cancellation. In a left-handed Weyl basis, a single Abelian factor requires, among other conditions,
\begin{equation}
 \sum_i q_i=0,\qquad\sum_i q_i^3=0.\label{eq:anomalies}
\end{equation}
Mixed anomalies with other groups impose more equations. A vectorlike Dirac fermion contributes charges $q$ and $-q$ in this basis and satisfies these two conditions automatically. A 2026 construction relates special chiral charge assignments to a number-theoretic problem \cite{a2603.12320}. Its multiplicity conclusions apply to that framework; they do not imply that the ordinary vectorlike one-species benchmark is inconsistent.

\subsection{Model comparison}
\begin{table}[tbp]\centering\small
\begin{tabularx}{\textwidth}{lYYY}\toprule
Realization & Additional input & Characteristic consequence & Limit-transfer issue\\\midrule
Direct-charge Dirac fermion & Electroweak embedding; history & Simple electromagnetic benchmark & $Z$ production may matter\\
Massless kinetic mixing & $g_D$, hidden temperature & Dark annihilation and radiation & Same $\eps$ need not mean same relic\\
Massive mediator & $m_{A'}$, $\kappa$, $g_D$ & Momentum-dependent interaction & Long-range bounds may fail\\
Complex scalar & Self/Higgs couplings; production & Threshold and Bose effects & Fermion curves need recalculation\\
Charged vector & Gauge/Higgs completion & Additional states and channels & High-energy consistency essential\\
Dark atom & Binding and ionized fraction & Screening, excitation, dissipation & Constituents versus neutral bound state\\
Charged minority & $f_\chi$ and dark interactions & Heat exchange or slow reservoir & Cosmic and local fractions differ\\
Ultralight field & Initial amplitude and coherence & Collective electromagnetic response & Particle-flux treatment may fail\\\bottomrule
\end{tabularx}
\caption{A model atlas. The parameter $m_\chi$ in a plot may refer to a constituent, a free species, or a collective field quantum; that choice must be stated.}
\end{table}

\subsection{How to choose a benchmark responsibly}
A useful benchmark should answer a concrete question. For an accelerator search, choose spin, electroweak representation, mass, electric charge, lifetime, and any additional production channel. For cosmology, also choose reheating, initial dark temperature, annihilation channels, asymmetry, and possible bound states. For an underground experiment, supply the distribution at the detector, not only the density far from Earth.

The simplest benchmark should be retained as a common reference, but its simplicity is an assumption rather than evidence that nature must choose it. Conversely, adding enough unspecified freedom to evade every constraint destroys predictive power. Productive model comparisons identify a small set of physically motivated alternatives and compute their consequences consistently across experiments. The aim is to understand which conclusion survives the change of assumptions, not to erase the distinction between models.

\section{Elementary production and scattering amplitudes}\label{sec:scattering}
\subsection{Pair production through a virtual photon}
Consider $e^+e^-\to\gamma^*\to\chi\bar\chi$ for a Dirac mCP. Neglect the electron mass, work at tree level, and omit $Z$ exchange. The amplitude contains one ordinary electromagnetic vertex and one mCP vertex. Spin averaging and two-body phase-space integration give
\begin{equation}
 \sigma_D(s)=\frac{4\pi\alpha^2\eps^2}{3s}
 \sqrt{1-\frac{4m_\chi^2}{s}}\left(1+\frac{2m_\chi^2}{s}\right).\label{eq:diracpair}
\end{equation}
The differential cross section is
\begin{equation}
 \frac{\dd\sigma_D}{\dd\cos\theta}
 =\frac{\pi\alpha^2\eps^2\beta_\chi}{2s}
 \left[1+\cos^2\theta+(1-\beta_\chi^2)\sin^2\theta\right].\label{eq:angulardirac}
\end{equation}
The angular dependence matters for a narrow detector. Replacing a production rate by its total cross section and assuming isotropic emission can badly estimate acceptance.

For a complex scalar with the same mass and charge,
\begin{equation}
 \sigma_S(s)=\frac{\pi\alpha^2\eps^2}{3s}\beta_\chi^3.\label{eq:scalarpair}
\end{equation}
The $\beta^3$ threshold behavior differs from the fermionic $\beta$ behavior because the vector current produces the scalar pair with an orbital angular-momentum suppression. Well above threshold, the scalar cross section is one quarter of the Dirac one in this specific channel. Neither ratio applies universally to meson decays, two-photon production, or an entire detector analysis. Spin-sensitive photon processes are discussed in Ref.~\cite{a1604.00393}.

\originalfig{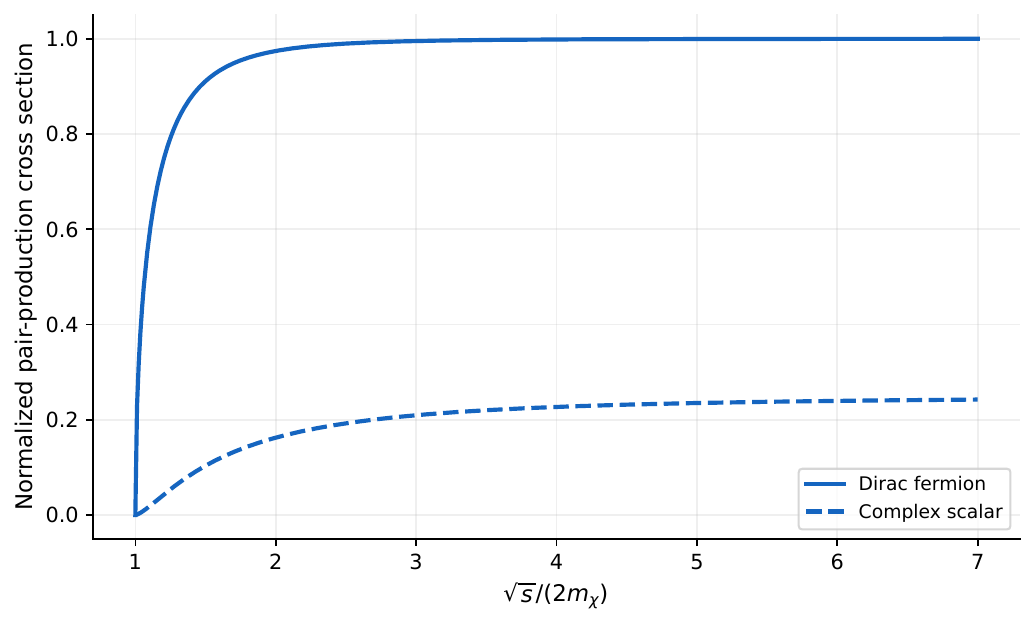}{0.88}{Original tree-level comparison of Dirac and complex-scalar pair production, normalized to $4\pi\alpha^2\eps^2/(3s)$. The horizontal coordinate is $\sqrt{s}/(2m_\chi)$. The different threshold powers follow from eqs.~\eqref{eq:diracpair} and \eqref{eq:scalarpair}.}{threshold}

\subsection{Elastic scattering on a stationary electron}
For a Dirac mCP of total energy $E$ scattering on a free electron at rest, define $p^2=E^2-m_\chi^2$ and electron kinetic recoil $T$. Photon exchange gives
\begin{equation}
 \frac{\dd\sigma}{\dd T}=\frac{\pi\alpha^2\eps^2}{m_ep^2T^2}
 \left[E^2+(E-T)^2-\frac{T(m_\chi^2+m_e^2)}{m_e}\right],
 \quad0<T<T_{\max}.\label{eq:exactrecoil}
\end{equation}
A derivation appears in appendix~\ref{app:derivations}. For a relativistic projectile and sufficiently small recoil,
\begin{equation}
 \frac{\dd\sigma}{\dd T}\simeq\frac{2\pi\alpha^2\eps^2}{m_eT^2},\qquad
 \sigma(T>T_{\min})\simeq\frac{2\pi\alpha^2\eps^2}{m_e}
 \left(\frac1{T_{\min}}-\frac1{T_{\max}}\right).\label{eq:softrecoil}
\end{equation}
The sharp rise toward small $T$ explains the value of low thresholds. It also explains why a single energetic recoil is rare compared with many very soft interactions. The use of low-energy and multiple-hit signatures in neutrino detectors follows this logic \cite{a1902.03246,a2104.13924}.

The free-electron formula has a domain of validity. In an atom, an electron is bound and has a momentum distribution. In a solid or liquid, collective modes and screening modify the response. Integrating eq.~\eqref{eq:softrecoil} to zero recoil produces an unphysical divergence. A detector threshold regulates the observable rate, while the medium regulates the underlying long-range interaction. These are distinct mechanisms.

\subsection{Nonrelativistic nuclear recoils and coherence}
For scattering on a point nucleus of mass $m_N$ and charge $Ze$, in the Born approximation,
\begin{equation}
 \frac{\dd\sigma}{\dd E_R}=
 \frac{2\pi\alpha^2Z^2\eps^2}{m_Nv^2E_R^2}\,
 F_N^2(Q),\qquad Q^2=2m_NE_R.\label{eq:nuclearscatter}
\end{equation}
The nuclear form factor $F_N$ tends to one when the momentum transfer does not resolve the nucleus. The $Z^2$ factor represents coherent addition of proton amplitudes. At still lower momentum transfer, the nucleus is not an isolated charge: bound electrons screen the atomic electric field. A nuclear form factor and an atomic screening factor address different distance scales and cannot replace one another.

For a neutral dark atom, a second form factor describes cancellation between its constituents. For a massive mediator, the propagator factor changes from $1/Q^4$ to $1/(Q^2+m_{A'}^2)^2$. Therefore the same detector spectrum can depend on both the target response and the projectile's structure. A reported charge bound assumes a particular choice for both.

\subsection{Momentum transfer and the Coulomb logarithm}
Small-angle scatters may be numerous while barely altering the trajectory. Momentum relaxation is characterized by
\begin{equation}
 \sigma_T=\int\dd\Omega\,(1-\cos\theta)\frac{\dd\sigma}{\dd\Omega}.
\end{equation}
For a screened Coulomb potential with screening momentum $k_D$, reduced mass $\mu$, and relative velocity $v$, the Born result is
\begin{equation}
 \sigma_T=\frac{2\pi\alpha^2Z^2\eps^2}{\mu^2v^4}
 \left[\ln(1+R^2)-\frac{R^2}{1+R^2}\right],\qquad
 R=\frac{2\mu v}{k_D}.\label{eq:transport}
\end{equation}
The logarithm encodes the range of effective impact parameters. Its value depends on the screening environment. The often-used description $\sigma_T\propto v^{-4}$ suppresses a slowly varying logarithm and assumes a regime in which screening does not change the power law. In the opposite limit, the approximation is different.

This formula is relevant to baryon--dark-matter drag and to propagation through ionized environments. It must be thermally averaged over relative velocities. Replacing the relative speed by a single root-mean-square value is particularly risky when the cross section grows strongly at small speed; the relative bulk velocity and thermal widths both matter \cite{a1311.2937,a1808.00001}.

\subsection{Annihilation and why a tiny charge need not imply a large relic}
For nonrelativistic Dirac particles annihilating into a charged Standard Model fermion $f$, the photon-mediated $s$-wave rate is, at leading order,
\begin{equation}
 \sigma v_{\rm rel}(\chi\bar\chi\to f\bar f)
 =\frac{\pi\alpha^2\eps^2N_cQ_f^2}{m_\chi^2}
 \left(1+\frac{m_f^2}{2m_\chi^2}\right)
 \sqrt{1-\frac{m_f^2}{m_\chi^2}},\label{eq:annihilation}
\end{equation}
for an open channel and away from hadronic complications. Below charged-fermion thresholds, annihilation into two photons carries additional charge suppression. In a hidden $U(1)$ realization, annihilation into dark photons can instead scale as $\pi\alpha_D^2/m_\chi^2$ and need not be small when $\eps$ is tiny. This is one reason the relic abundance is not determined by the visible charge alone \cite{a1609.07773,a1311.2600}.

Near QCD resonances, a sum of free-quark final states is inadequate. Measured electromagnetic spectral functions or a hadronic description are needed. At small velocity a long-range attractive force can modify the incoming wavefunction, yielding Sommerfeld enhancement or bound-state formation. The perturbative expression above is a reference limit, not a complete calculation in that regime.

\subsection{A practical hierarchy of calculations}
For an order-of-magnitude estimate, identify charge powers, thresholds, and the relevant target count. For a quantitative sensitivity, fold differential production with geometry, propagation, material response, and cuts. For a published reinterpretation, validate the calculation against an established benchmark and propagate uncertainties. A simple formula can explain a mechanism very well while being insufficient to redraw a collaboration's contour. The rest of the review follows this hierarchy, retaining transparent formulas where they teach the physics and referring to full calculations where the approximations fail.

\section{Passage through matter and detector response}\label{sec:materials}
\subsection{Energy loss is a distribution}
For a sufficiently fast heavy charged particle, the familiar collisional stopping-power expression is approximately proportional to $\eps^2/\beta^2$, multiplied by a logarithmic factor. It is tempting to obtain mCP response simply by rescaling the energy loss of a minimum-ionizing muon. This is useful for a first estimate but can fail for a thin detector or a very small charge. The mean loss can be dominated by rare collisions even though most passages produce no measurable signal.

The physically relevant object is a probability distribution for energy transfers along a path. If $\nu(T)\dd T$ is the mean number of transfers in an interval, then the mean deposited energy is $\int T\nu(T)\dd T$, while the probability of any transfer above threshold depends on $\int_{T_{\min}}\nu(T)\dd T$. Equal means do not imply equal detection efficiencies. A continuous-energy-loss approximation can be appropriate in shielding with many collisions and inappropriate in the final active sensor.

For illustration, suppose independent detected photoelectrons have mean $\mu_{\rm pe}$. Then
\begin{equation}
 P(n)=e^{-\mu_{\rm pe}}\frac{\mu_{\rm pe}^n}{n!},\qquad
 P(n\geq1)=1-e^{-\mu_{\rm pe}}.\label{eq:poissonpe}
\end{equation}
This is a toy model: real detector fluctuations include light collection, energy-loss fluctuations, gain, and electronic noise. Nevertheless it shows why a mean of 0.01 photoelectrons is not ``a small visible pulse on every event.'' It is primarily a population of empty events.

\subsection{Scintillation and coincidence requirements}
A scintillator converts deposited energy to optical photons, some of which reach a photosensor and create detected photoelectrons. Write
\begin{equation}
 \mu_{\rm pe}=E_{\rm dep}\,Y_\gamma\,f_{\rm collection}\,\eta_{\rm quantum}.
\end{equation}
Here, $E_{\rm dep}$ is the energy deposited by the mCP in the scintillator, $Y_\gamma$ is the scintillation light yield (the number of photons emitted per unit deposited energy), $f_{\rm collection}$ is the fraction of emitted photons reaching the photosensor, and $\eta_{\rm quantum}$ is the probability that an incident photon produces a photoelectron. The light yield $Y_\gamma$ and efficiencies depend on material, geometry, wavelength, calibration, and possibly the ionization density. In the simple small-charge regime, $\mu_{\rm pe}\propto\eps^2L$ at fixed speed. Requiring one photoelectron in each of $k$ independent equal layers gives
\begin{equation}
 P_k=(1-e^{-\mu_{\rm pe}})^k\simeq\mu_{\rm pe}^k\propto\eps^{2k}.
 \label{eq:coincidence}
\end{equation}
Multiplying by $\eps^2$ production gives $N_s\propto\eps^{2+2k}$ only when every layer remains in the small-mean regime. Saturation and unequal layers change that scaling. The milliQan program uses aligned scintillator layers and time coincidence to distinguish tiny particle signals from random photosensor pulses \cite{a1410.6816,a2104.07151}.

For independent dark-count rates $r_i$ and a coincidence window $\Delta t$, an accidental rate scales approximately as $(\prod_i r_i)(\Delta t)^{k-1}$ times the number of allowed channel combinations and an order-unity timing-convention factor. Real backgrounds are not all independent. Muon showers, optical leakage, electronics correlations, and afterpulses can evade this simple estimate. Demonstrator data are therefore essential to justify a low-background projection.

\originalfig{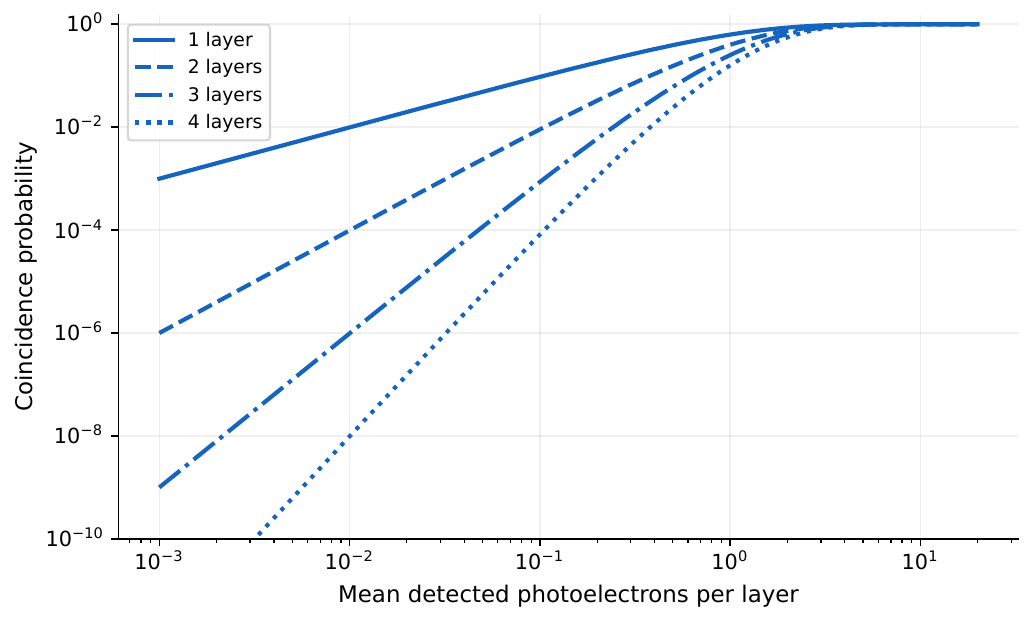}{0.9}{Original Poisson illustration: probability of at least one detected photoelectron in each of one, two, three, or four independent layers, as a function of the mean per layer. This calculation isolates counting statistics; it does not model a particular scintillator.}{photoelectrons}

\subsection{Semiconductors and liquid noble elements}
A semiconductor detector measures electrons and holes created by an interaction. A Skipper CCD can measure charge repeatedly to reduce readout noise, enabling sensitivity to small integer electron counts. The band gap is not the same as the mean energy needed to create each additional electron-hole pair, and neither alone specifies the low-energy response. Charge diffusion, event selection, dark current, and the mapping from deposited energy to electron count enter the analysis.

Liquid xenon and argon can measure prompt scintillation and, in a time-projection chamber, ionization charge. Drift time and readout position help reconstruct spatial structure. Low-energy response involves recombination, quenching, extraction, and detection efficiencies. A track with many soft deposits and one larger recoil can look different from a conventional isolated dark-matter scatter. The LZ atmospheric-mCP search explicitly exploits such a topology \cite{a2412.04854}.

\subsection{The dielectric response}
At low energy, a material responds collectively to a perturbing electric field. The longitudinal energy-loss function is
\begin{equation}
 \mathcal W(Q,\omega)=\operatorname{Im}\left[-\frac{1}{\epsilon_{\rm med}(Q,\omega)}\right].\label{eq:lossfunction}
\end{equation}
Here, $\epsilon_{\rm med}(\omega,\mathbf q)$ is the complex longitudinal dielectric function of the material, where $\omega$ and $\mathbf q$ denote the energy and momentum transferred to the medium, respectively. The loss function encodes screening and allowed electronic excitations. A spectral peak can correspond to a plasmon, a collective density oscillation. The inclusive rate is obtained by integrating this response with the projectile's interaction kernel and kinematic restrictions. A schematic expression is
\begin{equation}
 \Gamma\sim\int\dd^3Q\,\dd\omega\;
 |V_\chi(Q)|^2\,S(Q,\omega)\,
 \delta(\hbox{projectile energy loss}-\omega),\label{eq:response}
\end{equation}
where $S$ is a suitably normalized dynamic structure factor. Equation~\eqref{eq:response} is a structural relation, not a numerical formula with a universal missing prefactor: conventions for $S$, volume, and target density differ. A calculation must choose one convention consistently.

The SENSEI beam analysis used a material calculation validated against electron-energy-loss information, demonstrating that collective excitations can materially affect the predicted signal \cite{a2305.04964}. The semiconductor dark-matter literature develops the associated band-structure and ionization formalism \cite{a1509.01598,a2107.01209}. For relativistic projectiles, a nonrelativistic dark-matter response implementation cannot always be used unchanged. The kinematically accessible $Q,\omega$ region and transverse response may differ.

\subsection{Shielding, angular broadening, and stopping}
The rock or shielding that removes ordinary backgrounds also interacts with mCPs. At small charge, the particles traverse it almost freely. At larger charge, energy loss can reduce their recoil reach, while repeated scattering broadens their directions. A narrow detector may lose acceptance well before all particles are stopped. A beam-dump exclusion can therefore have both a lower-charge boundary from insufficient signal and an upper-charge boundary from attenuation.

A continuous slowing-down range is
\begin{equation}
 R(E_0)=\int_{E_{\rm stop}}^{E_0}\frac{\dd E}{-\dd E/\dd x}.\label{eq:range}
\end{equation}
This assumes a deterministic average loss; it is useful for orientation but ignores range straggling. A full transport simulation follows the changing energy and angle, material boundaries, and stochastic collisions. Reanalyses of SLACmQ show that propagation can reopen regions excluded by an over-simple treatment \cite{a2204.03984}. Such corrections should be identified rather than silently mixing an original curve with a revised one.

Magnetic deflection adds a separate acceptance effect. In practical units,
\begin{equation}
 r_L[\mathrm m]=\frac{p_\perp[\mathrm{GeV}]}{0.2998\,|\eps|\,B[\mathrm T]}.\label{eq:larmor}
\end{equation}
A weakly charged high-momentum particle bends little, but a low-momentum particle may not. A particle of either charge sign can be focused or removed differently by beamline geometry. The relevant field is the field along its actual path, not necessarily the nominal field at the collision point.

\subsection{Calibration and uncertainty}
A credible search must calibrate the observable it uses. Extrapolating from a muon pulse to a sub-photoelectron signal requires understanding single-photoelectron detection, pulse-finding efficiency, noise, and light transport. Extrapolating a semiconductor ionization model to a few electrons requires measured charge resolution and a validated response. Calibration uncertainties are nuisance parameters in the likelihood, not an arbitrary charge rescaling after a result is obtained.

\begin{table}[tbp]\centering\small
\begin{tabularx}{\textwidth}{lYY}\toprule
Effect & What it changes & Appropriate diagnostic\\\midrule
Ionization fluctuations & Probability of crossing threshold & Full energy-loss distribution\\
Light collection & Detected photoelectron yield & Source and single-photoelectron calibration\\
Atomic binding & Low-energy scattering spectrum & Atomic or dielectric response\\
Plasmon excitation & Spectral shape and electron counts & Measured energy-loss function\\
Overburden loss & Arriving energy distribution & Transport with material composition\\
Multiple scattering & Direction and geometrical acceptance & Joint angular/energy propagation\\
Magnetic bending & Arrival position and sign dependence & Field-map tracking\\
Readout correlations & Coincidence background & Control data and timing sidebands\\\bottomrule
\end{tabularx}
\caption{Detector and transport effects that cannot generally be compressed into a single constant efficiency.}
\end{table}

\section{How accelerators produce millicharged particles}\label{sec:production}
\subsection{Electron and muon fixed targets}
A charged lepton scattering from a nucleus can radiate a virtual photon that creates a pair,
\begin{equation}
 \ell Z\to\ell Z\gamma^*,\qquad\gamma^*\to\chi\bar\chi.
\end{equation}
The target nucleus supplies recoil and can enhance the rate coherently. This is sometimes described as a trident-like or bremsstrahlung-like process. The small charge enters at the virtual-photon conversion vertex, so the leading production rate scales as $\eps^2$. Nuclear form factors, atomic screening, beam energy, and missing-energy cuts determine the accepted cross section.

Equivalent-photon approximations replace part of the electromagnetic field by a flux of nearly on-shell photons. They can be efficient but have kinematic validity conditions. A light mediator or small pair invariant mass does not automatically guarantee that every approximation is accurate near an analysis cut. Modern calculations for NA64 and LDMX compare channels and exploit missing-energy signatures, while vector-meson production can become important in other mass ranges \cite{a1810.06856,a2505.04295}.

In a thick dump, secondary electrons, positrons, and photons develop into an electromagnetic shower. Production must be integrated along their track-length distributions. A primary-beam-only calculation can miss a large contribution at low masses. Conversely, adding shower production without applying propagation to the produced particles can overestimate the flux at a distant sensor. Low-threshold electron-dump proposals explicitly combine production and material response \cite{a2412.09652}.

\subsection{Pseudoscalar meson decays}
Neutral pseudoscalars such as $\pi^0$ and $\eta$ can undergo a Dalitz-like decay $P\to\gamma\chi\bar\chi$. For Dirac mCPs, normalizing to the measured two-photon width gives
\begin{equation}
 \frac{\dd\Br(P\to\gamma\chi\bar\chi)}{\dd s_\chi}
 =\Br(P\to\gamma\gamma)\frac{2\alpha\eps^2}{3\pi s_\chi}
 \left(1-\frac{s_\chi}{m_P^2}\right)^3
 \sqrt{1-\frac{4m_\chi^2}{s_\chi}}
 \left(1+\frac{2m_\chi^2}{s_\chi}\right)|F_P(s_\chi)|^2,
 \label{eq:dalitz}
\end{equation}
where $4m_\chi^2\leq s_\chi\leq m_P^2$ and $F_P(0)=1$. The virtual-photon factor enhances low invariant mass; the endpoint factor suppresses phase space near the parent mass. The transition form factor becomes relevant as the virtuality increases. A full simulation boosts the decay products using the parent meson's momentum distribution.

The resulting accepted mCP yield is not simply twice the total number of mesons times the branching fraction. It includes the probability that either particle intersects the detector after transport. Counting both particles is correct for a flux calculation; counting them as two independent events in a detector with coincidence or event-merging logic may not be. Meson decay sources underlie many neutrino-facility and atmospheric searches \cite{a1806.03310,a2002.11732}.

\subsection{Vector mesons}
For an electromagnetically coupled vector meson $V$, a useful normalization cancels much of the hadronic matrix element:
\begin{equation}
 \frac{\Br(V\to\chi\bar\chi)}{\Br(V\to\ell^+\ell^-)}
 =\eps^2\frac{(1+2m_\chi^2/m_V^2)\sqrt{1-4m_\chi^2/m_V^2}}
 {(1+2m_\ell^2/m_V^2)\sqrt{1-4m_\ell^2/m_V^2}}.\label{eq:vectorbr}
\end{equation}
This assumes a Dirac pair and the same electromagnetic current. It does not remove uncertainty in how many vector mesons are produced or in their forward momentum spectrum. Broad resonances require particular care if a narrow-width treatment is used. The charmonium and bottomonium thresholds create visible changes in some accelerator reach curves.

At a collider, inclusive quarkonium production and quarkonium from heavy-hadron decays can have different spectra. Measured production information is valuable, especially in a limited angular acceptance. At a lower-energy proton facility, available mesons and threshold suppression can change the optimal detector strategy. Comparing facilities only through beam power misses these differences.

\subsection{Drell--Yan and photon fusion}
At sufficiently high invariant mass, a quark and antiquark can annihilate through a virtual photon or $Z$. The hadronic cross section is a convolution,
\begin{equation}
 \sigma(pp\to\chi\bar\chi+X)
 =\sum_{ij}\int\dd x_1\dd x_2\,
 f_i(x_1,\mu_F)f_j(x_2,\mu_F)\,
 \widehat\sigma_{ij}(x_1x_2s).\label{eq:pdfconv}
\end{equation}
The parton distribution functions $f_i$ describe the momentum fractions in the proton. For photon exchange from a quark, the elementary charge factor includes $Q_q^2$ and a color average. Electroweak embedding determines $Z$ couplings. QCD radiation changes the pair's transverse momentum and can affect the acceptance of a small detector.

Photon-initiated production contains a different charge power, typically $\eps^4$ for a pair generated by two photon couplings. It can be relevant for larger charges or special high-photon-flux environments, but should not be assumed dominant in the tiny-charge regime. Hadronic, coherent, and incoherent photon sources must also be defined consistently to avoid double counting.

\subsection{Proton bremsstrahlung and data-driven production}
Radiation in proton-nucleus scattering can produce a virtual photon that converts to mCPs. Modeling this process involves the electromagnetic structure of the proton, hadronic scattering, and the virtuality range. Recent atmospheric studies find that it can significantly change sub-GeV fluxes \cite{a2211.11469}. Updated fixed-target proposals likewise include it \cite{a2512.11027}. The size of the enhancement is therefore a property of a production model and a kinematic region, not a universal multiplier.

An attractive alternative is to use measured dilepton distributions as an empirical handle on virtual-photon production. A 2025 preprint, published in 2026, develops a data-driven mapping to dark-photon and mCP production, including learned differential distributions \cite{a2512.04153}. The central physics is the common electromagnetic current. The method still requires acceptance corrections and care about non-photon contributions to the measured dilepton sample. Data-driven does not mean assumption-free, but it can expose and reduce dependence on an uncertain hadronic generator.

\subsection{Secondary production and detector geometry}
The beam collision point is not always the only relevant source. Neutral particles striking downstream material produce showers, whose secondary particles can radiate or decay into mCPs. A recent forward-LHC calculation finds an additional contribution from the neutral-beam absorber, with a reported roughly 50\% signal-yield increase for sub-0.1 GeV masses in the studied FORMOSA configuration \cite{a2605.13964}. The result concerns that simulation and geometry. It should not be converted directly into a 50\% improvement in charge reach.

\begin{table}[tbp]\centering\small
\begin{tabularx}{\textwidth}{lYYY}\toprule
Channel & Leading charge power & Main kinematic scale & Main modeling input\\\midrule
Lepton nuclear pair emission & $\eps^2$ & Beam energy and recoil & Screening; form factors; shower\\
$P\to\gamma\chi\bar\chi$ & $\eps^2$ & $m_P/2$ & Meson spectrum; transition form factor\\
$V\to\chi\bar\chi$ & $\eps^2$ & $m_V/2$ & Measured leptonic width and production\\
Drell--Yan & $\eps^2$ for photon term & Partonic invariant mass & PDFs; radiation; weak couplings\\
Photon fusion & $\eps^4$ & Photon-pair invariant mass & Photon flux and coherence\\
Proton bremsstrahlung & $\eps^2$ & Hadronic and virtuality scales & Hadronic radiation prescription\\
Secondary showers & Channel dependent & Shower spectra & Material and cascade simulation\\\bottomrule
\end{tabularx}
\caption{Production mechanisms. Powers refer to the minimal electromagnetic amplitude and do not include detection.}
\end{table}

A robust production calculation therefore produces differential spectra at a well-defined surface, with energy, direction, particle multiplicity, and normalization retained. Passing only an integrated yield to a detector simulation can discard exactly the information that controls a forward acceptance or a recoil threshold. Reproducible work should also record the beam exposure, generator settings, meson normalization, and how overlapping channels were separated.

\section{Fixed-target and neutrino-facility searches}\label{sec:beams}
\subsection{The SLAC search and its modern interpretation}
The SLAC millicharge search remains a historical landmark because it combined an intense electron source with a detector optimized for very small ionization signals. Prinz and collaborators reported 95\% confidence limits including $|\eps|<4.1\times10^{-5}$ at $m_\chi=1\MeV$ and $|\eps|<5.8\times10^{-4}$ at $100\MeV$ within their analysis assumptions \cite{ahep-ex9804008}. These are selected points on the reported sensitivity, not a rectangular exclusion covering every intermediate charge and mass.

Its lasting lesson is the value of tailoring the detector to the signal. An ordinary tracking detector may reject a tiny deposit as noise; a dedicated experiment instead uses timing, shielding, and coincidence to search for a sparse response. The large number of beam particles compensates for small production and interaction probabilities. The experiment also illustrates why a beam dump is both a source and a filter: particles produced inside it must still escape. The later transport analysis by Arefyeva and collaborators revisits energy loss and attenuation and modifies the interpretation of the SLACmQ region \cite{a2204.03984}.

\subsection{Why neutrino facilities are useful}
A neutrino beam is commonly generated by energetic protons striking a target, producing mesons whose decays yield neutrinos. The same target can produce neutral mesons and other electromagnetic sources of mCP pairs. A near detector consequently receives both neutrinos and potential new particles, even if the apparatus was designed for oscillation physics.

The mCP signature can be an electron recoil. Unlike a weak interaction, photon exchange favors low recoil energies. The detector's low-energy reconstruction, beam timing, directionality, and background control are therefore decisive. A detector optimized for GeV neutrino interactions can contain useful information at much smaller deposited energies if its readout retains those signals. Published reinterpretations of LSND and MiniBooNE and forecasts for other facilities established the broad potential of this approach \cite{a1806.03310}.

An important distinction is between a collaboration search and an external recast. The latter uses public event counts, spectra, or reported selections to infer a new-particle limit. It can be scientifically powerful, but may have less access to detector correlations and nuisance information. We label this distinction throughout the review. ``Existing experiment'' does not automatically mean ``dedicated mCP result issued by that collaboration.''

\subsection{ArgoNeuT and the double-hit method}
The small liquid-argon time-projection chamber ArgoNeuT demonstrated a particularly instructive strategy: search for two soft deposits aligned with the upstream target. The theory study emphasized that spatial information can compensate for a large low-energy background \cite{a1902.03246}. The subsequent collaboration analysis used $1.0\times10^{20}$ protons on target and found one candidate consistent with background, probing charges roughly $10^{-3}$--$10^{-1}$ over a mass range of order $0.1$--$3\GeV$ \cite{a1911.07996}. These ranges describe the analysis coverage, not a uniform bound at its smallest quoted charge.

For independent rare detectable scatters with mean $\tau$, the probability of at least two is
\begin{equation}
 P_{\geq2}=1-e^{-\tau}(1+\tau)\simeq\frac{\tau^2}{2}.\label{eq:twohit}
\end{equation}
The apparent cost in signal probability can be outweighed by rejecting random deposits that do not point back to the target. However, the detector's position and orientation then become part of the physics analysis. A small alignment uncertainty can move the narrow allowed line through a different set of background clusters. The ArgoNeuT result explicitly discusses this sensitivity.

The method generalizes to segmented scintillators and larger liquid-argon detectors, but the background rejection does not scale trivially with detector volume. A larger volume gives more target electrons and a longer path, but also more possible accidental pairs. Timing, segmentation, and the accepted direction distribution determine the optimum. Studies of three-dimensional segmented detectors at J-PARC examine this tradeoff \cite{a2103.11814}.

\subsection{SENSEI at the NuMI beam}
SENSEI demonstrates the complementary route of an exceptionally small detector with an exceptionally low threshold. Its analysis used the Skipper-CCD data collected in the MINOS cavern at Fermilab in 2020, searching for the ionization from beam-produced relativistic mCPs. No events with three to six electrons were observed in the relevant sample. The published study reports leading limits over approximately $30$--$380\MeV$, with a 95\% confidence construction \cite{a2305.04964}.

The mass of the sensor alone does not predict its sensitivity. A low threshold accesses the part of the electromagnetic recoil spectrum that carries substantial probability. The analysis also incorporates the material response of silicon rather than treating every target electron as a free electron at rest. The resulting collective excitation contribution is an important example of particle physics benefiting from condensed-matter information.

\sourcefig{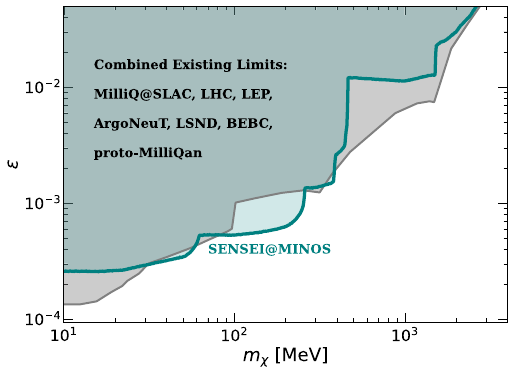}{0.76}{Published SENSEI NuMI-beam exclusion, reproduced from figure~4 of Barak et al., \emph{Search by the SENSEI Experiment for Millicharged Particles Produced in the NuMI Beam}, \cite{a2305.04964}. The cyan curve is a 95\% CL result. Gray comparison limits are those used by that publication, not an updated 2026 combination.}{sensei}

A planned kilogram-scale Skipper-CCD test at NuMI has been studied as an early-science opportunity associated with Oscura development \cite{a2304.08625}. Its published reach is a forecast and depends on installation, exposure, beam history, and low-energy backgrounds. It must not be confused with a result from an operating 10 kg Oscura dark-matter experiment.

\subsection{Historical data can remain useful}
Old beam-dump datasets can probe new models when their original analysis retained the right information. The BEBC WA66 reinterpretation is an example \cite{a2011.08153}. Its strength is that a well-characterized exposure and a low-background signature can remain competitive decades later. Its limitation is the information available for a recast. Geometry, efficiencies, and production models need explicit treatment; a published null result in one channel is not automatically a universal null result for every possible new particle.

This principle also motivates preserving modern detector response, cut definitions, and likelihood information. A small dedicated dataset can become much more valuable when independent researchers can reproduce its interpretation. Theoretical production uncertainties should be documented separately from detector uncertainties so that future improved hadronic calculations can update the former without reconstructing the entire analysis.

\subsection{Missing energy versus downstream scattering}
A missing-energy experiment attempts to reconstruct the ordinary projectile before and after a target interaction and veto visible final-state activity. An mCP pair carrying away sufficient energy can then appear as an imbalance. In contrast, a downstream scattering experiment asks the produced mCP to interact a second time. These are complementary measurements with different charge powers.

NA64 and LDMX mCP studies consider these possibilities, including muon-induced pair emission and vector-meson channels \cite{a1810.06856,a2505.04295}. A dark-photon bound is not automatically an mCP bound: on-shell mediator production followed by decay and nonresonant pair production have different rates and kinematics. The published event selection may also depend on whether a millicharged particle leaves detectable energy in a veto.

\begin{table}[tbp]\centering\small
\begin{tabularx}{\textwidth}{lYYY}\toprule
Example & Search status in cited source & Signal concept & Interpretation caution\\\midrule
SLACmQ & Observed result & Weak ionization after electron dump & Modern transport correction\\
LSND/MiniBooNE & Reinterpretation & Beam-produced electron recoils & Public response and background inputs\\
ArgoNeuT & Collaboration result & Aligned soft doublet & Detector alignment and low-energy efficiency\\
SENSEI@MINOS & Collaboration result & Few-electron ionization & Silicon response and beam exposure\\
BEBC WA66 & Historical-data recast & Scattering in a bubble chamber & Original selection and production\\
NA64$\mu$/LDMX mCP studies & Projection in cited studies & Missing energy or momentum & Specified future exposure and channels\\\bottomrule
\end{tabularx}
\caption{Representative fixed-target evidence, with status tied to the cited papers rather than to the mere existence of the facility. Sources: Refs.~\cite{ahep-ex9804008,a1806.03310,a1911.07996,a2305.04964,a2011.08153,a2505.04295}.}
\end{table}

\section{Collider searches and dedicated low-charge detectors}\label{sec:colliders}
\subsection{Why a high-energy collider can miss a charged particle}
Ordinary collider tracking and triggering are designed for charges comparable to $e$. Reducing the charge reduces ionization, changes track curvature at fixed momentum, and can make the particle fail hit-quality or trigger requirements. The fact that a particle is electrically charged therefore does not guarantee that a general-purpose detector reconstructs it as a conventional track.

At intermediate fractional charges, the appropriate search is for a penetrating track with unusually low ionization. At smaller charges, a dedicated scintillator array can be more sensitive. At still smaller interaction probabilities, the particle is effectively invisible and a recoil object is needed. These are neighboring detection regimes, not three independent definitions of an mCP.

CMS has published a search for fractionally charged particles in 13 TeV proton-proton collisions using $138\,\mathrm{fb}^{-1}$ from 2016--2018 \cite{a2402.09932}. It studies charges between $e/3$ and $0.9e$ and excludes masses up to $640\GeV$ at 95\% CL for its Drell--Yan-like benchmark. The largest excluded mass and the smallest tested charge are different features of the contour, not a single mass-charge point. Its benchmark production, charge choices, and tracking efficiencies must be retained when comparing with a dedicated millicharge detector. A mass limit at one chosen charge cannot be continuously extrapolated to $10^{-3}e$. The low-ionization response changes too strongly for that extrapolation to be justified.

\subsection{The milliQan concept}
The milliQan proposal places a small detector near the CMS interaction point, behind substantial shielding and aligned toward the collision region \cite{a1410.6816,a1607.04669}. Long scintillator bars amplify the chance of collecting a small amount of light. Several aligned layers suppress random sensor noise. Timing distinguishes a traversing particle from unrelated pulses. The conceptual advantage is to exploit the enormous number of LHC collisions with a detector designed for signals that the main apparatus does not target efficiently.

A prototype search using 2018 data corresponding to $37.5\,\mathrm{fb}^{-1}$ at 13 TeV established the method experimentally. It excluded part of the mass-charge plane over masses $20$--$4700\MeV$ and charges approximately $0.006e$--$0.3e$, depending on mass, at 95\% confidence \cite{a2005.06518}. Those numbers describe a contour, not independent lower and upper edges of a box.

The distinction between prototype and full detector matters. A prototype can measure backgrounds and validate reconstruction while having a much smaller geometrical acceptance. A projected full-detector result therefore depends both on increased area and on whether measured background rates extrapolate to the new configuration. The 2021 sensitivity study made explicit design and exposure assumptions for Run 3 and the high-luminosity LHC \cite{a2104.07151}.

\subsection{The Run-3 milliQan result}
The full Run-3 bar-detector analysis uses 2023--2024 proton-proton data totaling $124.7\,\mathrm{fb}^{-1}$ at $\sqrt{s}=13.6\,\mathrm{TeV}$. It employs four layers of scintillator bars, with veto panels and calibrated pulse timing. The two signal regions observed zero and two events, respectively, consistent with the analysis's background treatment. The publication reports improved direct constraints for charges up to $0.24e$ and masses above $0.45\GeV$ in the region reached by its contour \cite{a2506.02251}.

\sourcefig{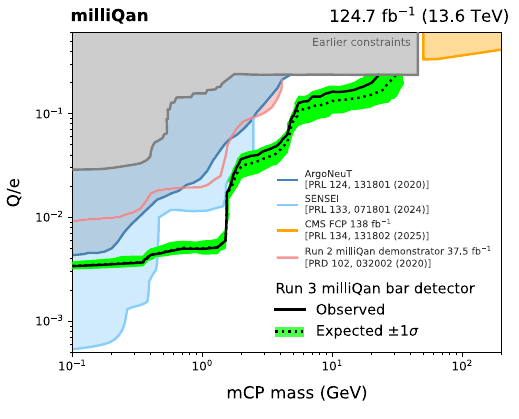}{0.78}{Observed and expected Run-3 milliQan limits, reproduced from figure~1 of Alcott et al., \emph{Search for Millicharged Particles in Proton-Proton Collisions at $\sqrt{s}=13.6$ TeV}, \cite{a2506.02251}. The black lines show the published 95\% CL limits and the green band the expected fluctuation range. Existing limits in the background are the comparison set used by the collaboration.}{milliqan}

The physics lesson is broader than the improved contour. This is a search with measured single-photoelectron response, control data, alignment checks, and a concrete background model. Its sensitivity is therefore qualitatively different evidence from a design curve based on assumed zero background. It also emphasizes the role of production spectra and propagation through rock. The detector does not sample every mCP produced at the LHC; it samples a small, highly selected set of trajectories.

The published result concerns the bar detector and the stated dataset. It should not be described as the final reach of all milliQan detector configurations or of the high-luminosity program. Conversely, an older forecast should not be displayed as if it superseded the observed Run-3 result. A clean comparison shows both with distinct line styles and dates.

\subsection{MAPP and the importance of location}
The MoEDAL Apparatus for Penetrating Particles, MAPP, targets weakly interacting penetrating signatures near the LHCb interaction region. Its geometry, shielding, luminosity, and angular acceptance differ from milliQan. The MAPP-1 phenomenology study gives projected mCP reach under specified production and background assumptions \cite{a2311.02185}. A later Outrigger Detector study explores additional acceptance for heavier particles and intermediate fractional charges \cite{a2508.04896}.

These papers should be read as design and sensitivity studies unless accompanied by a separately verified observed mCP analysis. The cited Outrigger projections assume a background-free scenario and compare integrated luminosities of 30 and $300\,\mathrm{fb}^{-1}$ at interaction point 8. Those exposures are not the same as the multi-ab$^{-1}$ exposures often discussed at ATLAS or CMS. Substituting one for the other would spuriously improve a projection.

The general lesson is geometrical complementarity. A detector with a larger solid angle may outperform a smaller detector despite a less favorable light yield. A detector at a different angle samples different parent-meson and Drell--Yan distributions. Comparing only the smallest advertised charge obscures the mass and source dependence of this competition.

\subsection{FORMOSA and forward production}
The forward region of the LHC receives an intense flux of particles produced near the beam direction. FORMOSA is designed to exploit this flux with scintillation-based millicharge detection. The original study gives projected sensitivity over a wide MeV-to-GeV mass range, and distinguishes the direct mCP parameter plane from a dark-matter scattering interpretation \cite{a2010.07941}.

\sourcefig{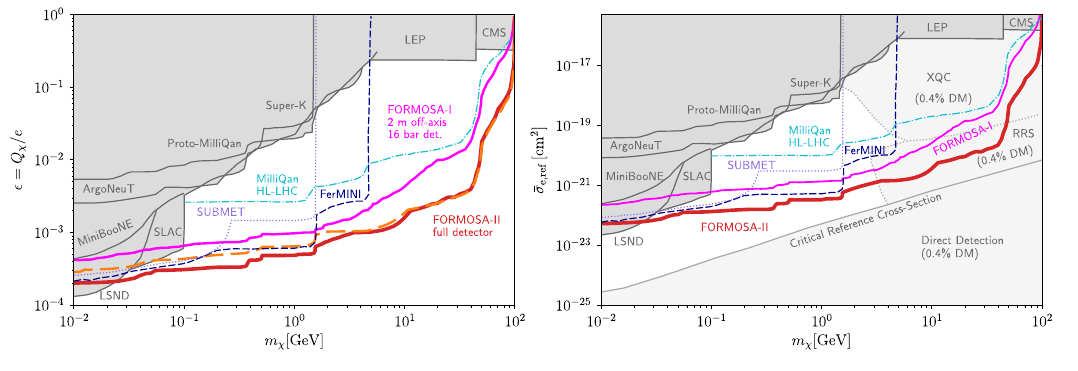}{0.98}{Historical FORMOSA design projections, reproduced from figure~2 of Foroughi-Abari, Kling, and Tsai, \emph{Looking forward to millicharged dark sectors at the LHC}, \cite{a2010.07941}. Figure extracted and resized. These are projections under the paper's event and efficiency assumptions, not observed limits; the right-panel direct-detection comparisons use the indicated dark-matter fractions. Later design and production updates are discussed in the text.}{formosa}

The 2025 European-strategy input describes the detector concept and demonstrator work, including the importance of handling afterpulses from the substantial forward muon flux \cite{a2504.12973}. A demonstrator showing viable background rejection is evidence about feasibility, not yet an exclusion from the proposed full exposure. Secondary-shower production near the forward absorber supplies another update to the flux calculation \cite{a2605.13964}. These developments should inform future projections rather than be silently attached to the numerical reach of the 2021 figure.

\subsection{Lepton colliders and recoil searches}
At an electron-positron collider, a photon radiated from the initial state can tag invisible pair production. The signal is a monophoton plus missing energy, with neutrino production as an irreducible background and lost ordinary particles as potentially important reducible backgrounds. Beam energy fixes the accessible pair invariant mass, while photon energy and angle cuts shape the sensitivity. Studies of BaBar, Belle II, BESIII, and a future super tau-charm facility explore the opportunities \cite{a1909.06847,a2208.03377,a2409.08129}.

A proposed monophoton or mono-pion reach should not be confused with an official mCP result from that experiment. Detector hermeticity, trigger thresholds, and veto efficiency often dominate practical reach. At a discovery level, combining a recoil signature with a dedicated tiny-ionization signal could help establish that missing energy is carried by a weakly charged particle rather than a neutral one.

\section{Reactors, nuclear transitions, and low-energy sources}\label{sec:reactors}
\subsection{A reactor is more than a neutrino source}
Nuclear reactors provide intense photon fields and nuclear de-excitation cascades as well as neutrinos. These photons and transitions can create mCP pairs if the available energy exceeds $2m_\chi$. The relevant flux depends on reactor power, fuel and capture processes, the photon spectrum, and interactions inside the core. It is not obtained by multiplying the neutrino flux by an arbitrary electromagnetic branching fraction.

Early studies used reactor neutrino detectors to constrain mCP production, taking advantage of their low thresholds and proximity to the core \cite{ahep-ph0612203}. Later germanium studies incorporated atomic ionization effects and considered several incident populations \cite{a1808.02719}. Each population requires its own production model: reactor-made mCPs, atmospheric mCPs, and accelerated dark-matter particles are not interchangeable beams.

\subsection{Photon-induced pair production}
A photon can produce a charged pair in the electromagnetic field of a nucleus or electron because the recoiling target can absorb momentum. In contrast, an isolated on-shell photon in vacuum cannot decay to two massive particles while conserving four-momentum. The target's role is kinematic as well as dynamical.

The source rate can be represented schematically as
\begin{equation}
 \frac{\dd\dot N_\chi}{\dd E_\chi}
 =2\int\dd E_\gamma\,\frac{\dd\dot N_\gamma}{\dd E_\gamma}
 \sum_T\int\dd\ell\,n_T(\ell)
 \frac{\dd\sigma_{\gamma T\to T\chi\bar\chi}}{\dd E_\chi},\label{eq:reactorsource}
\end{equation}
with attenuation and shower development included when necessary. The factor of two counts the pair in a one-particle flux convention. This expression is not a complete reactor model; it displays the physical inputs that must be supplied. For isotropic emission from a small source at distance $d$, the flux scales as $1/(4\pi d^2)$, but an extended core and directional shielding require a volume integral.

If production and one rare detector scatter both scale as $\eps^2$, the detected event count scales as $\eps^4$. Lowering threshold is especially powerful for such a Coulomb-enhanced recoil spectrum. On the other hand, decreasing the source-detector distance can increase reactor-associated backgrounds and shielding requirements. The best location is an experimental optimization problem.

\subsection{Skipper-CCD reactor searches}
The CONNIE and Atucha-II experiments used Skipper CCDs to search for reactor-produced mCPs at very low ionization thresholds. Their combined analysis accounts for the silicon response, including a plasmon feature, and reports 90\% CL limits over a broad sub-MeV mass interval \cite{a2405.16316}. The paper examines primary and secondary photon contributions and includes an upper boundary from attenuation. It also shows that combining detectors with different baselines and operating conditions requires their separate responses.

\sourcefig{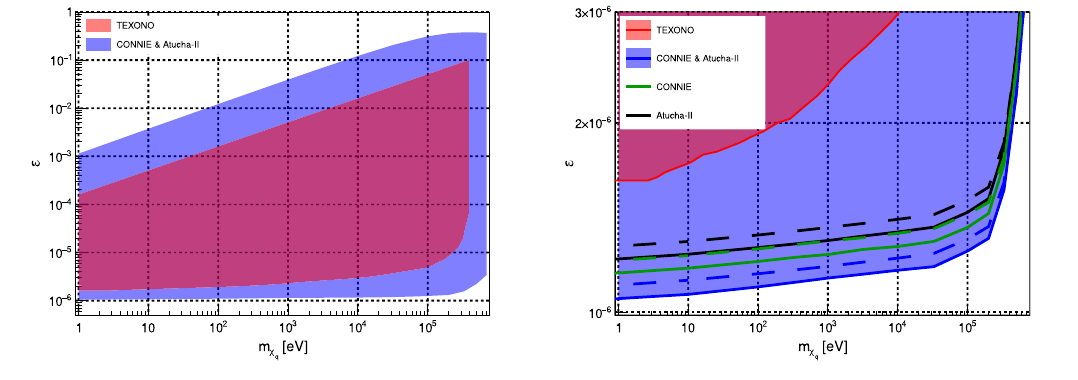}{0.98}{Reactor-produced mCP limits, reproduced from figure~2 of Aguilar-Arevalo et al., \emph{Search for Reactor-Produced Millicharged Particles with Skipper-CCDs at the CONNIE and Atucha-II Experiments}, \cite{a2405.16316}. The confidence level is 90\%. The right panel resolves the experiment-dependent limits and the effect of secondary photons. These contours use the production model of that publication.}{reactor}

A useful pedagogical point is the difference between threshold and threshold efficiency. Being able to distinguish one electron in a calibration does not imply unit signal efficiency for every one-electron event in physics data. Noise rejection, masked pixels, charge diffusion, and selection criteria reduce the accepted exposure. The rate must be convolved with the probability of producing and retaining each electron multiplicity.

Reactor-on versus reactor-off comparisons can suppress stationary backgrounds, but off periods may be shorter and background conditions can change. A statistically sound comparison accounts for exposure normalization and uncertainty in any time-dependent component. A null result can also be interpreted conservatively by bounding the entire observed rate, although it then loses information relative to a validated background subtraction.

\subsection{Nuclear gamma transitions as an additional source}
A nuclear transition can emit a virtual photon that converts to a pair instead of an ordinary photon. Its rate depends on transition energy, multipolarity, and the electromagnetic nuclear matrix element. Internal conversion to ordinary electrons and internal pair creation provide familiar analogies, but replacing an electron pair by an mCP pair requires the correct phase space and charge factor.

A recent study points out the contribution of nuclear gamma cascades, including those associated with $^{239}\mathrm U$, to reactor production. Reinterpreting nearby recoil searches with this source gives particularly relevant bounds in the roughly $0.7$--$2\MeV$ range \cite{a2507.17955}. These are source-model reinterpretations, not newly observed counts from a new detector. Their relation to earlier reactor curves should be explained explicitly, since the difference can arise from production rather than detector performance.

Nuclear sources may also supply relatively well-defined transition energies. That can be advantageous for testing spectral predictions and thresholds. However, the absolute branching rate, environmental photon transport, and background radiation must be established experimentally. A narrow source line does not eliminate the broad distribution of energies within a three-body or virtual-photon conversion process.

\subsection{What can be made robust?}
The most robust reported quantities are often detector-level spectra, calibrated efficiencies, and source-correlated event limits. Turning them into $m_\chi$--$\eps$ curves introduces production and transport assumptions. Publishing the former alongside the latter allows future nuclear calculations to revise the interpretation without losing the experimental result.

For a reactor reinterpretation, an adequate report should identify the photon or transition source, reactor operating conditions, geometry, pair-production prescription, energy and angular distributions, shielding, silicon or germanium response, event selection, and statistical construction. This is a concrete list of physical ingredients, not a demand for a different experiment. It is especially important when comparing two papers that claim orders-of-magnitude coverage in mass but use different source spectra.

\section{Atmospheric and astrophysical particle fluxes}\label{sec:cosmic}
\subsection{The atmosphere is a continuously operating fixed target}
High-energy cosmic rays collide with nuclei in the atmosphere and generate hadronic showers. Neutral meson decays, proton bremsstrahlung, and sufficiently energetic partonic processes can produce mCPs. This source exists independently of whether mCPs constitute dark matter. The flux is set by cosmic-ray data and particle production, followed by transport to the detector \cite{a2002.11732,a2104.13924}.

A schematic atmospheric calculation is
\begin{equation}
 \Phi_\chi(E_\chi,\Omega)=\sum_{i,A}\int\dd E_i\,\dd h\;
 \Phi_i(E_i,h,\Omega)\,n_A(h)\,
 \frac{\dd\sigma_{iA\to\chi+X}}{\dd E_\chi}\,
 \mathcal T(E_\chi,h,\Omega),\label{eq:atmospheric}
\end{equation}
where $h$ labels altitude and $\mathcal T$ represents subsequent propagation. A cascade calculation accounts for interactions and decays of secondary particles rather than treating every primary collision independently. The atmospheric density profile, composition, and energy dependence of the cosmic-ray spectrum influence the result.

Production uncertainties differ across mass. Light mesons dominate some low-mass regimes; proton bremsstrahlung can significantly enhance the sub-GeV flux \cite{a2211.11469}; heavy quarkonia and Drell--Yan extend the reach to larger masses \cite{a2406.01668}. A detector analysis should state which channels it includes. The existence of an atmospheric flux is robust, but its exact size in a narrow energy-angle interval can be model dependent.

\subsection{Single and multiple scattering}
A large water, ice, or liquid-scintillator detector offers a long path and many electrons. A single energetic recoil is relatively easy to recognize but competes with neutrino and radioactive backgrounds. A doublet or a sequence of smaller deposits can provide direction and time-of-flight information. The probability of multiple above-threshold scatters follows a Poisson-like optical-depth description only when the energy and direction remain approximately fixed.

The study of atmospheric single- and multiple-scattering signatures shows how these channels complement one another \cite{a2104.13924}. For a given incident flux, requiring an extra scatter costs a power of the interaction probability but may lower the usable recoil threshold and reduce backgrounds. There is no universal statement that the single-hit or double-hit analysis is always stronger.

The propagation direction also matters. A downward-going particle may encounter a modest overburden, while an upward-going one can cross much of Earth. The latter sample can be strongly attenuated. Earth shadowing can be a discriminant, but it also removes signal. A sky-averaged flux should not be used with an acceptance that assumes isotropic arrival at the detector unless that assumption has been validated.

\subsection{LUX-ZEPLIN's dedicated atmospheric search}
The LZ collaboration performed a dedicated atmospheric-mCP search using its first science-run data, considering meson-decay and proton-bremsstrahlung sources. The signal consists of a hard scatter associated with softer deposits, a topology that differs from the usual isolated nuclear recoil of a WIMP search. The data were consistent with background, and the collaboration set 90\% CL charge limits under the stated flux models \cite{a2412.04854}.

\sourcefig{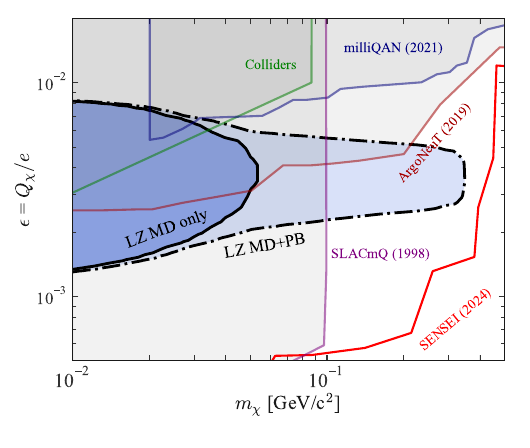}{0.8}{Atmospheric-mCP limits from LZ, reproduced from figure~5 of Aalbers et al., \emph{First Constraint on Atmospheric Millicharged Particles with the LUX-ZEPLIN Experiment}, \cite{a2412.04854}. The 90\% CL contours distinguish meson-only and meson-plus-proton-bremsstrahlung production. They do not assume that the particles are Galactic dark matter.}{lz}

The difference between the two production contours is itself informative. It displays a theoretical source uncertainty rather than a change in observed detector events. Around the representative mass of $300\MeV$, the publication discusses sensitivity to charges of order $0.002e$, with the precise boundary depending on the production scenario. The upper part of a contour can close because transport and the event topology cease to satisfy the analysis assumptions.

This result must not be confused with a conventional LZ dark-matter limit translated using a halo model. Both use the same instrument, but the incident particles, energy distribution, and selection are different. A review that labels both simply ``LZ'' without explaining the source can encourage incorrect combinations.

\subsection{Flux limits from lightly ionizing particles}
MACRO, CDMS, the Majorana Demonstrator, and other instruments have searched for lightly ionizing particles arriving from an unspecified population \cite{ahep-ex0402006,a1409.3270,a1801.10145,a2011.09183}. Such searches can report an upper limit on flux as a function of charge and velocity assumptions. They do not automatically give a mass-charge exclusion: a production model is needed to predict the flux for each mass.

The same warning applies to space-borne fractionally charged particle searches, including DAMPE \cite{a2209.04260,a2602.20519}, and to calorimetric searches such as CUORE \cite{a2406.12380}. Their complementarity is valuable because they probe trajectories and shielding conditions unavailable to underground apparatus. But a model-independent flux statement is a different deliverable from a model-dependent exclusion of a fundamental particle.

\subsection{Cosmic-ray acceleration and boosted dark matter}
A millicharged dark-matter component can scatter on cosmic rays and become relativistic. It may also interact collectively with supernova-remnant plasmas. These possibilities create a source that depends on a pre-existing dark population, unlike atmospheric pair production. The interstellar magnetic field can retain charged particles and modify their residence time \cite{a2010.11190}.

The formation of a Fermi-accelerated population is not guaranteed merely because the particle has charge. A study of supernova-remnant plasma instabilities identifies conditions for rapid isotropization, a necessary step toward acceleration, while explicitly leaving the final accelerated fraction to further work \cite{a2002.04625}. Treating that condition as a measured cosmic mCP spectrum would overstate the result.

Some proposals instead assume decays of heavy dark matter in Earth, the Sun, or the halo into energetic mCPs \cite{a2207.00178,a2401.07617,a2506.07395}. Their predicted reach is conditional on the parent abundance, lifetime, and decay branching fraction. They are useful examples of how neutrino and cosmic-ray detectors can probe new particles, but they should be kept separate from the minimal electromagnetic-production limits.

\section{Precision electromagnetism, bulk matter, and trapped charges}\label{sec:precision}
\subsection{Virtual particles leave effects without being produced}
A charged particle contributes to photon vacuum polarization even when a laboratory cannot create it on shell. At momentum much smaller than its mass, a Dirac mCP gives a decoupling correction whose magnitude scales as
\begin{equation}
 |\Pi(-Q^2)-\Pi(0)|\simeq\frac{\alpha\eps^2}{15\pi}\frac{Q^2}{m_\chi^2},
 \qquad Q\ll m_\chi.\label{eq:vacuumpol}
\end{equation}
The subtraction fixes the measured long-distance electric coupling. At momenta comparable to or larger than the mass, the full loop function is needed. This distinction matters for light species: a heavy-mass expansion cannot be extrapolated to zero mass.

Vacuum polarization modifies atomic energy levels and the electromagnetic force at finite distance. Lamb-shift calculations give constraints in parts of the light-mass regime \cite{ahep-ph0703140}. Precision tests of Coulomb's law offer a related avenue \cite{a0904.1547}. These laboratory constraints are valuable because they do not require a cosmological relic population. Their interpretation nevertheless requires a consistent electromagnetic renormalization convention and the experimental definition of the observable.

Anomalous magnetic moments also receive loop corrections, but extracting a bound requires the full Standard Model prediction and its uncertainties. An mCP is not generically a solution to a reported discrepancy. Models with additional hidden confining dynamics have been studied for the muon magnetic moment \cite{a2106.15626}; they are distinct from adding a single pointlike light fermion. Because precision-theory comparisons change with new calculations and measurements, we do not transplant an old anomaly-based preferred region into a current universal mCP plot.

\subsection{Birefringence, dichroism, and optical probes}
A magnetic field changes photon propagation through charged-particle loops. In the weak-field, low-frequency expansion, the mCP contribution to birefringence scales parametrically as $\alpha^2\eps^4B^2/m_\chi^4$. The expansion requires both the field and the photon kinematics to lie within its validity regime. In particular, the mCP critical field is
\begin{equation}
 B_{c,\chi}=\frac{m_\chi^2}{|\eps|e},\label{eq:criticalfield}
\end{equation}
not the electron critical field. A laboratory field weak for electrons can be strong for a sufficiently light mCP.

Birefringence is a difference in the real refractive indices of polarization modes; dichroism is a difference in their absorption. Photon-induced pair production in an external field can produce the latter. Studies of polarized laser propagation develop these observables for light millicharged fermions \cite{ahep-ph0607118,a0705.4583}. The broader role of helicity in electromagnetic radiation is illustrated by the photon chiral-memory effect, in which spin-dependent interactions can leave a permanent change in the radiation's angular momentum \cite{a2304.05381}. A rotation measurement is not by itself a measurement of electric charge: optical systematics and other new particles can generate related effects.

Strong laser pulses require a time-dependent external-field treatment, with finite pulse duration, geometry, and possibly nonperturbative intensity dependence \cite{a1306.6456,a1608.08879}. A simple Euler--Heisenberg coefficient cannot capture pair thresholds or arbitrary field strengths. This is a useful caution because the apparent $m_\chi^{-4}$ enhancement otherwise suggests unphysical divergent sensitivity as the mass goes to zero.

\subsection{Light shining through a wall}
The phrase ``light shining through a wall'' describes several distinct mechanisms. Ordinary axion or massive-dark-photon proposals involve conversion to a weakly interacting intermediate state and later reconversion. Virtual charged-particle loops can instead mediate a tunneling-like amplitude around the usual opaque-photon picture; magnetic fields can alter this effect \cite{a1203.2533,a1203.4986}. A background of real millicharged particles can also enable photon--dark-photon mixing in a medium even when the dark photon is massless in vacuum \cite{a2305.05684}.

These mechanisms do not share one universal oscillation formula. In the latter case the background density and hidden coupling are part of the signal. In the virtual-loop case there is no need to assume that the mCP constitutes the local dark matter. An experiment's optical layout may be reusable, but its interpretation must identify the actual process.

\subsection{Bulk matter searches}
If stable mCPs bind to ordinary matter, a macroscopic sample can contain a small residual nonintegral charge. Levitated microspheres allow sensitive force measurements while controlling ordinary integer charge. The search of Moore and collaborators found no evidence in a nanogram-scale sample, placing bounds on abundance per nucleon for the material tested \cite{a1408.4396}. Later work improved the accessible abundance range \cite{a2012.08169}.

A bulk-matter bound is directly a statement about the sample. Converting it into a Galactic dark-matter bound requires a history of capture, binding, transport, processing, and retention. A sample with no anomalous charge does not prove that the Universe contains no free mCPs. Conversely, an abundance limit can be powerful in a model where binding and accumulation are demonstrably efficient.

For an attractive nucleus-mCP Coulomb system, a hydrogenic estimate is
\begin{equation}
 E_B\simeq\frac{\mu_{\chi N}(Z\alpha\eps)^2}{2},\qquad
 a_B\simeq\frac{1}{\mu_{\chi N}Z\alpha|\eps|}.\label{eq:ordinarybinding}
\end{equation}
The signs must permit attraction, and electrons screen the nuclear field outside the atom. Finite nuclear size, atomic structure, collisions, and thermal ionization can invalidate this simple estimate. It is a diagnostic of relevant scales, not a complete terrestrial chemistry calculation.

\subsection{Ion traps, accumulation, and Cavendish tests}
A slow thermal population can transfer energy to a trapped ion or perturb a precision electromagnetic device. Ion-trap proposals use sensitive measurements of heating and motional excitation to search for such interactions \cite{a2108.05283}. Their reach depends on the local density and velocity distribution. It cannot be compared directly with a beam bound while silently holding the density fixed to an arbitrary large value.

Recent studies show that an electrified shell can accumulate suitable terrestrial mCP populations and enhance their density inside a protected region \cite{a2510.25834}. A companion analysis reinterprets historical Cavendish tests of Coulomb's law and proposes improved configurations \cite{a2510.25825}. These results concern real ambient charges and their transport, rather than the vacuum-polarization correction in eq.~\eqref{eq:vacuumpol}. The same apparatus can therefore probe qualitatively different physics under different population assumptions.

The enhancement depends on supply, charge sign, diffusion or drift, escape, and self-consistent electric fields. An equilibrium Boltzmann factor $e^{-q\Phi/T}$ can indicate the favored sign but cannot justify unlimited accumulation: finite supply and backreaction eventually matter. The value of these proposals lies in calculating those effects and connecting them to an experimentally controllable geometry.

\begin{table}[tbp]\centering\small
\begin{tabularx}{\textwidth}{lYY}\toprule
Technique & Needs an ambient mCP population? & Primary interpretation\\\midrule
Vacuum polarization / Lamb shift & No & Virtual charged loop\\
Vacuum optical birefringence & No & Photon response in an external field\\
Bulk matter charge & A retained sample population & Abundance per nucleon or sample\\
Ion-trap heating & Yes & Density-weighted scattering rate\\
Electrostatic accumulation & Yes, or a specified continuing source & Transport and field response\\
Cavity Schwinger production & No pre-existing population & Creation and detection by applied fields\\
Medium-assisted dark-photon conversion & Yes & Polarization of a dark plasma\\\bottomrule
\end{tabularx}
\caption{Precision searches grouped by the physical population they require. Similar hardware does not imply the same model assumptions.}
\end{table}

\section{Stars as sources and calorimeters}\label{sec:stars}
\subsection{The energy-loss argument}
A stellar interior is a hot, dense plasma. If a new weakly interacting species is produced and escapes, it carries away energy. The star responds through changes in temperature, nuclear burning, luminosity, or evolutionary lifetime. The resulting bound is obtained by comparing a stellar model with observations; it is not simply a laboratory rate multiplied by the age of a star.

Schematically, a stellar energy equation contains
\begin{equation}
 \frac{\partial L}{\partial m_r}=\epsilon_{\rm nuc}-\epsilon_\nu-\epsilon_\chi
 -T\frac{\partial s}{\partial t},\label{eq:stellarenergy}
\end{equation}
where $m_r$ is enclosed mass, $s$ is entropy per unit mass, and each $\epsilon$ is an energy rate per unit mass. Extra cooling can increase the nuclear burning rate or delay ignition, depending on the evolutionary stage. The sign of a change in surface luminosity cannot be guessed just by saying that particles remove energy.

Stellar mCP constraints are independent of a pre-existing Galactic mCP abundance when thermal production in the star dominates. They are not independent of the particle model: spin, additional interactions, mediator mass, plasma effects, and escape all matter. The classic reviews establish the framework, while modern calculations evolve the star self-consistently \cite{ahep-ph0001179,a1511.01122,a2309.06465}.

\subsection{Plasmon decay}
An electromagnetic excitation in a plasma obeys a modified dispersion relation. Its four-momentum $K=(\omega,\mathbf k)$ can have $K^2>0$, allowing
\begin{equation}
 \gamma^*_{T,L}\to\chi\bar\chi,\qquad K^2>4m_\chi^2.
\end{equation}
For a transverse mode with wavefunction residue $Z_T$, the Dirac-pair width can be written
\begin{equation}
 \Gamma_T=\frac{\alpha\eps^2Z_T}{3}\frac{K^2}{\omega}
 \left(1+\frac{2m_\chi^2}{K^2}\right)
 \sqrt{1-\frac{4m_\chi^2}{K^2}},\label{eq:plasmonwidth}
\end{equation}
on the allowed branch. Longitudinal modes require consistent polarization and residue conventions. The energy emissivity is
\begin{equation}
 Q_\chi=\sum_{a=T,L}g_a\int\frac{\dd^3k}{(2\pi)^3}
 \frac{\omega_a\Gamma_a}{e^{\omega_a/T}-1},\qquad g_T=2,\quad g_L=1.\label{eq:emissivity}
\end{equation}
This expression assumes the final-state occupation is negligible and the excitations can be treated as quasiparticles. A spectral-function treatment extends it where widths and off-shell processes matter.

The plasma frequency therefore sets a useful threshold scale, but it is not a hard universal upper mass for all stellar production. When on-shell plasmon decay closes, off-shell processes, scattering, and electron-positron annihilation can remain. Extrapolating a plasmon-only bound beyond its physical regime can underestimate the mass reach or misrepresent the shape of a contour.

\subsection{The Sun}
The Sun offers a well-observed plasma source: luminosity, helioseismology, and neutrino fluxes jointly test its interior. A self-consistent analysis of minicharged-particle emission found $|\eps|<2.2\times10^{-14}$ at 95\% CL for masses below about $25\eV$ under its assumptions \cite{a1511.01122}. The bound weakens as production becomes kinematically or thermally suppressed. It also presumes the escaping-particle treatment used in the study.

The value of this result is not just the small number. Solar data constrain different aspects of the model, and the calculation includes theoretical and observational uncertainties. The bound is consequently more informative than requiring a guessed exotic luminosity to be smaller than the visible luminosity. At larger coupling, scattering or magnetic effects can change escape, and a different treatment is required.

Some particles produced near escape threshold may remain gravitationally bound to the Solar System, forming a solar basin. A proposed helioscope for such particles explores the possibility of an enhanced local population \cite{a2111.01796}. This is a distinct detection question: the Sun still produces the particles, but their subsequent orbital evolution and electromagnetic interactions determine the flux near Earth.

\subsection{Red giants and the helium flash}
A low-mass red giant develops a dense, partially degenerate helium core. Additional cooling can delay helium ignition, allowing a larger core mass and a brighter tip of the red-giant branch (TRGB). The tip is therefore a sensitive observable for weakly interacting particles. Modeling requires nuclear reactions, composition, distance information, convection prescriptions, and a treatment of the new emissivity.

Fung and collaborators combine improved in-medium production with self-consistent stellar evolution and observations of 15 globular clusters. In their low-mass asymptotic regime, the reported 95\% CL limit is $|\eps|<6.3\times10^{-15}$; the analysis extends to masses below roughly $100\keV$ with a mass-dependent weakening \cite{a2309.06465}. The limiting value should not be applied uniformly up to $100\keV$.

The key methodological advance is feedback. The extra cooling changes the stellar profile, which changes subsequent production. Evaluating a new energy-loss rate on an unmodified standard star can be a useful first diagnostic, but is not equivalent to evolving the star with that loss. The comparison among clusters also constrains whether a preference in one object can plausibly represent a universal new-particle effect.

\subsection{Horizontal and asymptotic giant branches}
Core helium burning defines the horizontal-branch phase, while later helium-shell burning occurs on the asymptotic giant branch (AGB). The two phases have different temperatures and lifetimes. The ratio
\begin{equation}
 R_2=\frac{N_{\rm AGB}}{N_{\rm HB}}\simeq\frac{t_{\rm AGB}}{t_{\rm HB}}\label{eq:r2}
\end{equation}
is approximately a lifetime ratio for a suitable population and selection. New cooling can affect the two phases unequally, so $R_2$ provides information distinct from TRGB brightness.

A 2026 preprint derives an exclusion from the measured $R_2$ ratio, with particularly strong reach in the approximately $10$--$100\keV$ range and charge fractions near $5\times10^{-13}$ in part of that range \cite{a2605.30422}. Its result includes stellar-model variations and exploits the hotter AGB shell. This new analysis should be presented alongside the TRGB result with its own confidence treatment and systematic assumptions, rather than blended into a smooth contour without the underlying data.

\subsection{Late-stage massive stars and the black-hole mass gap}
In hotter late evolutionary stages, the plasma frequency may be much smaller than the temperature. The production hierarchy can shift from plasmon decay to Compton-like processes and then to electron-positron annihilation. Recent calculations provide rates and fits designed for stellar-evolution codes in these regimes \cite{a2604.02419}.

Extra cooling can also modify pulsational pair instability in massive stars and shift the lower edge of the upper black-hole mass gap. A recent study identifies sensitivity to mCPs in an intermediate keV-mass region \cite{a2604.02413}. The interpretation is conditional on the astrophysical inference of the mass-gap edge and on stellar-evolution uncertainties. It is a promising additional probe, not a model-free electric-charge measurement from a gravitational-wave event.

\begin{table}[tbp]\centering\small
\begin{tabularx}{\textwidth}{lYYY}\toprule
Stellar probe & Physical observable & Representative statement & Limitation\\\midrule
Sun & Sound speed and neutrino/luminosity data & $2.2\times10^{-14}$ for $m\lesssim25$ eV, 95\% CL & Solar and escape model\\
TRGB & Brightness at helium ignition & $6.3\times10^{-15}$ at low mass, 95\% CL & Bound is mass dependent\\
HB/AGB ratio & Relative lifetimes & 2026 exclusion near $5\times10^{-13}$ at selected keV masses & Stellar systematics; preprint\\
Massive-star evolution & Pair-instability history & New intermediate-mass reach studied & Mass-gap inference and modeling\\\bottomrule
\end{tabularx}
\caption{Selected stellar benchmarks from Refs.~\cite{a1511.01122,a2309.06465,a2605.30422,a2604.02413}. Numerical values are contextual landmarks, not a common-confidence combined limit.}
\end{table}

\subsection{Escape, trapping, and transport}
The free-streaming luminosity integrates production over the star only if the particles escape carrying their energy. At stronger coupling, scattering can trap them. Energy may then diffuse, be deposited elsewhere, or emerge from a different decoupling surface. The original free-streaming bound no longer applies, but this does not establish that the region is allowed: a transport or structural bound may replace it.

A useful first diagnostic compares a transport mean free path with a relevant scale height, while a full treatment solves for the distribution and energy flux. Additional dark interactions can keep the hidden sector internally coupled even when its coupling to ordinary matter is tiny. A stellar exclusion therefore belongs to a stated escape and interaction model. Treating its high-charge boundary as universal is as misleading as ignoring attenuation in a beam dump.

\section{Supernova production, cooling, deposition, and delayed signals}\label{sec:supernovae}
\subsection{Why supernovae access higher masses}
A newly formed proto-neutron star is much hotter than the Sun or a red-giant core. It can produce MeV-scale and heavier particles through plasma excitations, nucleon-related bremsstrahlung, and electron-positron annihilation. The high density also makes transport crucial. A particle can be easy to produce and difficult to escape.

The observed neutrino burst from SN 1987A provides an energy-loss test. If a new species carries away too much energy in a freely escaping channel, it can alter the cooling history and the neutrino signal. Modern dark-sector analyses discuss production, in-medium effects, and trapping in detail \cite{a1803.00993}. The resulting constraint depends on the proto-neutron-star profiles and on how the observed burst is translated into an allowed exotic luminosity.

It is therefore misleading to quote ``the supernova limit'' as a single exact number. A commonly encountered sensitivity scale is $|\eps|\sim10^{-9}$ in portions of the relevant mass range, but the contour, upper trapping boundary, and uncertainty depend on the model. Different authors may treat temperature profiles, degeneracy, emission channels, and transport differently. These differences are scientifically meaningful, not merely plotting choices.

\subsection{Production channels and degeneracy}
Electrons can be strongly degenerate in a supernova core. Available initial and final states must include Fermi-Dirac factors and Pauli blocking. Positron abundance depends on temperature and chemical potential. A process with a simple vacuum threshold may still be suppressed because the plasma lacks the required initial states.

A general energy-emission integral has the structure
\begin{equation}
 Q=\int\!\prod_i\frac{\dd^3p_i}{(2\pi)^3,2E_i}
 (2\pi)^4\delta^{(4)}\!\left(\sum p_{\rm in}-\sum p_{\rm out}\right)
 |\mathcal M|^2 E_{\rm carried}\,
 \prod_{\rm in}f_i\prod_{\rm out}(1\pm f_i),\label{eq:collisionintegral}
\end{equation}
with symmetry factors, internal-state sums, and normalization chosen for the process. The plus sign applies to bosonic stimulation and the minus sign to fermionic blocking. This expression explains why replacing all densities by their classical values can fail.

The relative importance of plasmon decay and continuum pair production changes with mass. The low-energy-supernova study of Ref.~\cite{a2408.04953} includes plasmon decay, proton bremsstrahlung, and electron-positron annihilation and emphasizes the importance of the latter at higher mCP masses. It also discusses potentially relevant pion processes with substantial uncertainty. A plasmon threshold does not terminate every supernova constraint.

\subsection{Cooling versus energy deposition}
An escaping particle can cool the core and subsequently deposit energy in the stellar envelope or mantle. A low observed explosion energy can therefore constrain energy transfer even when a conventional cooling criterion is not the strongest one. Schematically,
\begin{equation}
 E_{\rm dep}=\int\dd t\,\dd E\;
 \frac{\dd\dot N_\chi}{\dd E}\,E\,
 P_{\rm escape,core}(E)\,f_{\rm deposited}(E).\label{eq:deposition}
\end{equation}
The deposited fraction is not always $1-e^{-\tau}$ with a total scattering optical depth: small-angle collisions may transfer only a fraction of the energy. A transport energy-loss calculation is needed.

The low-energy-supernova analysis reports particularly strong sensitivity over approximately $12$--$170\MeV$ in its model \cite{a2408.04953}. The low-energy explosion argument also uses the core model and deposited-energy budget developed for radiative particle decays in Ref.~\cite{a2201.09890}. These bounds rely on an explosion-energy budget and mantle profile, which are different assumptions from the SN 1987A neutrino-cooling argument. Combining them is useful, but drawing one curve labeled ``SN'' hides that distinction.

In a trapping regime, particles can still transport energy diffusively. A sharply imposed boundary between ``escapes'' and ``does nothing'' can be inaccurate. The relevant decoupling surface depends on both absorption and transport, and a dark sector with self-interactions may behave differently from one containing only a freely streaming fermion. In particular, self-interacting millicharged particles coupled to a massless dark photon can leave the core as a relativistic fluid, modifying trapping-regime bounds and enabling constraints from low-energy supernovae \cite{a2404.07714}. A complementary calculation of diffusive energy transfer for feebly interacting particles finds reduced energy deposition outside the proto-neutron star in the axion-photon case \cite{a2503.13653}. Quantitative work should separate the optical depth for changing direction, the energy-loss length, and chemical equilibration.

\subsection{Direct detection of supernova-produced mCPs}
Rather than infer mCPs from missing stellar energy, one can search for particles arriving at Earth. A 2026 proposal studies electron-recoil signals from supernova-produced mCPs in detectors including XENONnT, JUNO, DUNE, and Hyper-Kamiokande \cite{a2606.11310}. Its novelty is to exploit the delayed arrival of massive particles relative to a relativistic neutrino burst. The event predictions are conditional on a supernova scenario and propagation assumptions; they are not an observed flux.

For a relativistic particle of mass $m$ and energy $E$ traveling a distance $D$ along the same path as light,
\begin{equation}
 \Delta t=D\left(\frac1v-1\right)\simeq\frac{D}{2}\frac{m^2}{E^2}.\label{eq:tof}
\end{equation}
Restoring units,
\begin{equation}
 \Delta t\simeq1.63\,\mathrm{yr}
 \left(\frac{D}{10\,\mathrm{kpc}}\right)
 \left(\frac{m}{0.1\MeV}\right)^2
 \left(\frac{10\MeV}{E}\right)^2.\label{eq:tofnum}
\end{equation}
This example shows that ``delayed'' can mean much longer than the seconds-long neutrino burst. A spectrum of energies produces a broad arrival-time distribution. The emission duration, gravitational effects near the source, scattering, and magnetic deflection may further modify it. Equation~\eqref{eq:tof} isolates only the special-relativistic straight-line contribution.

\originalfig{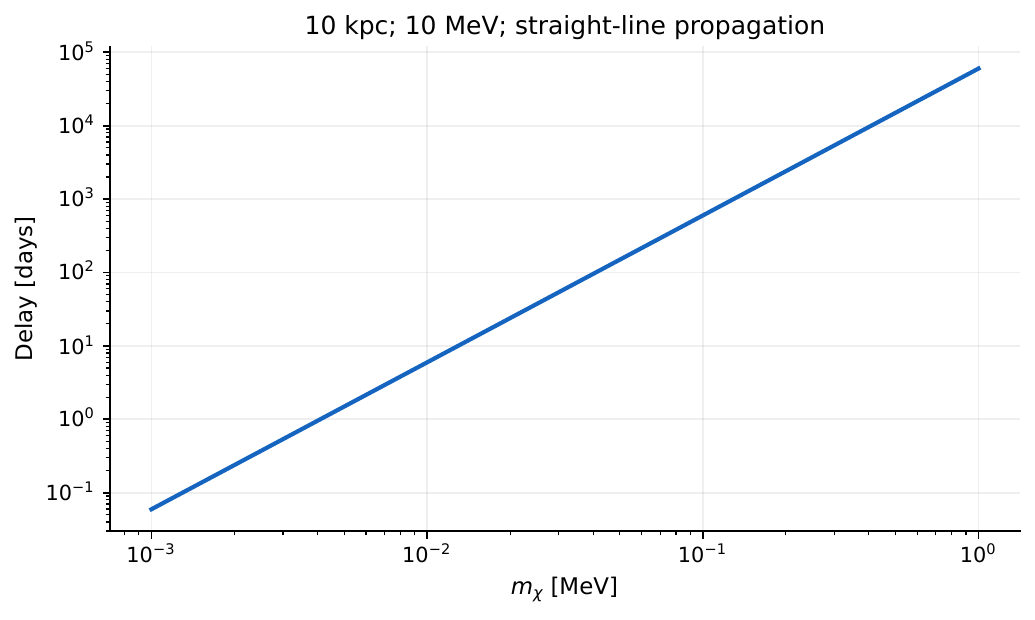}{0.88}{Original straight-line time-of-flight illustration from eq.~\eqref{eq:tof}, for $D=10$ kpc and $E=10$ MeV. The curve does not include magnetic bending, scattering, or a supernova emission spectrum and is not an event-rate forecast.}{delay}

\subsection{Magnetic fields and arrival directions}
A charged particle follows a curved path in a magnetic field. Even a tiny charge can matter across Galactic distances. Whether the straight-line delay is adequate depends on rigidity $p/(|\eps|e)$, field coherence length, and integrated path. A highly relativistic mCP can be weakly deflected in one model and diffusively transported in another. A delayed-signal search should therefore state the propagation model alongside the source spectrum.

A detection opportunity following a nearby supernova has a different statistical structure from a steady-state search. The known source direction and burst time reduce some backgrounds, but a years-long delay broadens the observing window. One should compute the joint energy-time-angle distribution, not select a single time delay and then multiply a total flux by a detector cross section.

\subsection{What future supernova data could establish}
A well-observed Galactic supernova could provide neutrino spectra, timing, electromagnetic evolution, and possibly gravitational-wave information. These data can constrain the stellar environment and support several complementary mCP tests. A cooling anomaly alone would not uniquely identify a millicharge; many new weakly interacting species can remove energy. A correlated recoil population with electromagnetic scattering and a mass-dependent delay would be much more discriminating.

The practical goal is to prepare response models and search windows before such an event. Detector thresholds, long-term stability, background monitoring, and data retention can matter as much as detector mass. Forecasts should report both the source scenario and the probability of obtaining the required nearby event, rather than treating the source as guaranteed during an experiment's lifetime.

\section{Production in the early Universe}\label{sec:thermal}
\subsection{Expansion competes with interaction}
A reaction can maintain equilibrium only if it acts rapidly compared with cosmic expansion. During radiation domination,
\begin{equation}
 H(T)=1.66\sqrt{g_*(T)}\frac{T^2}{M_{\rm Pl}},\qquad
 s(T)=\frac{2\pi^2}{45}g_{*s}(T)T^3.\label{eq:hubble}
\end{equation}
The effective numbers $g_*$ and $g_{*s}$ count energy and entropy degrees of freedom, respectively. They are equal only under suitable equilibrium and temperature assumptions. The relation between time and temperature changes when species become nonrelativistic or a nonstandard component dominates expansion.

For relativistic electromagnetic pair production, a useful scaling is $\sigma\sim\alpha^2\eps^2/T^2$, hence $\Gamma\sim\alpha^2\eps^2T$. The ratio
\begin{equation}
 \frac\Gamma H\sim\frac{\alpha^2\eps^2M_{\rm Pl}}{1.66\sqrt{g_*}\,T}\label{eq:gammaH}
\end{equation}
can grow as the Universe cools while the relevant particles remain relativistic. This behavior differs from many heavy-mediator interactions. A sector that was decoupled at very high temperature can come into contact later. Thresholds, plasma effects, and annihilation then determine whether that trend continues.

\originalfig{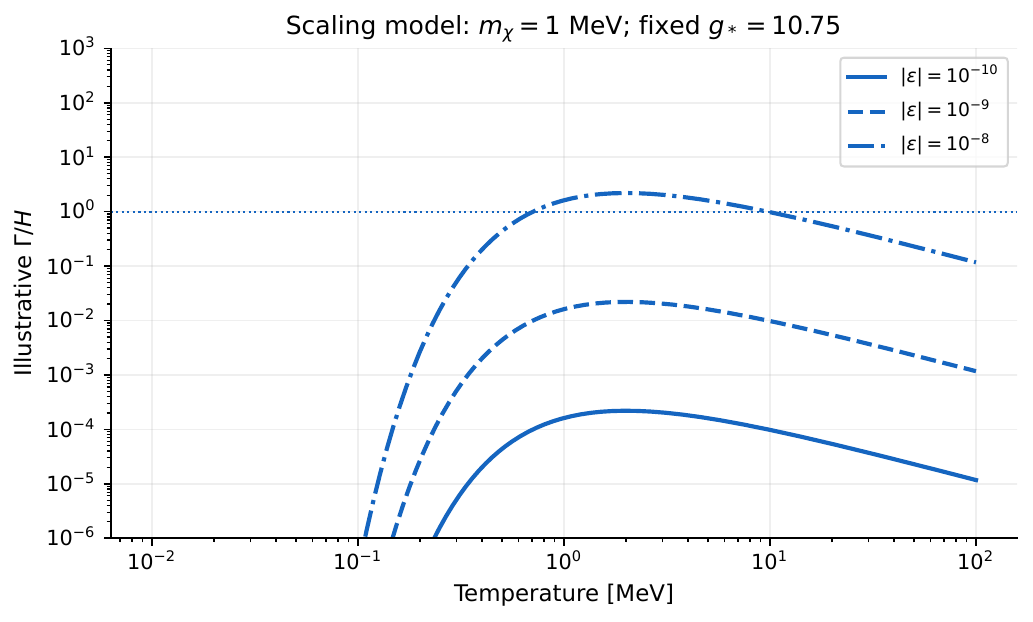}{0.9}{Original scaling illustration of eq.~\eqref{eq:gammaH}, multiplied by an explicitly chosen $\exp(-2m_\chi/T)$ threshold suppression. The fixed $g_*=10.75$, omitted order-unity collision factors, and simple exponential make this a teaching model, not a thermalization bound or relic-density calculation.}{thermalization}

The criterion $\Gamma/H\sim1$ is a diagnostic rather than a complete solution. Number-changing reactions determine chemical equilibrium; elastic scattering can maintain kinetic equilibrium without fixing number density. Internal dark interactions can equilibrate the hidden sector at a temperature different from the visible one. These are three different notions of thermal contact.

\subsection{Boltzmann equations and counting conventions}
Let $n=n_\chi+n_{\bar\chi}$ for a charge-symmetric Dirac population. If the annihilation cross section refers to one $\chi\bar\chi$ pair,
\begin{equation}
 \dot n+3Hn=-\frac{\langle\sigma v\rangle}{2}
 (n^2-n_{\rm eq}^2),\label{eq:boltzmanntotal}
\end{equation}
when the bath remains in equilibrium and no other channels need separate treatment. The factor of one half follows because $n_\chi=n_{\bar\chi}=n/2$ and each annihilation removes two particles. A convention that tracks only $n_\chi$ has a different-looking equation but the same physics. This factor is a frequent source of discrepancies between relic calculations.

Define the yield $Y=n/s$ and $x=m_\chi/T$. Entropy conservation removes the dilution term, giving, for constant $g_{*s}$,
\begin{equation}
 \frac{\dd Y}{\dd x}=-\frac{s\langle\sigma v\rangle}{2Hx}
 (Y^2-Y_{\rm eq}^2).\label{eq:yield}
\end{equation}
A varying entropy degree count multiplies the right-hand side by $1+T\,\dd\ln g_{*s}/(3\dd T)$. Additional sources, decays, asymmetries, and hidden temperatures require a larger system. Simply changing $H$ while retaining an inconsistent temperature evolution is not a valid nonstandard-history calculation.

\subsection{Freeze-out}
In freeze-out, the species initially tracks equilibrium. As the temperature falls below its mass, the equilibrium density drops exponentially; eventually reactions cannot keep up with expansion. A residual abundance remains. The familiar inverse relation between relic abundance and annihilation cross section is useful, but thresholds and velocity dependence can make a simple constant-cross-section estimate inaccurate.

For a pure Dirac mCP above the electron threshold, annihilation to $e^+e^-$ begins at order $\alpha^2\eps^2/m_\chi^2$. Below that threshold, the two-photon channel is more suppressed in charge. Scalar annihilation through a vector current can be velocity suppressed. Studies of MeV mCP relics illustrate how these details affect the abundance and its consistency with other constraints \cite{a1609.07773}.

A kinetic-mixing sector may instead annihilate efficiently to dark photons, controlled by $\alpha_D$. This can reduce the visible charged relic while creating dark radiation. The hidden photons then have their own temperature and contribute to the expansion rate. A small visible charge does not establish a large relic, and efficient annihilation does not establish cosmological safety: the energy must go somewhere.

\subsection{Freeze-in}
In freeze-in, the coupling is so small that the population never equilibrates with the visible bath. Starting from a negligible initial abundance, rare reactions gradually populate it. The framework was developed systematically for feebly interacting massive particles in Ref.~\cite{a0911.1120}. For mCPs, electromagnetic pair production and plasma processes can be important sources.

If $\gamma_{\rm pair}$ is the number of pair-producing reactions per unit volume and time and inverse reactions are negligible,
\begin{equation}
 \dot n+3Hn=2\gamma_{\rm pair},\qquad
 \frac{\dd Y}{\dd T}=-\frac{2\gamma_{\rm pair}}{sHT}
 \left(1+\frac{T}{3g_{*s}}\frac{\dd g_{*s}}{\dd T}\right).\label{eq:freezein}
\end{equation}
For the relativistic scaling $\gamma_{\rm pair}\propto\eps^2\alpha^2T^4$, the source integral can be infrared dominated: production accumulates toward the lowest temperature at which the relevant channel remains effective. The electron threshold and plasma evolution can then be more important than an arbitrarily high reheating temperature.

Plasmon decay can substantially alter the production of light dark matter compared with a vacuum annihilation-only treatment \cite{a1902.08623}. The final momentum distribution can also differ, affecting free streaming and direct detection. An integrated yield alone is insufficient when an observable depends sensitively on particle velocities.

Once the total yield is known,
\begin{equation}
 \Omega_\chi h^2=\frac{m_\chi s_0Y_\infty}{\rho_c/h^2}
 \simeq2.74\times10^8\left(\frac{m_\chi}{\GeV}\right)Y_\infty.\label{eq:omegaY}
\end{equation}
Here $Y$ counts particles plus antiparticles. The numerical conversion uses present entropy and critical-density normalizations; it is not a production prediction. A result that counts only one sign must include the other population consistently.

\subsection{Hidden thermalization, reannihilation, and dark radiation}
Freeze-in from the visible sector does not imply that hidden particles never interact with one another. If $\alpha_D$ is large enough, the injected population can thermalize internally or annihilate into dark photons. Its eventual abundance can then depend on both the injection rate and the hidden temperature. A two-temperature evolution is often necessary.

The dark-radiation analysis of Vogel and Redondo follows the interplay between mCPs and hidden photons and shows why $g_D$ affects cosmological bounds \cite{a1311.2600}. More recent work on an irreducible cosmic millicharge background compares direct-charge and kinetic-mixing scenarios and their dependence on reheating \cite{a2308.07951}. ``Irreducible'' in this context means production within a specified cosmological setup; it is not a theorem that every possible pre-BBN history produces an identical abundance.

A recent direct-detection study uses the freeze-in population itself as a target rather than requiring mCPs to make up all dark matter \cite{a2407.21096}. This connects a small abundance to an experimentally interesting coupling. The sensitivity still depends on the production history, phase-space distribution, and material response. It should not be advertised as fully independent of cosmology.

\subsection{Reheating, entropy dilution, and nonthermal initial conditions}
If the highest temperature of the radiation bath lies below an important production threshold, the abundance can be suppressed. A period of matter domination changes expansion, while late entropy release dilutes previously produced particles. Decays of a heavier field can populate mCPs nonthermally. These possibilities can alter or evade a bound derived for standard radiation domination, but they require a complete history compatible with nucleosynthesis and other observations.

For ultralight bosons, misalignment provides another origin: a coherent field initially displaced from its minimum begins oscillating when its dynamical timescale becomes comparable to expansion. A concrete millicharged realization has been studied \cite{a2112.11476}. Gauge charge, compensating charge, plasma response, and resonant instabilities make this less automatic than the simplest neutral-scalar example. We return to those issues in section~\ref{sec:ultralight}.

\lesson{Cosmological conclusion}{A point in the mass-charge plane does not determine an abundance until one specifies the interactions and thermal history. Conversely, making the abundance small does not remove laboratory production or stellar emission constraints that create their own particles.}

\section{Cosmological constraints and cosmic-dawn phenomenology}\label{sec:cosmology}
\subsection{Radiation density and the meaning of effective neutrino number}
After electron-positron annihilation, the radiation density is conventionally written
\begin{equation}
 \rho_{\rm rad}=\rho_\gamma\left[1+\frac78\left(\frac4{11}\right)^{4/3}\Neff\right].\label{eq:neff}
\end{equation}
This parameter describes radiation energy relative to a reference neutrino temperature; it is not simply the number of neutrino flavors. A hidden sector can increase radiation directly, and interactions can alter photon and neutrino temperatures, potentially changing the inferred $\Neff$ in either direction.

For a relativistic decoupled species at temperature $T_D$, with $g_{*,D}$ including the fermionic $7/8$ weight,
\begin{equation}
 \Delta\Neff=\frac47g_{*,D}\left(\frac{T_D}{T_\nu}\right)^4
 =\frac47g_{*,D}\left(\frac{11}{4}\right)^{4/3}
 \left(\frac{T_D}{T_\gamma}\right)^4,\label{eq:dneff}
\end{equation}
where the second equality assumes the standard late-time temperature ratio. A massless dark photon has $g_{*,D}=2$; a relativistic Dirac fermion including antiparticles has $g_{*,D}=7/2$. If the fermion is nonrelativistic, it must not be counted as radiation using this expression.

\originalfig{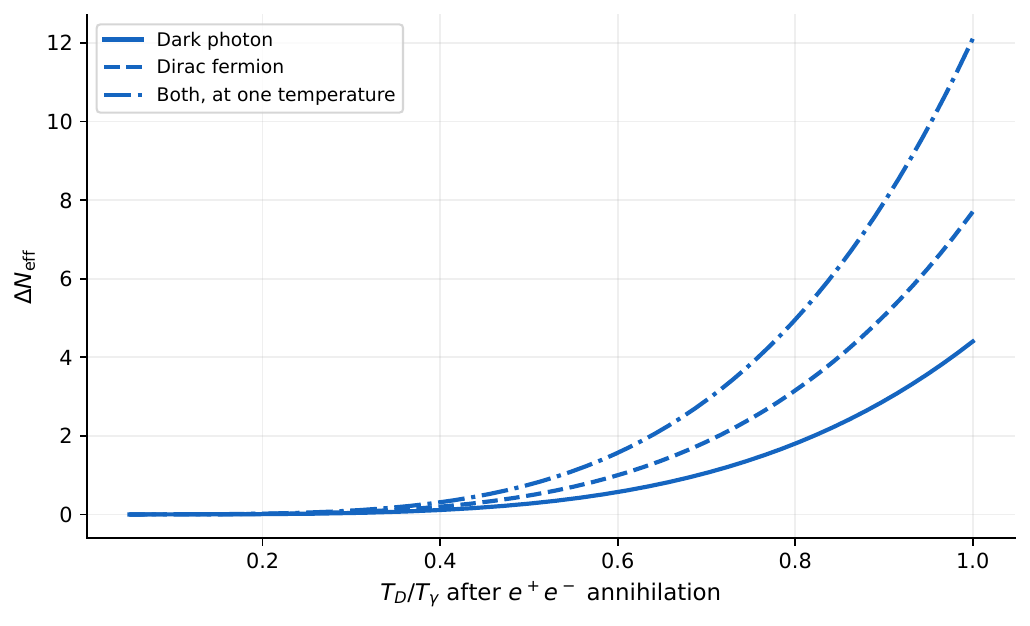}{0.9}{Original evaluation of eq.~\eqref{eq:dneff} for a relativistic dark photon, a Dirac particle-antiparticle population, and both at a common hidden temperature. The plot assumes the standard neutrino-to-photon temperature ratio and does not impose a cosmological likelihood.}{darkradiation}

If a hidden sector decouples before a visible species annihilates, visible entropy release heats photons relative to it. Separate entropy conservation gives temperature ratios involving $g_{*s}^{1/3}$. Dark annihilations can heat dark photons in the opposite direction. Tracking both effects is essential in a massless-dark-photon model \cite{a1311.2600}. Assigning $T_D=T_\gamma$ at all times generally overstates or understates the radiation density.

\subsection{Big-bang nucleosynthesis}
The primordial light-element abundances depend on the expansion rate, weak neutron-proton conversion, neutrino spectra, and baryon-to-photon ratio. A thermally populated mCP can change expansion or transfer entropy after neutrinos decouple. If it annihilates into electromagnetic particles, it heats photons relative to neutrinos; if other channels are open, the outcome differs. More broadly, axion--SU(2) inflation provides examples in which chiral gravitational waves source lepton asymmetry through the gravitational anomaly; the same framework also studies fermion production and backreaction and the generation of dark fermions through spontaneous CP violation. An SU(2)$_R$-axion construction connects the gauge anomaly to visible-sector asymmetry and right-handed-neutrino dark matter \cite{a1604.03327,a1604.06520,a1905.09258,a1909.11545,a2012.11516,a2103.14611}. These mechanisms are distinct from thermal mCP cosmology, but help place the review's particle-production and asymmetry discussion in context.

Therefore a BBN mass bound is not purely a kinematic lower limit on the existence of a charged particle. It presumes that the particle was populated and remained coupled in a particular way. Nonthermal production, a small fraction, or additional annihilation channels can modify the conclusion, but must be checked with coupled abundance and temperature evolution. The modern low-mass thermal-dark-matter analysis of Ref.~\cite{a2310.06611} explicitly follows several sectors and discusses implications for millicharged cosmic-dawn models.

BBN and CMB constraints are related but not identical. A species can be relativistic during nucleosynthesis and nonrelativistic at recombination; energy injection and temperature ratios can evolve between the two epochs. A correct analysis propagates the entire history rather than applying one constant $\Delta\Neff$ to both automatically.

\subsection{Baryon drag and acoustic oscillations}
Charged dark matter exchanges momentum with ordinary ions and electrons. If the exchange is sufficiently rapid, the charged component participates in the acoustic motion of the baryon-photon plasma. This alters the CMB temperature and polarization spectra and the growth of matter perturbations. Early dedicated studies used WMAP and Planck data to constrain such a component \cite{ahep-ph0311189,a1310.2376}.

A simplified pair of Euler equations illustrates the effect:
\begin{align}
 \dot\theta_\chi&=\cdots+R_\chi(\theta_b-\theta_\chi),\\
 \dot\theta_b&=\cdots+\frac{\rho_\chi}{\rho_b}R_\chi(\theta_\chi-\theta_b),\label{eq:drag}
\end{align}
Here, $\theta_\chi=i\mathbf{k}\cdot\mathbf{v}_\chi$ and
$\theta_b=i\mathbf{k}\cdot\mathbf{v}_b$ are the Fourier-space
velocity divergences of the millicharged and baryonic fluids,
respectively, where $\mathbf{k}$ is the comoving wave vector
and $\mathbf{v}_\chi$ and $\mathbf{v}_b$ are their peculiar
velocities. The quantities $\rho_\chi$ and $\rho_b$ denote
their respective background energy densities, and $R_\chi$
is the momentum-transfer rate experienced by the millicharged
component due to scattering with baryons. An overdot denotes
a derivative with respect to conformal time. The factor
$\rho_\chi/\rho_b$ ensures momentum conservation between
the two fluids. The omitted terms include expansion, gravity, pressure, and photon coupling, and the precise time convention is absorbed into $R_\chi$. The reciprocal density factor enforces momentum conservation. The drag coefficient is a thermal average of a momentum-transfer cross section, not a total Coulomb cross section.

Because Coulomb scattering grows strongly at low velocity, the relative bulk velocity between baryons and dark matter matters as well as their temperatures. Improved treatments show why a naive linear or fixed-velocity substitution can misestimate the constraint \cite{a1311.2937,a1808.00001}. A quoted limit on an interacting fraction applies to the coupling regime studied; it is not a universal upper bound on every species called millicharged.

Two numerical landmarks help put this statement in perspective. The early Planck analysis of Ref.~\cite{a1310.2376} obtained $\Omega_{\rm mCP}h^2<0.001$ at 95\% CL in its tightly coupled regime and baseline cosmology. Dividing by a reference total dark-matter abundance $\Omega_{\rm DM}h^2=0.12$ gives a fraction below approximately $0.8\%$ in that historical analysis. The division does not turn it into a new fit to present-day CMB data.

The improved relative-velocity analysis of Boddy and collaborators used Planck 2015 data and parameterized proton scattering as $\sigma_T=\sigma_0v^n$, with $v$ in units of $c$ \cite{a1808.00001}. For all dark matter interacting, $n=-4$, and masses below about $10\MeV$, it reported $\sigma_0<1.7\times10^{-41}\,\mathrm{cm}^2$ at 95\% CL. When less than roughly $0.4\%$ of dark matter interacts, that analysis permits a tightly coupled branch and loses its upper-cross-section constraint. This does not mean that every charge is allowed below a universal fraction of $0.4\%$: laboratory production, stellar emission, relic history, and other cosmological observables still apply. Mapping $\sigma_0$ to $\eps$ also requires the Coulomb logarithm, ionized target content, and mass dependence. The complementary early-Universe analysis in Ref.~\cite{a1803.09734} compares CMB anisotropy, spectral distortion, and late thermal-history information.

\subsection{Matter power, free streaming, and late energy injection}
A light species produced with a nonthermal momentum distribution can suppress small-scale structure through free streaming. Its mass alone does not determine whether it behaves as cold, warm, or hot matter. The production spectrum, redshifting, collisions, and fractional abundance all enter. For a subdominant component, the effect can be smaller than for an all-dark-matter thermal relic of the same mass.

Annihilation into visible particles can inject energy during or after recombination, changing ionization and heating. The rate scales as the product of particle and antiparticle densities, and hence approximately as $f_\chi^2$ for a symmetric component with fixed total dark-matter density. However, velocity dependence, bound states, and an asymmetry can change the history. A limit on $f_\chi^2\langle\sigma v\rangle/m_\chi$ cannot be turned into a charge bound without specifying the annihilation channel and energy deposition.

Light charged particles can also distort the CMB spectrum through production or interactions with photons. Earlier analyses of photon-photon production emphasized this possibility \cite{ahep-ph0703144}. Background magnetic fields introduce additional model-dependent propagation effects \cite{a0909.0649,a1704.01894}. These constraints address distinct observables and should not be counted as independent if they are derived from the same data and assumptions.

\subsection{The 21-cm signal and the EDGES episode}
Neutral hydrogen's hyperfine transition probes the thermal and radiative state of the gas at cosmic dawn. In a simplified homogeneous treatment, the observed differential brightness temperature contains the factor
\begin{equation}
 T_{21}\propto x_{\rm HI}\left(1-\frac{T_\gamma}{T_s}\right),\label{eq:21cm}
\end{equation}
where $T_s$ is the spin temperature and $x_{\rm HI}$ the neutral fraction. The gas temperature, radiation backgrounds, and coupling of spin and kinetic temperatures determine the signal. A deeper absorption feature can result from colder gas or a stronger radiation background, among other possibilities.

A small charged dark-matter component can cool baryons through scattering, provided its thermal capacity and coupling are appropriate. Mu\~noz and Loeb introduced a prominent realization \cite{a1802.10094}. Subsequent studies imposed CMB, relic-density, and other constraints, substantially narrowing simple explanations \cite{a1803.03091,a1807.11482,a1903.09154}. Multi-component dark-sector interactions can change the allowed region \cite{a1908.06986}; additional annihilation channels also alter the thermal consistency conditions \cite{a2310.06611}.

The EDGES absorption claim is not established evidence for mCPs. Independent global-signal work, including SARAS 3 analyses, challenges the simple interpretation of the claimed profile and constrains astrophysical models \cite{a2212.00464}. Foreground modeling and instrumental calibration are central. A review should preserve the scientific value of the proposed cooling mechanism without presenting an unconfirmed anomaly as a discovery or a mandatory parameter target.

There is also a useful thermodynamic check. A tiny number of very heavy particles has little heat capacity per unit dark-matter mass compared with a larger number of lighter particles. A model must cool baryons by transferring energy into an actual reservoir; increasing a cross section cannot compensate indefinitely for an insufficient reservoir. A second dark component can change that conclusion because it changes where the energy ultimately goes.

\subsection{A cosmological interpretation checklist}
Table~\ref{tab:cosmologyinputs} collects the information needed to interpret each class of cosmological constraint. The first task is to identify the observable and the population it tests. A parameter region consistent with one row may still fail another, but the comparison should retain the relevant thermal history and particle content.
\begin{table}[htbp]\centering\small
\begin{tabularx}{\textwidth}{lYY}\toprule
Observable & Main extra input & What cannot be assumed automatically\\\midrule
BBN abundances & Temperatures, equilibrium, annihilation & A universal lower mCP mass\\
CMB radiation density & Hidden entropy and relativistic content & One new species equals one neutrino\\
CMB drag & Fraction, velocity average, plasma screening & A charge-only limit independent of abundance\\
Small-scale structure & Momentum distribution and fraction & Thermal-relic mapping for freeze-in\\
Annihilation heating & Symmetry, channels, deposition & An unsuppressed $s$ wave for all spins\\
21-cm absorption & Gas/radiation history, heat capacity & EDGES as confirmed new-particle evidence\\
Spectral distortion & Photon and field history & Equivalence to anisotropy constraints\\\bottomrule
\end{tabularx}
\caption{The extra information behind cosmological exclusions. These inputs should accompany every cosmology-colored region in a mass-charge plot.}\label{tab:cosmologyinputs}
\end{table}
\FloatBarrier

\section{Dark matter in halos, Earth, and the Sun}\label{sec:halo}
\subsection{The incoming halo distribution}
A conventional direct-detection calculation starts from a local density and velocity distribution,
\begin{equation}
 \frac{\dd R}{\dd E_R}=\frac{\rho_\chi^{\rm local}}{m_\chi}
 N_T\int\dd^3v\,f_{\rm lab}(\mathbf v)\,v\,
 \frac{\dd\sigma}{\dd E_R},\label{eq:directrate}
\end{equation}
with $f_{\rm lab}$ normalized to one and $N_T$ expressed per detector mass when $R$ is a rate per mass. The integrand is restricted to velocities that can produce the recoil. This formula is a starting point, not a proof that an electromagnetically coupled component follows the standard neutral-halo distribution.

For a sufficiently collisionless subcomponent, one may approximate $\rho_\chi^{\rm local}=f_\chi\rho_{\rm DM}^{\rm local}$. Magnetic forces, drag, dark self-interactions, cooling, or terrestrial accumulation can invalidate that identification. A claimed sensitivity should state whether it assumes a standard halo, calculates propagation, or constrains the local distribution directly.

\subsection{The reference electron cross section}
Low-mass dark-matter searches often report a reference cross section at $Q_0=\alpha m_e$. For a pointlike true millicharge,
\begin{equation}
 \bar\sigma_e=\frac{16\pi\alpha^2\eps^2\mu_{\chi e}^2}{(\alpha m_e)^4},
 \qquad F_{\rm DM}(Q)=\left(\frac{\alpha m_e}{Q}\right)^2.\label{eq:barsigma}
\end{equation}
This definition factors the particle interaction from the target's response. It does not mean that the physical differential cross section is constant. For a massive mediator the denominator and form factor change. Early and subsequent electron-scattering studies establish these conventions and their experimental applications \cite{a1108.5383,a1206.2644,a1509.01598}.

\originalfig{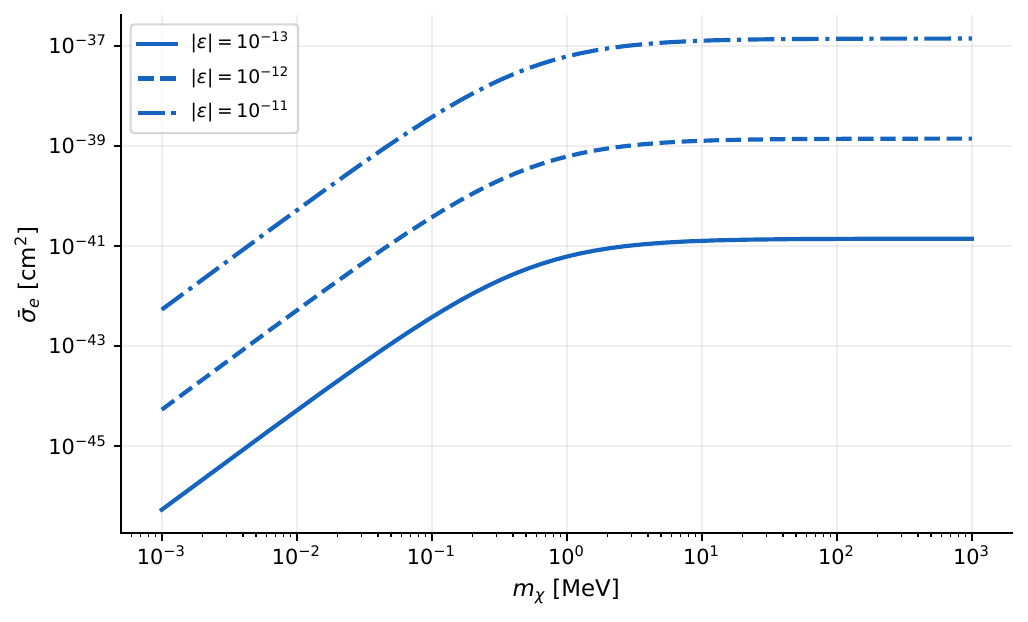}{0.9}{Original conversion between true electric charge and the reference electron-scattering cross section using eq.~\eqref{eq:barsigma}. No abundance, screening, or experimental exclusion has been applied. This is a convention map, not a dark-matter limit.}{sigmae}

A detector limit on $\bar\sigma_e$ usually assumes a density and velocity model. Translating it into a bound on $\eps$ while simultaneously reducing the fraction requires recomputing or appropriately rescaling the rate. At fixed distribution in the optically thin regime, the rate scales as $f_\chi\eps^2$, giving $\eps_{\rm lim}\propto f_\chi^{-1/2}$. That scaling fails once propagation changes the distribution or the fraction itself is predicted to depend on charge.

\subsection{Galactic magnetic fields and collective plasma physics}
A charged particle moving through a Galactic magnetic field experiences a Lorentz force. The Larmor radius provides a useful first scale, but a turbulent field with finite coherence length leads to more complicated transport. A single comparison $r_L<R_{\rm halo}$ does not solve the population's evolution. Electric fields, plasma instabilities, dark self-interactions, and gravitational forces can all matter.

Cluster magnetic-field arguments have been used to derive strong charge-to-mass restrictions under specified assumptions \cite{a1602.04009}. More recent plasma analyses explore collective effects in merging systems \cite{a2406.15750}. Their applicability depends on the charged fraction and the plasma model. They are not abundance-independent laboratory exclusions of a particle that might exist only as a trace species or as an accelerator product.

The same caution applies to claims that Galactic magnetic fields completely remove charged dark matter from the disk. A transport process depends on timescales, replenishment, scattering, and collective behavior. It is reasonable to identify a potential suppression of the standard halo flux, but not to substitute a binary ``present/absent'' rule for a physical distribution without justification.

\subsection{Stopping and a terrestrial reservoir}
An incoming mCP can lose energy in the atmosphere or crust and thermalize. Once slow, it may remain near Earth, sink under gravity, diffuse, evaporate, or bind to matter. These processes can produce a local density different from the incoming halo density. The detailed analysis of Earth-bound relics shows the potential importance of such populations \cite{a2012.03957}.

A simple drift-diffusion equation illustrates the structure,
\begin{equation}
 \frac{\partial n_\chi}{\partial t}
 +\nabla\cdot\left[-D\nabla n_\chi+\mu_Fn_\chi\mathbf F\right]
 =S-\Gamma_{\rm loss}n_\chi,\label{eq:drift}
\end{equation}
where $D$ is a diffusion coefficient, $\mu_F$ is mobility per force, $\mathbf F$ includes gravity and electric forces, and $S$ supplies particles. In simple thermal equilibrium $D=\mu_F T$. Real geological media, binding, and several particle populations can require more terms.

An accumulated density is not an independently adjustable number at every mass and charge. It must respect supply and loss rates, finite accumulation time, electrical backreaction, and thermal escape. This is especially important when interpreting ion-trap and electrostatic-accumulator proposals \cite{a2108.05283,a2510.25834}. A large overdensity can be physically plausible in a particular transport regime without being universal.

\subsection{Capture and annihilation in the Sun}
Dark-matter particles passing through the Sun may scatter sufficiently to become gravitationally bound. The trapped population evolves approximately as
\begin{equation}
 \dot N=C-C_A N^2-E_{\rm evap}N,\label{eq:capture}
\end{equation}
where $C$ is capture, $C_A$ describes annihilation, and $E_{\rm evap}$ is an evaporation rate. If evaporation is negligible,
\begin{equation}
 N(t)=\sqrt{C/C_A}\tanh(t\sqrt{CC_A}),\qquad
 \Gamma_{\rm ann}=\frac C2\tanh^2(t\sqrt{CC_A}).\label{eq:equilibrium}
\end{equation}
Capture-annihilation equilibrium is a limit, not an automatic property. An asymmetric population or a very weak annihilation channel can prevent it.

A recent study reinterprets IceCube solar-neutrino constraints for a millicharged component with specified annihilation products and discusses how the solar environment differs from Earth for bound-state formation \cite{a2407.04768}. A 2026 extension explores Super-Kamiokande and Hyper-Kamiokande sensitivity to lower masses, including very small fractional abundances \cite{a2606.09998}. These are model-dependent dark-matter constraints, because the neutrino yield requires an annihilation channel and a capture history.

\subsection{Directly deflecting a dark population}
An electric field can change the phase-space distribution of a passing charged population. A downstream sensor can look for the resulting charge or current modulation rather than an isolated recoil. Direct-deflection proposals exploit this collective observable \cite{a1908.06982}; extensions consider relativistic millicharged radiation \cite{a2412.03643}. The response depends on the charge, density, speed, field geometry, and coherence or screening of the population.

This is conceptually different from detecting electromagnetic radiation emitted by a single particle. The apparatus perturbs a distribution and measures its response. A shield suppressing ordinary electromagnetic leakage need not eliminate a weakly coupled particle flux. Nevertheless, background leakage and material response must be measured; the signal is not established by the existence of a calculated dark current alone.

\lesson{Local versus cosmic abundance}{A cosmological fraction supplies a boundary condition for a transport problem. The distribution at an underground detector or inside an ion trap is the output of that problem, not an automatic copy of the cosmological density.}

\section{Ultralight fields and strong electromagnetic backgrounds}\label{sec:ultralight}
\subsection{When particles become a field}
For bosonic dark matter, a large phase-space occupation permits a classical-field description. The de Broglie wavelength is $\lambda_{\rm dB}\sim1/(mv)$ and the coherence time is approximately $1/(mv^2)$ for a virialized nonrelativistic distribution. These scales can be macroscopic for sufficiently small mass. The appropriate signal can then be an oscillating current or a modification of electromagnetic propagation rather than a sequence of isolated recoils.

A charged scalar has a gauge-covariant kinetic term. Writing a time-dependent field does not eliminate the need to satisfy Gauss's law or account for charge compensation. A rotating phase can carry net charge, while suitable particle-antiparticle combinations can have different charge and current properties. One must specify the configuration rather than identify every real scalar oscillation with charged dark matter.

Millicharged misalignment models and stability analyses explore these questions \cite{a2112.11476,a2102.08394}. Parametric resonance into gauge fields can fragment or deplete a coherent condensate in some parameter regions. A small visible charge is not by itself a proof of stability when a larger hidden gauge coupling is present. The produced gauge field and the scalar backreact on each other.

\subsection{Geomagnetic and magnetometer probes}
A coherent charged bosonic population can respond to Earth's magnetic field and generate a small oscillatory magnetic signal. A recent analysis uses SuperMAG and SNIPE Hunt data to constrain specified ultralight bosonic mCP dark-matter scenarios over approximately $10^{-18}$--$10^{-14}\eV$ \cite{a2501.14949}. The frequency dependence and density assumptions are essential: these are not bounds on arbitrary dilute relativistic particles of the same mass.

Other proposals couple magnetometers to circuits or use interferometric readout \cite{a2504.09630,a2212.13017,a2406.04788}. Their sensitivities depend on field geometry, sensor noise, integration time, and the assumed local population. A quantum-limited forecast should be labeled as such. The ability to write a very small formal phase shift is not equivalent to demonstrating that systematic phase noise can be reduced below it.

The comparison with stellar limits is also conditional. A stellar calculation generally tests production of individual particles in a thermal environment; a geomagnetic analysis tests a coherent local dark-matter field. They can constrain the same Lagrangian in a fully specified model, but have different population assumptions.

\subsection{Schwinger pair production}
A sufficiently strong electric field can create charged pairs nonperturbatively, as established by Schwinger's background-field calculation \cite{Schwinger1951}. For a constant homogeneous electric field and spin-$1/2$ particles, the leading dilute-production expression is
\begin{equation}
 \frac{\dd N_{\rm pairs}}{\dd V\dd t}\simeq
 \frac{(|\eps|eE)^2}{4\pi^3}
 \exp\left[-\frac{\pi m_\chi^2}{|\eps|eE}\right].\label{eq:schwinger}
\end{equation}
For a complex scalar, the leading coefficient is half as large in a pure electric field. The full vacuum-persistence expression involves a sum over instanton number; interpreting it as a particle-production rate outside the dilute limit requires care. Acceleration, escape, and backreaction are separate from the initial production calculation.

\originalfig{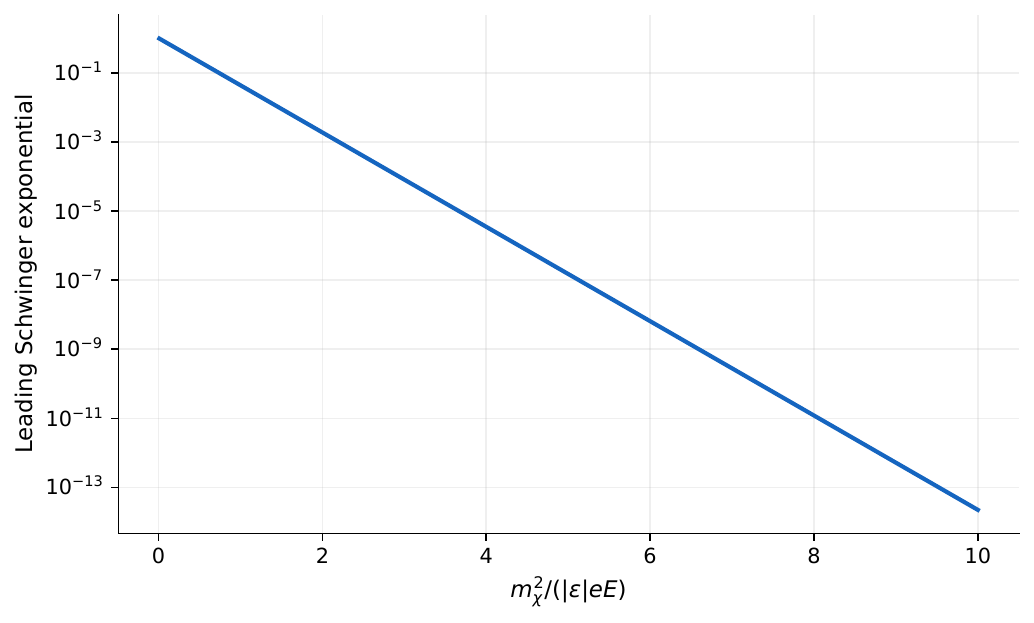}{0.9}{Original plot of the leading Schwinger exponential in eq.~\eqref{eq:schwinger}. It illustrates the transition with the ratio $m_\chi^2/(|\eps|eE)$. The prefactor, finite field extent, time dependence, and backreaction are not included.}{schwinger}

For parallel electric and magnetic fields, the leading fermionic result includes
\begin{equation}
 \Gamma\simeq\frac{(|\eps|e)^2EB}{4\pi^2}
 \coth\left(\frac{\pi B}{E}\right)
 e^{-\pi m_\chi^2/(|\eps|eE)}.\label{eq:parallelfields}
\end{equation}
The $B\to0$ limit reproduces eq.~\eqref{eq:schwinger}. A static magnetic field alone does not Schwinger-produce ordinary charged fermion pairs from the vacuum. References to magnetar pair creation require an electric component or another energy source; replacing $E$ by $B$ in the electric-field formula is incorrect.

\subsection{Finite extent, time dependence, and backreaction}
The characteristic tunneling or acceleration length is of order $m_\chi/(|\eps|eE)$. A local constant-field approximation needs field variation scales sufficiently larger than the relevant formation scales. A finite electrostatic potential also needs enough available energy to separate a pair. Oscillating laser fields involve additional dimensionless parameters comparing field strength, frequency, and mass.

Once charges are produced, their current can screen the field. Fermionic occupation can block final states; bosonic occupation can stimulate production or form a condensate. A steady-state estimate requires a sink, such as escape through a boundary, and an injection history. Counting particles indefinitely in a fixed externally prescribed field can violate the approximation used to compute their production.

These issues are especially relevant for terrestrial condensate proposals \cite{a2404.16094} and for recent planetary-thunderstorm calculations \cite{a2603.05338}. Very strong quoted reach at ultralow mass is conditional on the field configuration, lifetime, particle statistics, and trapping assumptions. Such results are interesting specialized probes, but should not be presented as a universal extension of a collider exclusion curve down to arbitrarily small charge.

\subsection{Cavities, pulsars, magnetars, and intense lasers}
Accelerator radio-frequency cavities provide strong controlled electric fields. Early work considered anomalous cavity energy loss from mCP production \cite{ahep-ph0608238}. A later proposal uses a driven production cavity and a receiver sensitive to the escaping charged current \cite{a2001.02679}. The critical experimental task is to distinguish a weak particle-mediated signal from ordinary electromagnetic leakage and material backgrounds.

Astrophysical fields reach different regimes. Magnetar energetics and spin evolution have been used to estimate constraints from pair creation \cite{a1709.07888}. A recent pulsar study follows production and acceleration into a potentially detectable flux \cite{a2511.04763}. The September 2026 analysis of strong-field laboratory and magnetar environments considers nonlinear electron-laser processes and polar-gap electric fields \cite{a2609.03399}. These studies use different sources of energy and different observables; their assumptions about gap structure and field evolution should remain explicit.

The useful unifying principle is to identify the source of energy. In a laser experiment, it is the external field and beam. In a polar gap, it is the electromagnetic structure maintained by the rotating star. In a static magnetic birefringence experiment, the observable is a virtual propagation effect rather than vacuum pair creation. Clear identification of that energy source prevents several superficially attractive but inconsistent estimates.

\section{Neutrino millicharge and related electromagnetic properties}\label{sec:neutrinos}
\subsection{A distinct question from a new charged species}
A neutrino millicharge is a nonzero electric charge of a particle already known through weak interactions. A new mCP is an additional species. Their scattering signatures can overlap, but their fluxes, gauge assignments, and consistency conditions differ. A reactor neutrino beam is independently constrained by weak interactions; an mCP beam must first be produced through a specified new interaction.

The electromagnetic vertex of a spin-$1/2$ particle can contain charge, magnetic and electric dipole, and anapole structures. Schematically, for a diagonal Dirac vertex,
\begin{equation}
 \Gamma^\mu(q)=F_Q(q^2)\gamma^\mu
 +F_M(q^2)i\sigma^{\mu\nu}q_\nu
 +F_E(q^2)\sigma^{\mu\nu}q_\nu\gamma^5
 +F_A(q^2)(q^2\gamma^\mu-q^\mu\slashed q)\gamma^5.\label{eq:nuvertex}
\end{equation}
Definitions of normalization factors in the form factors vary. The electric charge is the zero-momentum charge form factor, after fixing the electromagnetic vertex convention. A charge radius concerns a derivative at $q^2=0$ and is not a nonzero charge. A magnetic moment also has a different recoil spectrum and cannot be translated into a millicharge limit without an explicit comparison.

A Majorana particle cannot carry a diagonal conserved electric charge. Transition electromagnetic moments among different states can still occur subject to Majorana constraints. A Dirac neutrino can carry a tiny charge only in a consistent extension of the charge assignments and gauge structure. Adding a neutrino charge by hand while retaining every Standard Model charge relation may violate gauge invariance or anomaly cancellation.

\subsection{Scattering signatures and atomic response}
Photon exchange from a neutrino millicharge gives a strongly infrared-enhanced electron-recoil spectrum. A magnetic moment has a different leading recoil dependence. At sufficiently low energy, bound-electron and collective response modify both, so a free-electron formula may be inadequate. Atomic calculations for germanium explicitly studied the enhanced ionization features and their role in neutrino-charge searches \cite{a1405.7168}.

A spectral fit can, in principle, distinguish a millicharge from a magnetic moment through energy dependence and target response. In practice, neutrino flux uncertainties, backgrounds, thresholds, and detector resolution matter. A single integrated count is less discriminating than a measured spectral shape. If a new interaction interferes with a weak amplitude, the sign of a charge can matter, unlike the simplest pair-production exclusion that depends only on $\eps^2$.

Theoretical medium-induced electromagnetic effects must also be distinguished from a fundamental vacuum electric charge. A neutrino propagating through matter can have an effective interaction with the electromagnetic response of the medium even when its vacuum charge vanishes. That does not mean a neutrino in empty space has acquired a universal Coulomb charge. Studies of neutrinos in magnetized matter address a different effective environment \cite{a1012.3653,a1209.3245}.

\subsection{Charge conservation and matter neutrality}
Electric charge conservation in neutron beta decay relates the charges,
\begin{equation}
 q_n=q_p+q_e-q_\nu,\qquad q_\nu=q_p+q_e-q_n.\label{eq:betacharge}
\end{equation}
Combining precision measurements of the electrical neutrality of
ordinary matter with experimental constraints on the neutron charge
yields a remarkably stringent indirect constraint on the neutrino
electric charge. Assuming electric charge conservation in neutron
beta decay and a common electric charge for all three neutrino
generations, a recent analysis~\cite{a2406.19129} finds
\begin{equation}
q_\nu=(0.6\pm3.2)\times10^{-21}e.
\label{eq:neutrino_neutrality}
\end{equation}
This places the sensitivity of matter-neutrality tests at the
level of $10^{-21}e$, several orders of magnitude beyond that
of direct neutrino scattering experiments. Such a constraint,
however, does not extend to generic millicharged particles that
do not participate in neutron beta decay.

High-precision tests of ordinary-matter neutrality and neutron charge can therefore constrain a neutrino charge under the assumed charge-conservation and flavor structure. Such indirect limits can be stronger than direct neutrino scattering limits, but their hypotheses should be displayed. Different neutrino flavors cannot be assigned arbitrary charges while retaining unrestricted mixing under an unbroken electromagnetic gauge symmetry.

The broad literature on charge quantization explains the relation between neutrino properties, anomaly cancellation, and allowed charge assignments \cite{ahep-ph9209259,ahep-ph9808388}. Discovery of a neutrino millicharge would consequently have implications for more than the neutrino sector. It would require a consistent account of the charges measured in ordinary matter and of the gauge theory that relates them.

\subsection{Why a millicharged loop does not charge the neutrino}
A radiative neutrino-mass model may contain millicharged fields while the neutrino remains neutral. Charge flows through the internal lines and cancels at the external operator. The model in Ref.~\cite{a2406.18641} illustrates this possibility. Its relevance to mCP searches comes from the new loop particles and their stability or production, not from assuming an electric charge for the light neutrino.

Similarly, a neutral composite state can contain charged constituents and have polarizability or transition moments. The distinction between constituent charge, total charge, and higher electromagnetic moments is central. An experiment sensitive to an induced dipole or a transition need not constrain a pointlike electric charge with the same numerical coupling strength.

\begin{table}[tbp]\centering\small
\begin{tabularx}{\textwidth}{lYY}\toprule
Property & Physical meaning & Distinction from a true millicharge\\\midrule
Electric charge & Nonzero long-range coupling at $q^2=0$ & Defines the monopole electric interaction\\
Charge radius & Momentum dependence of a neutral vertex & Can exist with zero net charge\\
Magnetic moment & Spin coupling to magnetic field & Different operator and recoil dependence\\
Electric dipole & CP-sensitive electric spin coupling & Not an electric monopole charge\\
Anapole & Derivative axial electromagnetic interaction & Vanishes in some on-shell limits\\
Medium-induced vertex & Response of a surrounding plasma & Environment dependent\\
Charged constituents & Internal structure of a neutral state & Screened at long wavelengths\\\bottomrule
\end{tabularx}
\caption{Electromagnetic properties that should not be represented by the same mass-charge curve without a model-specific mapping.}
\end{table}

\section{Future experiments and projected reach}\label{sec:future}
\subsection{What a projection must specify}
A projection is a conditional prediction: if a detector operates with a stated exposure, response, and background, then it can exclude or discover a specified model region. The strongest-looking curve is not necessarily the most mature project. A measured demonstrator background, an approved detector, a conceptual design, and an idealized sensor forecast represent different levels of experimental evidence.

A useful projection provides geometry, source normalization, production channels, threshold and efficiency, transport, background rate and uncertainty, exposure, and a statistical criterion. It should distinguish exclusion reach from discovery reach. ``Three signal events'' is a common zero-background exclusion benchmark near 95\% confidence; it is not a generic five-standard-deviation discovery claim.

\subsection{High-luminosity collider programs}
The high-luminosity LHC provides greater integrated exposure and opportunities for improved scintillator arrays. The milliQan design study forecasts charge reach down to approximately $0.0018e$ in favorable mass regions and mass reach up to order $80\GeV$ for larger charges under its high-luminosity assumptions \cite{a2104.07151}. These are extrema of a contour, not simultaneous reach at one point. The observed Run-3 result supplies a stronger empirical basis for future background modeling, but a projection still needs the actual upgraded geometry and selections.

FORMOSA exploits the forward flux and the proposed Forward Physics Facility context \cite{a2010.07941,a2203.05090}. The 2025 strategy document describes demonstrator work and possible scintillator improvements \cite{a2504.12973}. The 2026 secondary-source calculation adds another ingredient to realistic flux predictions \cite{a2605.13964}. A forward detector must handle intense ordinary-particle backgrounds and afterpulses; increased source flux alone does not guarantee proportional gain in accepted low-charge events.

MAPP upgrades pursue complementary angular and mass coverage near interaction point 8 \cite{a2311.02185,a2508.04896}. The Outrigger study's 30 and $300\,\mathrm{fb}^{-1}$ scenarios should be compared with their own luminosity environment. Detector size, path length, timing, and light yield can be optimized differently for heavier particles with intermediate charge than for the smallest possible charge.

\subsection{Intensity-frontier scintillator experiments}
FerMINI proposes a movable scintillator-based detector downstream of intense proton targets, with multiple coincident signals and possible combinations with neutrino detectors \cite{a1812.03998}. The main attraction is the number of mesons produced per unit cost and the availability of shielding and beam timing. The limitation is that the charge reach improves slowly with exposure when several rare interactions are required.

SUBMET at J-PARC studies a two-layer scintillator design and exploits the beam time structure. For $10^{22}$ protons on target, its feasibility study quotes sensitivity down to approximately $5\times10^{-5}e$ below about $0.2\GeV$, with weaker charge reach at larger masses \cite{a2102.11493}. This is a design forecast; background suppression and photoelectron yield are central assumptions. The earlier letter of intent uses a different set of design numbers \cite{a2007.06329}, so it should not be interchanged with the later study.

LANSCE-mQ explores an 800 MeV proton source at Los Alamos, combining scintillation concepts with site-specific background studies \cite{a2407.07142}. Its lower beam energy favors light-mass channels and gives a source environment different from the LHC. Updated studies of SpinQuest and SHiP emphasize proton bremsstrahlung in addition to meson decays and Drell--Yan \cite{a2512.11027}. These channels can change the low-mass reach relative to older forecasts.

\subsection{Low-threshold beam sensors}
A small low-threshold semiconductor can compensate for its size by observing much softer recoils. The proposed kilogram-scale Skipper-CCD integration test at NuMI is a concrete example \cite{a2304.08625}. Electron-dump proposals with ultralow-threshold sensors extend the same logic to electromagnetic showers \cite{a2412.09652}. In both cases, material response and low-energy backgrounds are as important as production statistics.

A useful experimental design question is whether to increase sensor mass, reduce distance to the source, lower threshold, or improve timing. In the simplest thin-target limit these changes multiply the signal, but their background consequences differ. Near a source, the detector may face more neutrons and photons; at lower threshold, dark counts or charge leakage may dominate. A realistic optimization should use a common likelihood and systematic model rather than maximize the nominal signal alone.

\subsection{Missing-momentum programs}
NA64$\mu$ and LDMX can probe pair production without requiring a second tiny interaction. The recent mCP study considers a muon exposure of order $10^{14}$ and an LDMX scenario with an 8 GeV electron beam and $2\times10^{16}$ electrons on target \cite{a2505.04295}. It identifies complementary mass intervals for lepton pair emission and invisible vector-meson decay. These are stated future scenarios, not exposures already accumulated for an mCP result.

Because the leading signal can scale as $\eps^2$, missing-momentum sensitivity can improve more rapidly with exposure than a double-scattering search. However, invisible backgrounds, veto failures, and ordinary shower fluctuations must be controlled. An mCP that deposits energy in a downstream veto may be rejected, creating a charge-dependent acceptance that is absent in a perfectly invisible-particle approximation.

\subsection{Neutrino detectors, dark-matter instruments, and precision sensors}
Larger liquid-argon, water-Cherenkov, and scintillator detectors extend single- and multiple-scattering approaches. DUNE, Hyper-Kamiokande, and JUNO appear in beam, atmospheric, solar-capture, or supernova studies, but the relevant source must always be named \cite{a1806.03310,a2104.13924,a2406.01668,a2606.09998,a2606.11310}. A future detector can have several different mCP reach curves because it can analyze several populations.

Sub-GeV dark-matter sensors, polar materials, superconductors, and other low-energy targets may test small predicted relic populations. The freeze-in background analysis shows why a fraction well below unity can still be interesting \cite{a2407.21096}. Direct deflection, ion traps, cavities, and electrostatic accumulation extend sensitivity toward slower or lighter populations \cite{a1908.06982,a2108.05283,a2001.02679,a2510.25825}. Their complementarity concerns both mass and physical state, not merely smaller values on a common vertical axis.

\begin{longtable}{@{}p{.18\textwidth}p{.28\textwidth}p{.26\textwidth}p{.18\textwidth}@{}}
\caption{Selected future directions. All entries are projections or development programs in the specified references; no forecast is represented as an observed exclusion.}\label{tab:future}\\
\toprule Program & Source / proposed observable & Quantitative anchor or design focus & Key reference\\\midrule\endfirsthead
\toprule Program & Source / proposed observable & Quantitative anchor or design focus & Key reference\\\midrule\endhead
milliQan upgrades & LHC collisions; aligned weak scintillation & HL-LHC study reaches $|\eps|\sim0.0018$ in favorable region & \cite{a2104.07151}\\
FORMOSA & Forward LHC; scintillator coincidence & Large forward flux; demonstrator and secondary-source updates & \cite{a2504.12973,a2605.13964}\\
MAPP Outrigger & IP8 collisions; penetrating low-charge tracks & 30 and $300\,\mathrm{fb}^{-1}$ background-free forecasts & \cite{a2508.04896}\\
FerMINI & Proton fixed target; scintillator coincidences & Movable and detector-combination concepts & \cite{a1812.03998}\\
SUBMET & J-PARC; two-layer scintillator & $10^{22}$ POT; favorable low-mass reach near $5\times10^{-5}e$ & \cite{a2102.11493}\\
LANSCE-mQ & 800 MeV proton target & Light masses; site-specific neutron background & \cite{a2407.07142}\\
SpinQuest / SHiP studies & Intense proton targets & Updated bremsstrahlung and detector simulations & \cite{a2512.11027}\\
Skipper CCD at NuMI & Beam-produced pairs; ionization & Kilogram-scale integration-test concept & \cite{a2304.08625}\\
NA64$\mu$ study & Muon missing energy & Scenario with $10^{14}$ muons & \cite{a2505.04295}\\
LDMX study & Electron missing momentum / mesons & 8 GeV, $2\times10^{16}$ EOT scenario & \cite{a2505.04295}\\
Large neutrino detectors & Beam, atmosphere, Sun, supernova & Low-threshold single and multiple recoils & \cite{a2406.01668,a2606.11310}\\
Precision electromagnetic sensors & Ambient or field-produced particles & Deflection, trapping, accumulation, currents & \cite{a2412.03643,a2510.25825}\\\bottomrule
\end{longtable}

\subsection{Exposure is not the only route to progress}
If the accepted event count scales as $N_s\propto\mathcal E\eps^p$ and the allowable signal count stays fixed, then $\eps_{\rm lim}\propto\mathcal E^{-1/p}$. In a background-dominated counting experiment with background proportional to exposure, the improvement becomes approximately $\mathcal E^{-1/(2p)}$ before systematics dominate. These relations explain why improved light yield, a lower threshold, or a cleaner topology can outperform a modest exposure increase.

\originalfig{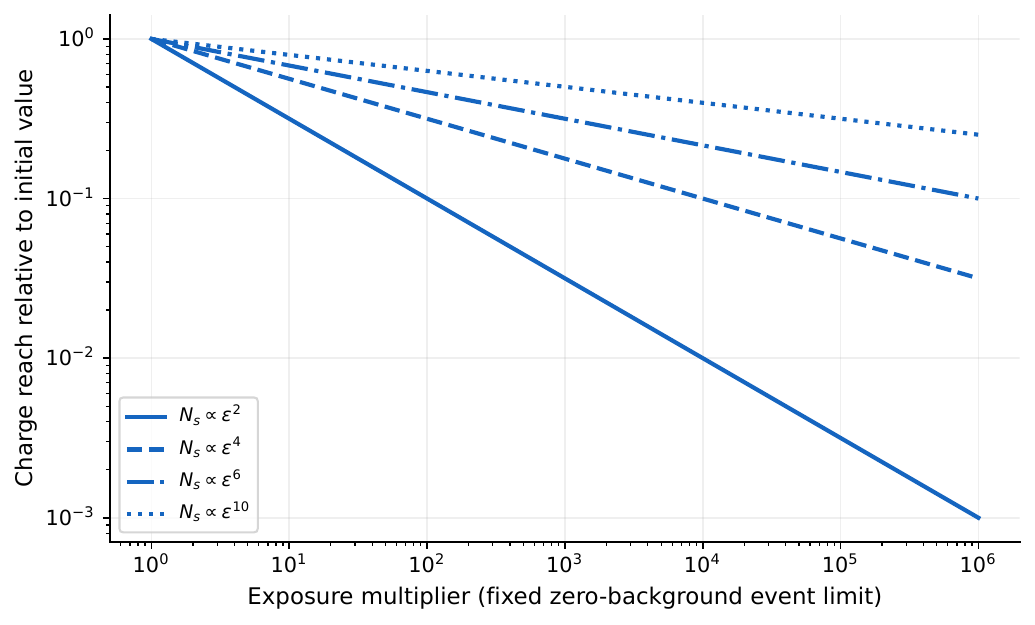}{0.92}{Original zero-background scaling comparison for $N_s\propto\mathcal E\eps^p$. It illustrates the charge-reach improvement from exposure alone, with every other factor fixed. Real analyses can cross between different charge powers, backgrounds, and transport regimes.}{exposure}

The most useful future result may therefore be a calibrated response or background measurement rather than a more optimistic sensitivity line. Releasing meson spectra, transport prescriptions, low-energy efficiencies, and likelihoods would also make the entire field's comparisons more reliable.

\section{Reading, reproducing, and combining constraints}\label{sec:inference}
\subsection{A curve is the output of a model and a likelihood}
An exclusion curve is usually the boundary at which a statistical test rejects a signal model at a stated confidence level. Its location depends on predicted event distributions, detector efficiencies, observed data, backgrounds, and nuisance parameters. The curve alone is an incomplete description of the measurement.

A binned Poisson likelihood can be written
\begin{equation}
 \mathcal L(m_\chi,\eps,\boldsymbol\theta)
 =\prod_i\frac{[s_i(m_\chi,\eps,\boldsymbol\theta)+b_i(\boldsymbol\theta)]^{n_i}
 e^{-[s_i+b_i]}}{n_i!}\,\pi(\boldsymbol\theta),\label{eq:likelihood}
\end{equation}
where $\boldsymbol\theta$ contains calibration, flux, background, and other uncertain quantities. The factor $\pi$ represents auxiliary constraints in a frequentist implementation or priors in a Bayesian one, with different interpretations. Profiling and marginalizing are not the same procedure. A confidence interval and a posterior credible interval should not be labeled interchangeably.

The signal prediction must be recalculated when the model changes. Altering spin changes production and often scattering. Introducing a mediator mass changes momentum dependence. Reducing a dark-matter fraction changes flux. Changing the spectrum affects efficiencies. A single multiplicative rescaling is valid only when all these changes factorize over the accepted phase space.

\subsection{Observed, expected, and projected limits}
An observed limit uses actual data. An expected limit describes what an analysis would typically obtain under an assumed hypothesis, often the background-only one. A projected limit uses a future or hypothetical dataset and detector. The green band around an expected collider limit is generally a distribution of statistical outcomes under the assumed model, not an uncertainty band on the underlying theory.

Different confidence levels cannot be made identical by relabeling their contours. Even in the zero-background case, 90\% and 95\% correspond to different event limits. In a background-dominated likelihood, the conversion depends on the data and nuisance structure. Mixing contours at different confidence levels can be visually useful if clearly stated; it is not a common-confidence global combination.

The distinction is particularly important when a forecast assumes zero background while an observed analysis has a small upward fluctuation. The forecast may look stronger even at lower exposure because it omits that statistical outcome or assumes better background control. It does not invalidate the measurement.

\subsection{Why a universal exclusion plot is difficult}
Laboratory production, stellar cooling, and halo scattering constrain different combinations of parameters. A useful atlas can display them together if each region has an explicit model label. It cannot make their assumptions disappear. In particular, the following axes or labels are not equivalent:
\begin{equation}
 (m_\chi,|\eps|),\qquad(m_\chi,\eps^2),\qquad
 (m_\chi,\bar\sigma_e),\qquad(m_\chi,f_\chi),\qquad
 (|\eps|,\Phi_\chi).
\end{equation}
A plot of $\eps^2$ looks numerically stronger than a plot of $|\eps|$ only because it uses a different variable. A scattering cross section also contains a reduced mass and a momentum convention. A flux bound cannot be converted into mass-charge space without a source.

For true electric charge, a particularly useful separation is: laboratory and atmospheric production independent of dark-matter abundance; stellar production with escape assumptions; standard-history cosmology; and dark-matter population-dependent probes. Within each group, spin, transport, and additional interactions still need to be specified. This classification is more informative than declaring that the union of every shaded region is excluded for all theories.

\subsection{Rescaling: when it works and when it does not}
If a prediction has the factorized form $s=C\eps^p$ and a change multiplies $C$ by $r$, the boundary shifts as
\begin{equation}
 \eps_{\rm new}=\eps_{\rm old}\,r^{-1/p}.\label{eq:rescale}
\end{equation}
For a double-scatter beam experiment, $p$ can be six in a thin-target regime. A 50\% larger flux then changes charge reach by $1.5^{-1/6}\simeq0.935$, not by 50\%. The result is different for a missing-energy channel with $p=2$ or a scintillator coincidence near saturation.

A rescaling fails if the changed source has a different energy or angular spectrum, because acceptance and response may change nonuniformly. It also fails when attenuation produces a nonmonotonic signal. As a simple illustration,
\begin{equation}
 N_s(\eps)\propto\eps^4\exp[-(\eps/\eps_0)^2]\label{eq:toyat}
\end{equation}
first rises and then falls. A fixed event criterion can have two charge boundaries. This teaching function is not a transport model, but it explains why an excluded region can be a band rather than everything above a line.

\originalfig{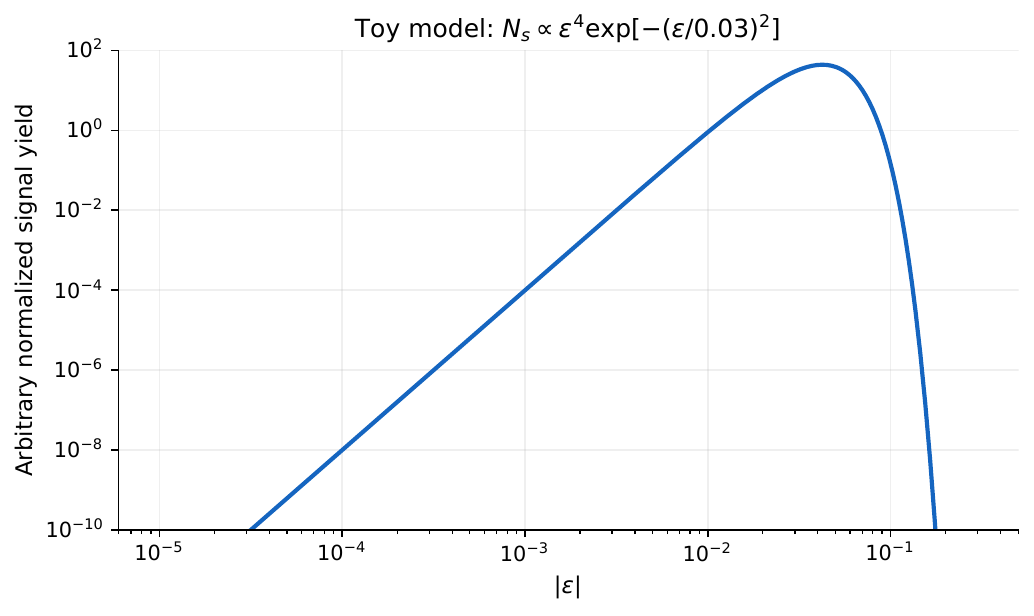}{0.9}{Original illustrative signal from eq.~\eqref{eq:toyat} with $\eps_0=0.03$. The rise models production times scattering; the exponential represents a chosen attenuation toy model. No experiment or exclusion confidence level is represented.}{attenuation}

\subsection{Combining experiments and claiming discovery}
Independent likelihoods may be multiplied when their data are independent, but shared theory or calibration uncertainties must be correlated. Two reinterpretations of the same dataset are not independent evidence. An astrophysical constraint and a laboratory constraint can share a coupling while depending on different nuisance models; their combination should expose those models rather than hide them.

A credible discovery would require more than a best-fit point in one detector. Beam correlation, timing, direction, charge-dependent ionization, energy spectra, and repeatability can establish a particle interpretation. Measurements at different source energies could determine mass and production channels. A combination of weak ionization and missing momentum could separate a small electric charge from a purely neutral invisible state. Establishing that the particle is cosmological dark matter would require additional evidence beyond its laboratory discovery.

\section{Quantum-gravity conjectures and millicharged particles}\label{sec:swampland}

So far our constraints have come from particle-production rates, scattering, astronomical observations, and cosmological evolution. A different question is whether a putative millicharged-particle theory could be the low-energy limit of a consistent theory of quantum gravity. The \emph{Weak Gravity Conjecture} (WGC) and \emph{Festina Lente} (FL) conjecture attempt to answer aspects of this question by considering charged black holes. They do not have the evidentiary status of a laboratory exclusion: their phenomenological consequences are \emph{conditional predictions} of conjectures, together with assumptions about spectra, cutoffs, gauge symmetry, and spacetime backgrounds \cite{ArkaniHamed2007WGC,Harlow2023WGC,Montero2020FL,Montero2021FL}.

Four closely related studies by Abu-Ajamieh and collaborators are particularly relevant: the phenomenological gauge WGC analysis \cite{AbuAjamieh2025WGC}, the generalized scalar WGC \cite{AbuAjamieh2025ScalarWGC}, the combined WGC/FL analysis \cite{AbuAjamieh2026WGCFL}, and the thermal extension of FL \cite{AbuAjamieh2026ThermalFL}. 
\subsection{The gauge WGC: why an extremely weak charge can be problematic}\label{sec:gwgc}
Consider an exactly unbroken $U(1)$ gauge theory with coupling $g$, dimensionless charge $q$, and a charged particle of mass $m$. We use the \emph{reduced} Planck mass $M_{\rm P}=(8\pi G)^{-1/2}\simeq2.4\times10^{18}\GeV$ throughout this section. The elementary, or ``electric,'' WGC demands the existence of \emph{at least one} superextremal charged state, parametrically
\begin{equation}
 \text{electric WGC:}\qquad m\lesssim g|q|M_{\rm P},\label{eq:qgw-electric}
\end{equation}
where precise order-one factors depend on normalization and the extremality convention. Its motivation is that an extremal electrically charged black hole should not be prevented from shedding its charge indefinitely. Crucially, equation~\eqref{eq:qgw-electric} does not demand that \emph{every} charged particle obey the inequality: a different, sufficiently light charged state could provide the decay channel \cite{ArkaniHamed2007WGC,Harlow2023WGC}.

A stronger and more model-dependent statement, the \emph{magnetic} WGC, proposes an effective-field-theory (EFT) cutoff
\begin{equation}
 \Lambda_{U(1)}\lesssim g_{\rm eff}M_{\rm P}.\label{eq:qgw-magnetic}
\end{equation}
Its usual heuristic motivation invokes a magnetic monopole, whose field energy must not already force it to become a black hole below its own size. The interpretation of the magnetic cutoff is subtle when a low-energy gauge field is Higgsed, when several $U(1)$ factors mix, or when the UV spectrum contains additional states \cite{Saraswat2017WGEFT,Harlow2023WGC}. Consequently, the low-energy electric charge of an arbitrarily chosen millicharged particle cannot simply be inserted into equation~\eqref{eq:qgw-magnetic} \emph{without specifying which gauge coupling and charge lattice set the cutoff}.

The analysis of ref.~\cite{AbuAjamieh2025WGC} uses a lower bound on the scale of new physics as an input and, under its charge-normalization and magnetic-WGC assumptions, writes
\begin{equation}
  |\eps|\gtrsim\frac{\Lambda}{eM_{\rm P}}
  \simeq1.4\times10^{-14}\left(\frac{\Lambda}{10\;\mathrm{TeV}}\right),\label{eq:qgw-epsilon}
\end{equation}
where the millicharged particle carries electric charge $q_\chi=\eps e$. A globular-cluster cooling upper bound of order $2\times10^{-14}$ was used in that work to identify a narrow illustrative window for light charges, \emph{within the relevant astrophysical and model assumptions}. It would be incorrect to portray this window as a universal prediction for all mCPs: the EFT threshold, charge spectrum, particle mass, and production conditions must be checked separately. In particular, a minimal electric WGC requiring only some charged state would not itself give equation~\eqref{eq:qgw-epsilon} for the specific state being searched for.

\originalfig{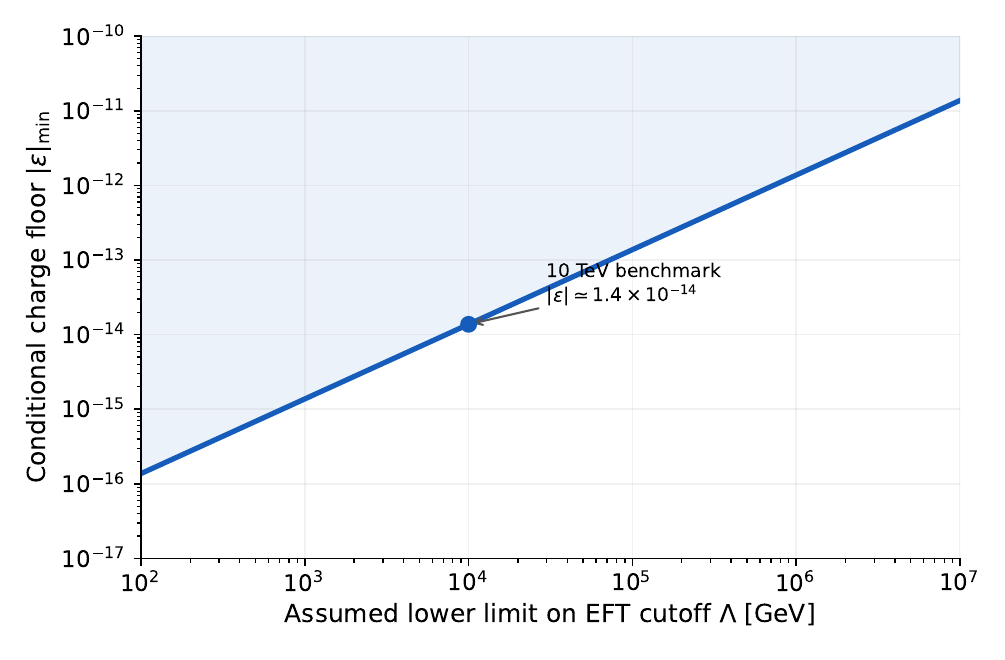}{0.83}{An analytic reconstruction of the conditional magnetic-WGC millicharge floor used in ref.~\cite{AbuAjamieh2025WGC}, $|\eps|_{\min}=\Lambda/(eM_{\rm P})$. The point marks the paper's $10\;\mathrm{TeV}$ benchmark. This is a \emph{theory-assumption-dependent inequality}, not a new accelerator exclusion; the source paper contains the underlying derivation rather than this plotted curve.}{qgwcutoff}

The same work applied the argument to kinetic mixing and to extended $U(1)$ symmetries. For a light extra gauge boson, its LEP-inspired example gives a lower estimate for the mixing coefficient $\chi_{\rm mix}\gtrsim2.9\times10^{-16}$, under the amplitude and cutoff assumptions of that calculation \cite{AbuAjamieh2025WGC}. This $\chi_{\rm mix}$ is a Lagrangian mixing parameter; it is not automatically the electric millicharge $\eps$ measured by a detector. One must first diagonalize the gauge kinetic and mass terms, as discussed in section~\ref{sec:gauge}, and determine whether the photon remains unbroken. The conclusions concerning neutrino charge quantization and a massless photon likewise depend on the assumed low-energy gauge realization and should be read as conditional implications, not as mathematical theorems establishing charge quantization from the WGC alone.

A related study of non-local QED used WGC considerations to derive illustrative upper limits on the non-locality scale of about $49\;\mathrm{TeV}$ from direct information and $15\;\mathrm{TeV}$ from cosmological input \cite{AbuAjamieh2025Nonlocal}. Those scales concern a specified non-local model and must not be interpreted as generic bounds on all kinetic-mixing realizations of mCPs.

\subsection{The generalized scalar WGC: the mediator matters}\label{sec:swgc}
The idea of a scalar WGC asks whether gravitational interactions must be weaker than forces mediated by scalars. Unlike the gauge WGC, there is no comparably standard charged-black-hole-remnant argument forcing a unique scalar statement. Several inequivalent proposals exist, and their application in curved field spaces, at non-stationary backgrounds, or to individual scattering channels remains debated \cite{Dudas2024ScalarWGC,Harlow2023WGC}. This distinction becomes important if the mCP communicates with the Standard Model through a light scalar, a Higgs portal, or an axion-like particle.

Abu-Ajamieh, Okada, and Vempati proposed a \emph{generalized} scalar version by comparing amplitudes at energies beyond the nonrelativistic regime \cite{AbuAjamieh2025ScalarWGC}:
\begin{equation}
  |\mathcal M_{\rm grav}(s)|\lesssim |\mathcal M_{\rm scalar}(s)|.
  \label{eq:qswgc-amplitude}
\end{equation}
Their tree-level implementation uses a finite $s$-channel graviton exchange to avoid the forward singularity of massless-graviton $t$-channel scattering. Equation~\eqref{eq:qswgc-amplitude} should therefore be understood as the \emph{proposed criterion in that prescription}, not as a universal, channel-independent inequality established for all theories. For a Higgs-mediated fermion amplitude the resulting high-energy estimate is
\begin{equation}
  \frac{s}{2\sqrt{2}\,M_{\rm P}^{2}}\lesssim y_f^2
  \quad\Longrightarrow\quad
  \Lambda\lesssim 8^{1/4}\,y_f M_{\rm P},\label{eq:qswgc-yukawa}
\end{equation}
where $y_f$ is the relevant Yukawa coupling and the last step identifies $\sqrt{s}$ with the EFT's validity scale. Small Yukawa couplings then suggest lower scalar-sector cutoffs. For Dirac neutrinos, the paper resolves the flavor structure rather than replacing the full Yukawa matrix by a single mass; its illustrative neutrino-dependent cutoff curves are particularly sensitive to the lightest neutrino mass and the mass ordering. These are constraints on the Higgs-mediated scalar force, not direct exclusions in the $(m_\chi,\eps)$ plane.

\originalfig{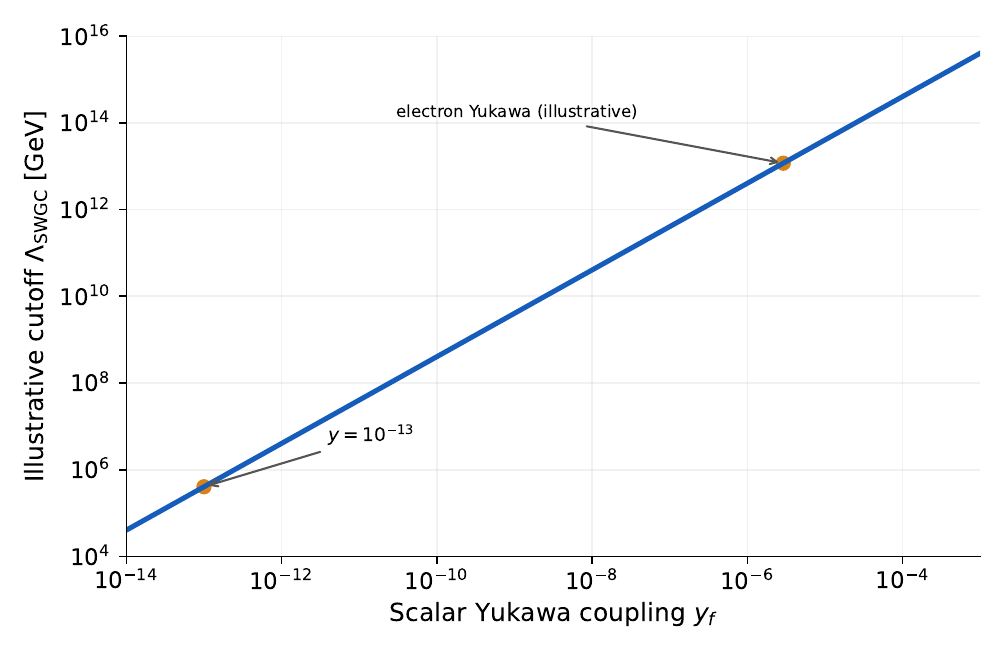}{0.82}{An illustrative plot of the scaling $\Lambda\lesssim8^{1/4}y_fM_{\rm P}$, reconstructed from the high-energy generalized-scalar-WGC bound in ref.~\cite{AbuAjamieh2025ScalarWGC}. The markers illustrate the effect of a small versus an electron-like Yukawa coupling; this simplified display does not reproduce the neutrino mixing and mass-ordering calculation in the paper's Fig.~2.}{qswgccutoff}

The same study investigated axion-like mediators. It obtained lower scalar-WGC estimates on couplings to electrons, nucleons, and photons from scattering amplitudes, then compared the resulting parameter space with laboratory and astrophysical upper limits \cite{AbuAjamieh2025ScalarWGC}. One must specify the axion mass, the relevant momentum scale, the assumed channel, and which couplings are nonzero before importing those inequalities into an mCP model. If an mCP couples only to the photon, adding an unrelated axion coupling bound to its electric-charge exclusion curve has no justification. Conversely, a model with an mCP--scalar Yukawa coupling may face two independent \emph{conditional} consistency tests: a gauge-WGC test of the charge lattice and a scalar-WGC test of the scalar amplitude.

\subsection{Festina Lente: a lower mass floor in de Sitter space}\label{sec:fl}
The gauge WGC is motivated by charged black holes that \emph{fail to decay}. The Festina Lente conjecture concerns a different failure mode in a positive-vacuum-energy background: a charged black hole might \emph{discharge too rapidly}. In de Sitter space the largest charged black holes belong to the Nariai family. When light charged pairs can be produced copiously by the strong electric field near such a hole, the discharge backreaction may prevent a regular evolution to empty de Sitter space. The original FL proposal and its further formulation therefore constrain the mass of each charged species, not merely the most superextremal one \cite{Montero2020FL,Montero2021FL}.

Writing $V=3M_{\rm P}^{2}H^2$ for a vacuum-dominated de Sitter background, a commonly used form of the FL criterion is
\begin{equation}
 \text{FL:}\qquad
 m^4\gtrsim 2(gq)^2V
 \quad\Longleftrightarrow\quad
 m^2\gtrsim\sqrt{6}\,g|q|M_{\rm P}H.
 \label{eq:qfl}
\end{equation}
The physical origin is the suppression $\exp[-\pi m^2/(g|q|E)]$ of Schwinger pair creation, with the charged-Nariai electric field of order $E\sim M_{\rm P}H$. The result is a \emph{lower} mass condition, the opposite logical direction to the electric WGC's existence of an adequately light state. Its application presupposes a sufficiently long-range gauge field in a vacuum-dominated or quasi-de Sitter geometry. A mediator with mass greater than the appropriate Hubble scale cannot be treated as a horizon-range massless force in this argument.

\originalfig{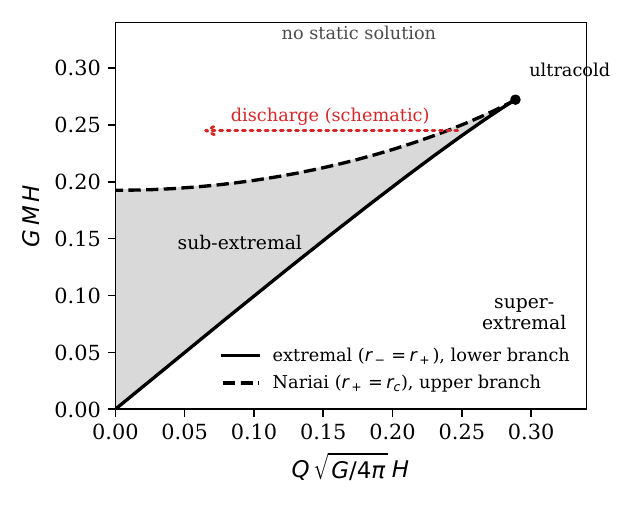}{0.72}{Published charged Reissner--Nordstr\"om--de Sitter black-hole mass--charge diagram (the ``shark-fin'' plot) from ref.~\cite{AbuAjamieh2026ThermalFL}. The gray region contains subextremal static black holes; the solid and dashed boundaries are the extremal and Nariai families. The red discharge arrow is schematic and indicates the qualitative direction of discharge rather than a quasi-static trajectory through solution space.}{qnariai}

For a particle with $g|q|=|\eps|e$, equation~\eqref{eq:qfl} becomes
\begin{equation}
 m_\chi\gtrsim (2e^2\eps^2V)^{1/4}
 \simeq1.5\;\mathrm{meV}\,\sqrt{|\eps|}
 \qquad (V^{1/4}=2.24\;\mathrm{meV}).
 \label{eq:qfl-present}
\end{equation}
The current vacuum energy is so small that this conventional zero-temperature inequality is most interesting for ultralight particles. The bounds at the current epoch are not directly interchangeable with those during inflation, when $H$ and the vacuum-energy scale are enormously larger.

\subsection{The inflationary FL application and its qualifications}\label{sec:fl-inflation}
Abu-Ajamieh \emph{et al.} applied FL during inflation and combined it with a minimal reheating temperature compatible with primordial nucleosynthesis \cite{AbuAjamieh2026WGCFL}. Assuming the charged state has approximately constant mass and charge over the relevant epoch, and identifying the inflationary Hubble scale with the energy available for instantaneous reheating, the argument gives
\begin{align}
 3M_{\rm P}^2H_I^2&\simeq\frac{\pi^2g_{*,\rm reh}}{30}\,T_{\rm reh}^4,\nonumber\\
 |\eps|&\lesssim \frac{\sqrt{15}}{\pi e\sqrt{g_{*,\rm reh}}}
           \frac{m_\chi^2}{T_{\rm BBN}^2}
 \simeq1.2\times10^{-12}\left(\frac{m_\chi}{1\;\mathrm{eV}}\right)^2,
 \label{eq:qfl-inflation}
\end{align}
where the displayed numerical estimate is the one given in the paper for $T_{\rm BBN}=1\;\mathrm{MeV}$ and $g_{*,\rm reh}=10.75$. The estimate becomes stronger if the assumed minimum inflationary Hubble rate is larger. An updated comparison relevant for millicharged particles is given by the combined bounds in figure~\ref{fig:tfl4}.

Two limitations are important. First, an inflationary mass $m_\chi(\phi_I)$ need not equal the mass observed after reheating: a rolling scalar background can alter masses, kinetic mixing, and gauge symmetry. The paper discusses this explicitly. Second, the thermal environment of reheating should not be treated automatically as a pure de Sitter state. The condition that vacuum energy dominate is separate from the condition that a radiation bath is hot enough for nucleosynthesis. Ref.~\cite{AbuAjamieh2026ThermalFL} revisits the application of discharge-based bounds to reheating and emphasizes that the full thermal-FL condition cannot be imposed on an ordinary radiation-dominated reheating bath as though its energy density were a cosmological constant. Thus equation~\eqref{eq:qfl-inflation} must retain its original inflationary and background assumptions; it is not a model-independent ``BBN exclusion.''

The combined WGC/FL paper also derives conditional constraints on fifth forces and an effective Higgs quartic and discusses a magnetic-FL-inspired bound on the cutoff \cite{AbuAjamieh2026WGCFL}. For example, it obtains an upper estimate $\lambda_{\rm eff}(\Lambda)\lesssim y_e^4(\Lambda)M_{\rm P}^2/\Lambda^2$ upon identifying the instability scale with a new-physics threshold. These are interesting cross-sector connections, but the assumed background, field-dependent electron mass, and identification of $\Lambda$ must be made explicit before using them as vacuum-stability conclusions. In particular, the fifth-force extension to a massive mediator requires additional assumptions about whether black-hole discharge remains approximately the same as in the unbroken theory.

\subsection{Thermal Festina Lente: thermal carriers change the result}\label{sec:tfl}
The original FL estimate focuses on pair creation in a nearly zero-temperature electric field. What changes if a radiation bath is present but the vacuum energy still dominates? Earlier finite-temperature discussions imposed
\begin{equation}
 \rho_R=\sigma T^4\lesssim cV,
 \qquad T\leq T_{\max}\equiv\left(\frac{cV}{\sigma}\right)^{1/4},
 \qquad\sigma=\frac{\pi^2}{30}g_*(T),
 \label{eq:qtfl-temperature}
\end{equation}
with $c$ of order unity \cite{Montero2021FL}. The newer study \emph{Thermal Festina Lente} goes further: it calculates thermal assistance to pair creation and, more importantly in the parameter region of interest, the current carried by a pre-existing thermal population of charged particles \cite{AbuAjamieh2026ThermalFL}. The effect is not simply to replace $m$ by a thermal mass inside the Schwinger exponent.

For a charged Dirac species with two spin states and negligible chemical potential, the number density \emph{per sign of charge} is
\begin{equation}
 n_\chi(T)=g_s\int\frac{\dd^3p}{(2\pi)^3}
 \frac{1}{\exp(\sqrt{p^2+m_\chi^2}/T)+1}
 \simeq g_s\left(\frac{m_\chi T}{2\pi}\right)^{3/2}e^{-m_\chi/T}
 \quad (m_\chi\gg T),\label{eq:qtfl-density}
\end{equation}
where $g_s=2$. The black-hole electric field accelerates positive and negative carriers in opposite directions, allowing a conduction current $J\simeq2g|q|n_\chi\bar v$. If this current screens the near-horizon field within a Hubble time, the geometry can undergo the rapid evolution that FL seeks to avoid. In the benchmark model the screening condition is
\begin{equation}
 2g|q|n_\chi\bar v>\sqrt{6}\,M_{\rm P}H^2.
 \label{eq:qtfl-screen}
\end{equation}
Substituting equation~\eqref{eq:qtfl-density} yields an implicit bound
\begin{align}
 m_\chi&\gtrsim \ell\,T_{\max},\label{eq:qtfl-floor}\\[-2pt]
 \ell&\equiv\ln\!\left[\frac{2g_sg|q|\bar v}{\sqrt{6}\,M_{\rm P}H^2}
 \left(\frac{m_\chi T_{\max}}{2\pi}\right)^{3/2}\right],
 \label{eq:qtfl-log}
\end{align}
where $m_\chi$ appears on both sides and the precise threshold is computed with the full thermal density and the paper's drift prescription \cite{AbuAjamieh2026ThermalFL}. In contrast to the $m\propto\sqrt{g|q|}$ scaling of conventional FL, the bound in this Boltzmann region depends \emph{logarithmically} on charge. That difference explains why thermal FL can remain relevant for extremely weak couplings.

The thermal mechanism has an endpoint: when the charge is so small that even an unsuppressed relativistic population cannot neutralize the field in a Hubble time, there is no thermal discharge bound. At fixed $T$ this occurs below
\begin{equation}
 (g|q|)_{\min}=\frac{\sqrt6 M_{\rm P}H^2}{2n_\chi(m_\chi=0,T)}.
 \label{eq:qtfl-endpoint}
\end{equation}
For the \emph{present} vacuum energy, the paper's formal benchmark $c=1$, $g_*=2$ gives $T_{\max}\simeq2.5\;\mathrm{meV}$ and $(g|q|)_{\min}\simeq1.5\times10^{-30}$ (equivalently $|\eps|_{\min}\simeq5\times10^{-30}$ for electric charge) \cite{AbuAjamieh2026ThermalFL}. This lower end is physically essential: extrapolating equation~\eqref{eq:qtfl-floor} to arbitrarily small charge would be incorrect.

\begin{table}[tbp]\centering\small
\begin{tabularx}{\textwidth}{lYY}\toprule
Example physical charge $g|q|$ & Thermal FL lower mass floor at $V_0$ & Interpretation\\\midrule
$e$ & $0.18\;\mathrm{eV}$ & Unit electric charge; benchmark Dirac species\\
$10^{-10}e$ & $0.12\;\mathrm{eV}$ & Small electric millicharge\\
$10^{-15}e$ & $0.095\;\mathrm{eV}$ & Much smaller electric millicharge\\
$10^{-21}e$ & $0.059\;\mathrm{eV}$ & Near current experimental charge-neutrality scales\\
$10^{-24}$ & $0.043\;\mathrm{eV}$ & Extremely weak physical $U(1)$ coupling\\
$10^{-26}$ & $0.031\;\mathrm{eV}$ & Near the lower robustly quoted range\\\bottomrule
\end{tabularx}
\caption{Selected \emph{source-tabulated} thermal-FL central values from ref.~\cite{AbuAjamieh2026ThermalFL}, Table~1, with $c=1$, $g_*=2$ and a Dirac particle. The entries written as $10^{-n}$ mean $g|q|=10^{-n}$, not $\eps=10^{-n}$; the distinction matters because $g|q|=e|\eps|$. Changes to the thermal bath, charge-carrier multiplicity, or discharge normalization modify the bound.}\label{tab:qtflnumbers}
\end{table}

\subsubsection{Comparison of the discharge mechanisms}
The distinction between the two thermal mechanisms is crucial. At high temperature relative to $T_c=g|q|E_N/(2m)$, with $E_N=\sqrt{2V}$, photon fusion produces pairs at a rate proportional to $(gq)^4mT^3\exp(-2m/T)$. Since each pair carries charge, the resulting current has five powers of $gq$, whereas conduction by the equilibrium population has only one. In the nonrelativistic regime the photon-fusion threshold is obtained from
\begin{equation}
 \frac{2m}{T}\gtrsim\ln\left[\frac{g|q|\alpha_Q^2mT^3}{\pi^2\sqrt{6}M_{\rm P}H^3}\right],\qquad \alpha_Q=\frac{(gq)^2}{4\pi}.
\end{equation}
The approximation is used only for $m\geq10T$. By contrast, the zero-temperature Schwinger rate gives a discharge-time condition of the form
\begin{equation}
 m^2\gtrsim \frac{g|q|E_N}{\pi}\ell_S,\qquad \ell_S=3\ln\left[\frac{g|q|}{(2\pi^3H/(\sqrt6 M_{\rm P}))^{1/3}}\right],
\end{equation}
when $\ell_S>0$. Figure~\ref{fig:tfl2} displays these three alternatives and the conventional FL estimate. At the present vacuum energy the thermal conduction threshold dominates the other calculated channels; retaining only a constant exponent would miss the large logarithm. Near the endpoint the nonrelativistic expression cannot be used, and the full Fermi--Dirac density is necessary. The benchmark is a formal equilibrium envelope, not a demonstration that a weakly coupled population is actually thermalized in the present Universe. The discharge criterion also assumes ballistic transport and a sufficient change in the throat geometry; the sensitivity of the current is not a complete uncertainty estimate \cite{AbuAjamieh2026ThermalFL}.
\originalfig{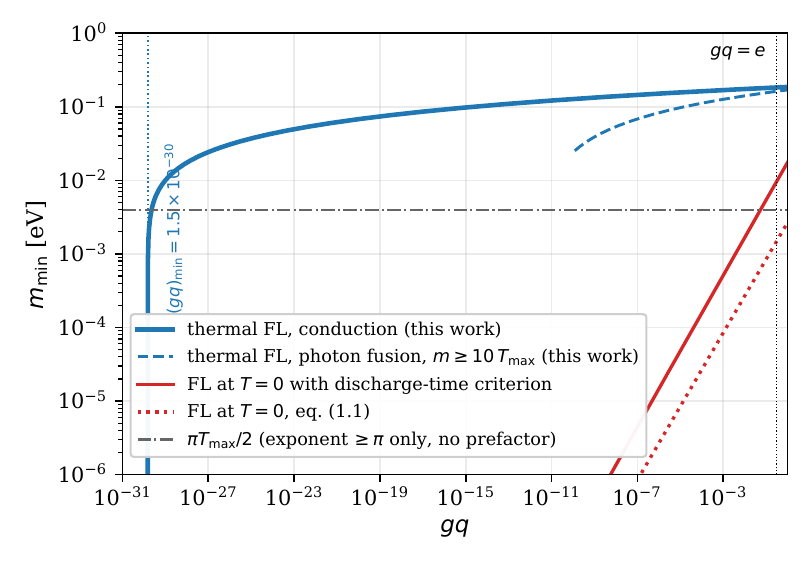}{0.88}{Published Fig.~2 from ref.~\cite{AbuAjamieh2026ThermalFL}. It compares the lower mass bound from thermal FL conduction with the photon-fusion estimate, the zero-temperature FL bound using the discharge-time criterion, the original zero-temperature FL expression, and the exponent-only reference line $\pi T_{\max}^2/2$. The sharp left endpoint of the thermal-conduction curve marks the minimum physical charge below which a thermal population cannot discharge the black hole within one Hubble time.}{tfl2}

\subsubsection{An ultralight gauged $B-L$ and the neutrino mass scale}
Suppose the $B-L$ gauge boson is lighter than $H_\Lambda$ and neutrinos are Dirac particles, so all three mass eigenstates have the same magnitude of $B-L$ charge. The relevant lower mass bound follows from eq.~\eqref{eq:qtfl-floor} with $g|q|=g_{B-L}$. A complementary constraint comes from summing the currents of the three states: for normal ordering their masses obey $m_2^2=m_1^2+\Delta m_{21}^2$ and $m_3^2=m_1^2+\Delta m_{31}^2$. Figure~\ref{fig:tfl3} illustrates the interplay of the lower mass floor with the upper limits on neutrino masses. The gray region represents the approximate laboratory fifth-force and equivalence-principle limit. The KATRIN bound is on $m_\beta^2=\sum_i|U_{ei}|^2m_i^2$, not directly on the lightest mass, but supplies a conservative upper bound on it. Cosmological upper limits depend on the assumed cosmology and mass ordering; the 23 meV limit used in the source is the DESI DR2 BAO+CMB lightest-mass limit with oscillation information included, not a naive conversion of an unconstrained mass-sum posterior.
\originalfig{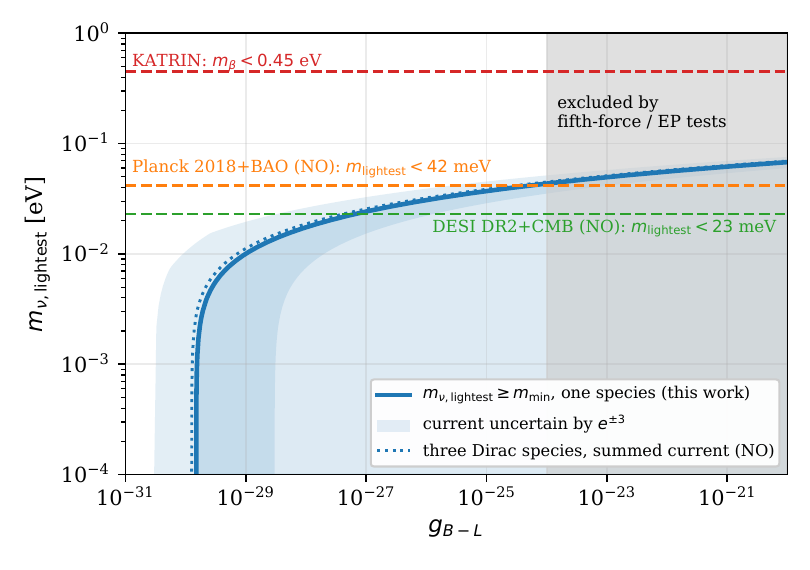}{0.88}{Published Fig.~3 from ref.~\cite{AbuAjamieh2026ThermalFL}. The blue region is thermally excluded for a gauged $B-L$ interaction under the benchmark assumptions. The darker curve is the one-species threshold, the light-blue band varies the current normalization by $e^{\pm3}$, and the dotted curve sums the three Dirac-neutrino currents for normal ordering. The dashed horizontal lines show the KATRIN, Planck+BAO, and DESI DR2+CMB limits on the lightest neutrino mass, while the gray region indicates the laboratory fifth-force/equivalence-principle exclusion quoted in the source.}{tfl3}
For the two-polarization bath with $c=1$, the source finds a DESI crossing at $g_{B-L}\simeq7\times10^{-28}$ (varying between $3\times10^{-29}$ and $1.3\times10^{-26}$ with the specified normalization band). The three-species fixed-temperature crossing is $4\times10^{-28}$, while a common energy budget including photons and neutrinos gives about $3\times10^{-27}$. With Planck+BAO the central crossing is instead $6\times10^{-25}$. The benchmark mass floor ranges from 10 to 43 meV for couplings between $10^{-29}$ and $10^{-24}$. Reducing $c$ to 0.1 moves the DESI crossing to $2.2\times10^{-24}$, above the laboratory limit; for $c=0.01$ the crossing is near $2\times10^{-18}$. Thus the apparent gain over laboratory tests is sensitive to the thermal energy budget, which is not fixed by a top-down derivation. Under the additional magnetic FL hypothesis the source quotes a coupling floor of order $6\times10^{-61}$; this is distinct from the much larger conduction endpoint \cite{AbuAjamieh2026ThermalFL}.

\subsubsection{The mass--millicharge exclusion plane}
For electromagnetism the physical charge is $g|q|=e|\eps|$. The phenomenological consequence of the thermal bound is especially transparent in the $(m,|\eps|)$ plane of figure~\ref{fig:tfl4}: the conjecture disfavors points to the left of the thermal threshold at a fixed charge, rather than setting a charge-independent lower mass limit. Conventional FL gives $m\gtrsim1.5\,\mathrm{meV}\sqrt{|\eps|}$. The discharge-time prescription terminates at $|\eps|\simeq8\times10^{-20}$, and crosses the conventional curve near $2\times10^{-19}$. Thermal conduction instead persists down to $|\eps|\simeq5\times10^{-30}$ for the formal benchmark. The quoted mass floors at $|\eps|=10^{-10},10^{-15},10^{-21}$ are respectively 0.12, 0.095 and 0.059 eV. These values explain the broad gold region in the source figure: the logarithmic dependence makes even very weak charges relevant until conduction switches off.
\originalfig{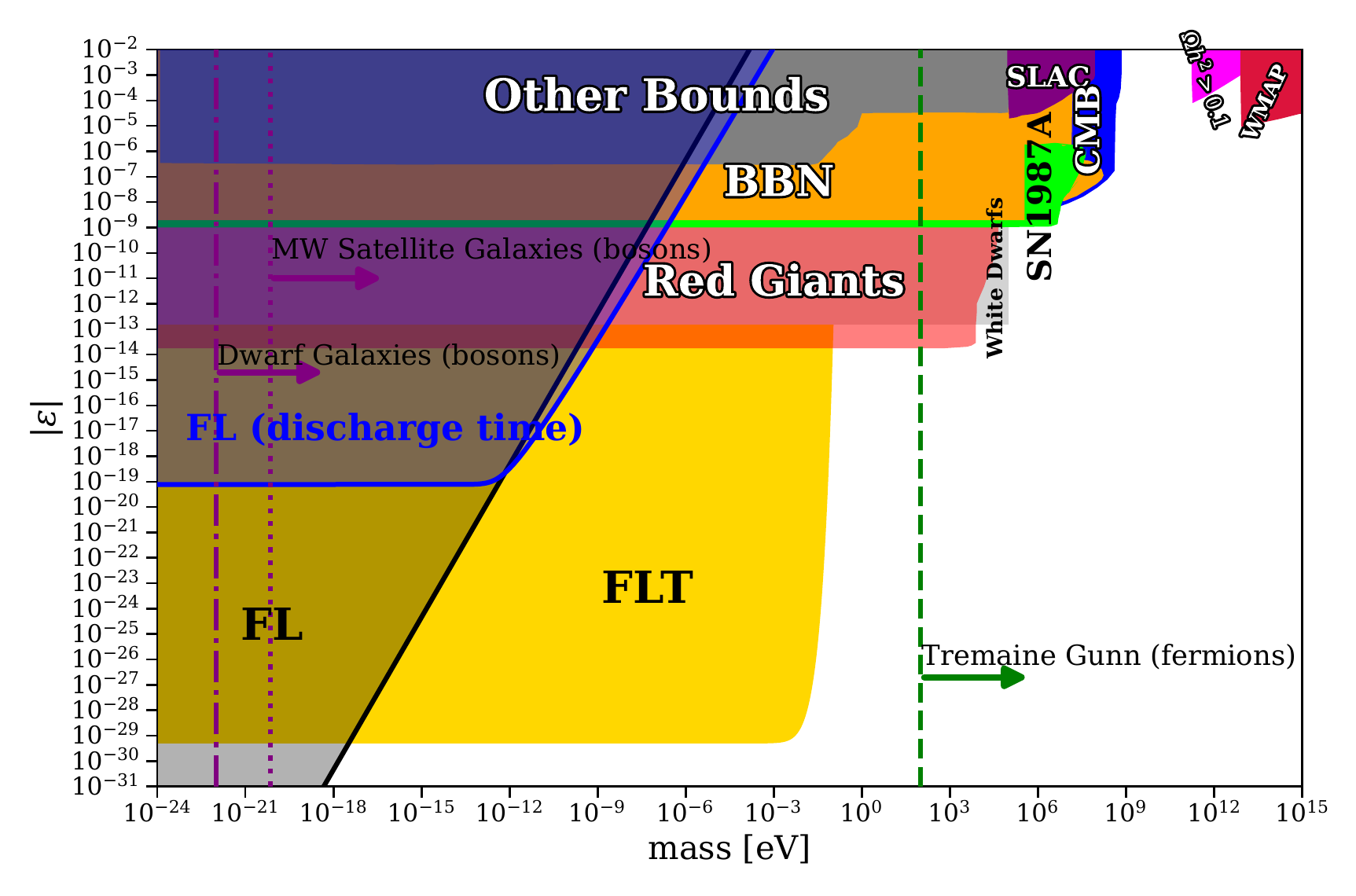}{1.0}{Updated published combined millicharged-particle bounds plot supplied by the authors and used here in place of the older inflationary-FL comparison plot. The gold region labeled FLT is excluded by Thermal Festina Lente, the olive region labeled FL is excluded by the zero-temperature Festina Lente inequality, and the blue curve labeled FL (discharge time) shows the alternative discharge-time implementation. The remaining colored regions summarize external astrophysical, cosmological, and laboratory bounds shown in ref.~\cite{AbuAjamieh2026WGCFL}. The galaxy and Tremaine--Gunn arrows are conditional dark-matter mass limits, not generic bounds on any electrically charged relic.}{tfl4}
The accelerator limits probe production or scattering, while BBN, CMB and relic-density limits involve a cosmological population and its thermal or interaction history. Red-giant, white-dwarf and supernova bounds require the appropriate stellar production and transport calculation. The bosonic galaxy limits and fermionic Tremaine--Gunn bound apply only when the candidate constitutes the relevant dark matter; neither follows merely from nonzero electric charge. In particular, the bosonic mass arrows do not turn the Dirac thermal conduction calculation into a scalar calculation. The source composite plot is a historical comparison rather than a single statistical combination. It is nevertheless extremely useful because it makes the qualitatively new low-mass, low-charge regime opened by thermal FL immediately visible. 

\subsubsection{Neutrino electric millicharges}
A concrete charge assignment is obtained by shifting hypercharge as $Y\to Y+2\eps(B-L)$ in the convention $Q=T_3+Y/2$, with right-handed neutrinos included to cancel anomalies. In this case the three Dirac neutrinos share $q_\nu=-\eps e$, and the neutron acquires the opposite charge. An atom with $N$ neutrons consequently carries charge $-Nq_\nu$. Neutrality tests then give the source's laboratory limit $|\eps_\nu|<10^{-21}$ for this correlated assignment. It is not a universal constraint on every possible flavor-dependent charge model.
\originalfig{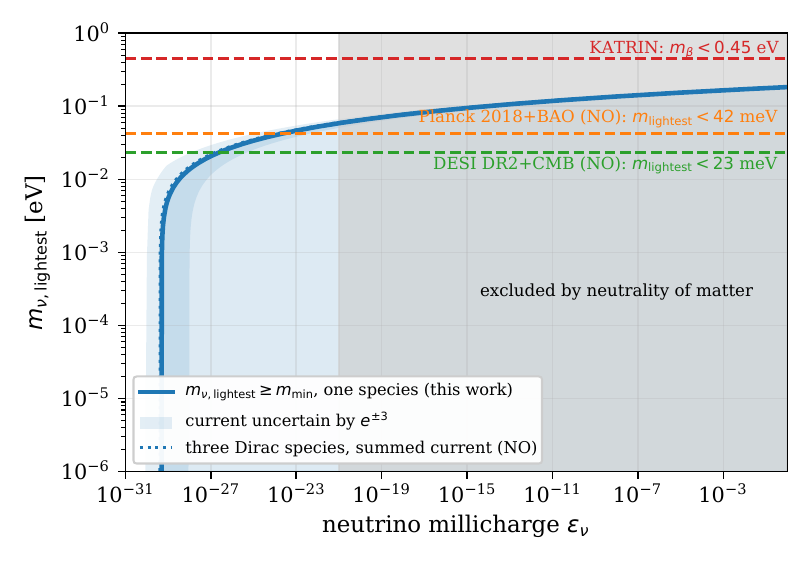}{0.88}{Published Fig.~5 from ref.~\cite{AbuAjamieh2026ThermalFL}. The blue region is excluded by thermal FL for a common Dirac neutrino millicharge assignment. The lighter blue band varies the current normalization by $e^{\pm3}$, and the dotted curve gives the summed three-species current for normal ordering. The dashed horizontal lines show the KATRIN, Planck+BAO, and DESI DR2+CMB bounds on the lightest neutrino mass, while the gray region indicates the matter-neutrality exclusion for the correlated charge assignment.}{tfl5}
For the central benchmark the source finds $|\eps_\nu|\lesssim2\times10^{-24}$ with Planck+BAO and $|\eps_\nu|\lesssim2\times10^{-27}$ with DESI DR2; the respective normalization sensitivity ranges are $10^{-25}$--$4\times10^{-23}$ and $10^{-28}$--$4\times10^{-26}$. KATRIN alone does not yield an improved charge bound because its upper mass limit exceeds the entire thermal threshold over $|\eps_\nu|\leq1$. For $c=0.1$ the DESI crossing relaxes to roughly $7\times10^{-24}$, while for $c=0.01$ the improvement over matter neutrality disappears. The central thermal result allows nonzero charges below the crossing, unlike the stronger conditional magnetic-WGC argument of section~\ref{sec:gwgc}; the latter also assumes that the small charge determines the cutoff. This distinction is essential: neither the electric WGC, already satisfied by the electron for electromagnetism, nor the thermal-FL inequality alone proves exact neutrino neutrality \cite{AbuAjamieh2026ThermalFL,AbuAjamieh2025WGC}.

The same study examines the electroweak phase transition, effective Higgs operators, and inflation. In its analysis an electron-like charged spectrum during ordinary slow-roll inflation challenges FL-type discharge conditions unless electromagnetic gauge symmetry, charged masses, or the thermal/background assumptions change. This is a consistency tension \emph{within the conjectural framework}; it is not evidence that standard cosmology has experimentally failed. The authors explicitly distinguish a \emph{formal maximal thermal bath} permitted by vacuum dominance from the radiation-dominated reheating universe, for which that bound should not be applied mechanically \cite{AbuAjamieh2026ThermalFL}.

\subsection{How should the different inequalities be compared?}\label{sec:qg-comparison}
It is tempting to draw a single ``quantum-gravity excluded region'' on top of the laboratory constraints of this review. That would obscure several differences:
\begin{table}[tbp]\centering\small
\begin{tabularx}{\textwidth}{lYY}\toprule
Criterion & Basic physical condition & What is required before applying it to an mCP?\\\midrule
Electric WGC & Some superextremal charged state, $m\lesssim g|q|M_{\rm P}$ & Full light charged spectrum and relevant exact $U(1)$\\
Magnetic WGC & A UV/EFT scale of order $gM_{\rm P}$ & Gauge normalization, charge lattice, definition of cutoff and any Higgsing/mixing\\
Generalized scalar WGC & Chosen scalar amplitude exceeds a gravitational comparison amplitude & Scalar mediator, Yukawas, energy and channel prescription\\
Zero-temperature FL & Charged-Nariai discharge sufficiently suppressed & Quasi-de Sitter vacuum, long-range gauge field, charge and mass at that epoch\\
Inflationary FL & FL plus a relation between inflation, reheating and a mass/charge history & Inflationary vacuum dominance, reheating assumptions and time-dependent spectrum\\
Thermal FL & Thermal current cannot discharge the black hole in a Hubble time & Fixed bath, $c,g_*$, carrier statistics, $m_A<H$, drift/discharge criterion and endpoint\\\bottomrule
\end{tabularx}
\caption{The conceptual differences between the conjectures. None of the rows is a direct detector event-count constraint. Their implications should be displayed separately from observed laboratory and astrophysical exclusions.}\label{tab:qgcomparison}
\end{table}

Notice especially that two logically distinct quantifiers occur. The minimal electric WGC says \emph{there exists} a sufficiently light charged state; FL, as formulated in these references, supplies a restriction on \emph{each} sufficiently long-range charged state. Combining them to bound a specific mCP is justified only after the gauge sector and charged spectrum are fixed. Likewise, a physical millicharge $|\eps|e$ is not necessarily the fundamental integer charge unit of a hidden $U(1)$, and a massive dark photon need not satisfy the assumptions used to constrain a massless photon. These points are essential in kinetically mixed models.

A further distinction is empirical. Cosmic microwave background and stellar limits in sections~\ref{sec:cosmology} and~\ref{sec:stars} constrain physical processes in an astrophysical history; equations~\eqref{eq:qgw-epsilon}, \eqref{eq:qfl-inflation}, and~\eqref{eq:qtfl-floor} constrain models if additional quantum-gravity statements and background prescriptions are accepted. In particular, the thermal FL paper's $(m_\chi,\eps)$ regions should be labeled \emph{conjecture-disfavored under the quoted conditions}, not ``observationally ruled out.'' Independent work also cautions against treating low-energy magnetic-WGC cutoffs and scalar-WGC amplitude prescriptions as automatic universal EFT vetoes \cite{Saraswat2017WGEFT,Dudas2024ScalarWGC,Harlow2023WGC}.

\section{Synthesis and open directions}\label{sec:outlook}
\subsection{What is established}
Millicharged particles are a theoretically consistent and experimentally well-defined class of targets when their gauge structure and particle content are specified. Kinetic mixing supplies a simple origin for a small electric coupling; direct hypercharge and more elaborate gauge constructions provide alternatives. The field now contains actual dedicated collider and low-threshold searches, not only indirect arguments or detector concepts.

The principal experimental lesson is complementarity. High-energy sources reach larger masses; intense low-energy sources and low thresholds reach smaller charges; precision sensors can address slow or coherent populations; stars and cosmology probe extremely weak interactions through long times and large volumes. No one instrument covers all these physical regimes.

\subsection{Where further work is especially useful}
Several directions recur across the literature. First, production uncertainties deserve continued attention, particularly proton bremsstrahlung, forward hadron spectra, and secondary showers. Data-driven virtual-photon methods and public differential flux tables can improve many experiments simultaneously \cite{a2512.04153,a2605.13964}.

Second, material response at very low energy is a central ingredient rather than a detector detail. Measurements and validated calculations of dielectric functions, ionization yields, and few-electron selection efficiency can change reach more substantially than modest exposure increases. The SENSEI and reactor-CCD results demonstrate the value of combining these disciplines \cite{a2305.04964,a2405.16316}.

Third, charged-particle transport across Galactic, terrestrial, and laboratory environments remains model sensitive. A coherent treatment connecting a cosmic population to a detector distribution would clarify comparisons among halo scattering, ion traps, electrostatic accumulation, and deflection \cite{a2012.03957,a2510.25834}. It must include finite supply, screening, magnetic fields, and loss mechanisms.

Fourth, stellar studies benefit from updated production rates and self-consistent evolution. The TRGB, late-stage, and AGB analyses show that changing the relevant evolutionary stage can open new mass sensitivity \cite{a2309.06465,a2604.02419,a2605.30422}. Reliable uncertainties and public rate implementations are as valuable as an improved central bound.

Finally, future detector programs should publish response and background information in forms suitable for reinterpretation. A reproducible likelihood or efficiency table can outlive one benchmark model. It makes genuine progress distinguishable from differences in optimistic assumptions.

\FloatBarrier
\appendix
\section{Derivations and consistency checks}\label{app:derivations}
\subsection{Dirac pair production from the spin trace}
This appendix derives several formulas used in the main text. The purpose is to make normalization, particle counting, and approximation choices explicit. Unless otherwise stated, all cross sections are tree-level, initial spins are averaged, final spins are summed, and the species is a pointlike Dirac fermion. These derivations supply the elementary ingredients used in accelerator and scattering studies such as Refs.~\cite{a1806.03310,a1902.03246}; they do not include the production spectra or detector simulations of those papers.

For $e^-(p_1)e^+(p_2)\to\chi(k_1)\bar\chi(k_2)$ through a photon,
\begin{equation}
 \mathcal M=\frac{\eps e^2}{s}
 [\bar v(p_2)\gamma^\mu u(p_1)]
 [\bar u(k_1)\gamma_\mu v(k_2)].
\end{equation}
Using $\sum u\bar u=\slashed p+m$, $\sum v\bar v=\slashed p-m$, and
\begin{equation}
 \Tr(\gamma^\mu\gamma^\nu\gamma^\rho\gamma^\sigma)
 =4(g^{\mu\nu}g^{\rho\sigma}-g^{\mu\rho}g^{\nu\sigma}+g^{\mu\sigma}g^{\nu\rho}),
\end{equation}
the massless-electron center-of-mass expression reduces to
\begin{equation}
 \overline{|\mathcal M|^2}=\eps^2e^4
 [1+\cos^2\theta+(1-\beta_\chi^2)\sin^2\theta].
\end{equation}
The two-body phase-space formula is
\begin{equation}
 \frac{\dd\sigma}{\dd\Omega}=\frac{\beta_\chi}{64\pi^2s}
 \overline{|\mathcal M|^2}.
\end{equation}
Integrating the azimuth produces eq.~\eqref{eq:angulardirac}. The remaining angular integral is
\begin{equation}
 \int_{-1}^{1}\dd z\,[1+z^2+(1-\beta^2)(1-z^2)]
 =\frac83\left(1+\frac{1-\beta^2}{2}\right),
\end{equation}
which yields eq.~\eqref{eq:diracpair}. Two checks are immediate: at $m_\chi\to0$, the result is $\eps^2$ times the massless muon-pair cross section; at threshold, it vanishes as $\beta_\chi$.

For a scalar pair, the current is proportional to $(k_1-k_2)^\mu$. It vanishes with the relative momentum at threshold, adding two powers of $\beta_\chi$ to the phase-space factor. Its differential distribution is proportional to $\sin^2\theta$, so its angular acceptance also differs from that of a Dirac pair. Multiplying a fermion event count by one quarter is therefore accurate only in the high-energy limit with matching inclusive acceptance.

\subsection{Electron scattering and a useful invariant check}
For $\chi(p)e(k)\to\chi(p')e(k')$, define $s=(p+k)^2$, $t=(p-p')^2$, and $u=(p-k')^2$. Let $m=m_\chi$ and $M=m_e$. The spin-averaged squared amplitude is
\begin{equation}
 \overline{|\mathcal M|^2}=\frac{2\eps^2e^4}{t^2}
 \left[(s-m^2-M^2)^2+(u-m^2-M^2)^2+2t(m^2+M^2)\right].\label{eq:scattertrace}
\end{equation}
In the target rest frame, the incident total energy is $E$, the target recoil is $T$, and
\begin{equation}
 s-m^2-M^2=2ME,\quad
 u-m^2-M^2=-2M(E-T),\quad t=-2MT.
\end{equation}
The invariant flux factor contains
\begin{equation}
 \lambda(s,m^2,M^2)=[s-(m+M)^2][s-(m-M)^2]=4M^2(E^2-m^2).
\end{equation}
Since $\dd\sigma/\dd t=\overline{|\mathcal M|^2}/(16\pi\lambda)$ and $|\dd t/\dd T|=2M$, substitution gives eq.~\eqref{eq:exactrecoil}. The cross section scales as energy$^{-3}$ when differential in an energy, as it should.

For $T\ll E$ and $E\gg m$, the leading numerator is $2E^2$, giving the $1/T^2$ expression. For a nonrelativistic projectile, keep $p^2=m^2v^2$ before expanding. Dropping $m$ in a formula and then using it for a halo particle is not a legitimate approximation. The relativistic and nonrelativistic limits must be taken in the appropriate order.

\subsection{Maximum recoil from two-body kinematics}
In the center-of-mass frame, the maximum momentum transfer is $-t_{\max}=4p_*^2$, where
\begin{equation}
 p_*^2=\frac{\lambda(s,m^2,M^2)}{4s}.
\end{equation}
Using $-t=2MT$ and $s=m^2+M^2+2ME$ gives
\begin{equation}
 T_{\max}=\frac{\lambda(s,m^2,M^2)}{2Ms}
 =\frac{2M(E^2-m^2)}{m^2+M^2+2ME}.
\end{equation}
For a nonrelativistic incident particle, set $E=m+mv^2/2+\cdots$. The numerator becomes $2Mm^2v^2$, and the leading denominator is $(m+M)^2$, recovering $2\mu^2v^2/M$. This derivation makes clear that the maximum recoil is set by incident momentum, not by the rest mass alone.

\subsection{Integrating screened Coulomb transport}
Take a Yukawa-screened potential $V(r)=Z\alpha\eps e^{-k_Dr}/r$ in the Born regime. Its momentum-space form is $4\pi Z\alpha\eps/(Q^2+k_D^2)$, leading to
\begin{equation}
 \frac{\dd\sigma}{\dd\Omega}=\frac{4\mu^2Z^2\alpha^2\eps^2}{(Q^2+k_D^2)^2},\qquad
 Q^2=2\mu^2v^2(1-\cos\theta).
\end{equation}
Introduce $x=1-\cos\theta$, which runs from zero to two. Then
\begin{equation}
 \sigma_T=8\pi\mu^2Z^2\alpha^2\eps^2
 \int_0^2\frac{x\,\dd x}{(2\mu^2v^2x+k_D^2)^2}.
\end{equation}
The antiderivative contains $\ln(ax+b)+b/(ax+b)$. Evaluating the endpoints gives eq.~\eqref{eq:transport}. At $R\ll1$,
\begin{equation}
 \ln(1+R^2)-\frac{R^2}{1+R^2}=\frac{R^4}{2}+O(R^6),
\end{equation}
so the apparent $v^{-4}$ factor cancels at leading order when the screening scale is fixed. At $R\gg1$, the bracket tends to $\ln R^2-1$. These limits are useful numerical tests because subtracting two nearly equal terms at small $R$ can lose precision.

\originalfig{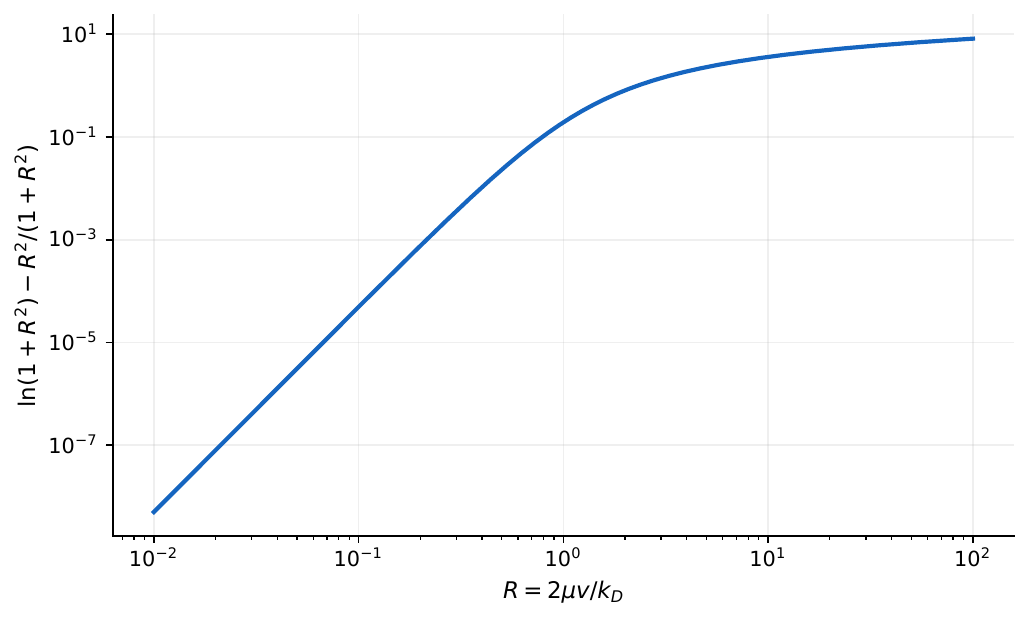}{0.9}{Original evaluation of the screening bracket in eq.~\eqref{eq:transport}. Its small-$R$ behavior is $R^4/2$ and its large-$R$ behavior is logarithmic. A fixed screening momentum is assumed; real plasmas determine it dynamically.}{screening}

\subsection{Checking kinetic diagonalization algebraically}
The kinetic matrix in eq.~\eqref{eq:kinmix} is
\begin{equation}
 K=\begin{pmatrix}1&\kappa\\\kappa&1\end{pmatrix},\qquad
 \begin{pmatrix}\widehat A\\\widehat X\end{pmatrix}
 =S\begin{pmatrix}A\\X\end{pmatrix},\qquad
 S=\begin{pmatrix}(1-\kappa^2)^{-1/2}&0\\-\kappa(1-\kappa^2)^{-1/2}&1\end{pmatrix}.
\end{equation}
Direct multiplication gives $S^TKS=I$. The current vector transforms by $S^T$, producing eq.~\eqref{eq:canonical}.

Adding a mass term before or after a field redefinition gives the same physics only if the mass matrix is transformed too. For example, $m_X^2\widehat X^2/2$ becomes a mixed quadratic expression in this basis. Diagonalizing only the kinetic term and then declaring both fields mass eigenstates is incorrect. The massless-pole residue in the current-current propagator provides a basis-invariant definition of long-range electric charge.

\subsection{From a vector-meson width to a millicharged width}
Suppose a vector meson couples to the electromagnetic current through a matrix element $\langle0|J^\mu_{\rm em}|V\rangle=f_Vm_V\epsilon_V^\mu$. The unknown hadronic factor appears identically in its electromagnetic decays to ordinary and millicharged Dirac pairs. Dividing the widths cancels $f_V$, leaving the charge-squared factor and the two-body mass dependence in eq.~\eqref{eq:vectorbr}.

This cancellation does not extend to non-electromagnetic decay mechanisms or different spin. It also does not determine the meson production cross section. The ratio is most useful when a reliable measured leptonic branching fraction is available and the electromagnetic channel dominates the decay being used. For a broad resonance, integrating over its spectral shape can be required.

For a pseudoscalar Dalitz decay, the pair invariant mass is integrated rather than fixed at $m_V$. The factor $1/s_\chi$ originates from the virtual photon and pair phase space, while $(1-s_\chi/m_P^2)^3$ combines the photon momentum and pseudoscalar transition structure. The transition form factor is therefore a physical function, not an arbitrary detector efficiency. Equation~\eqref{eq:dalitz} can be tested numerically by setting the mCP charge and mass equal to those of an ordinary lepton and comparing with the corresponding electromagnetic decay treatment.

\subsection{Plasma excitations and the on-shell limit}
In an isotropic plasma, the photon polarization tensor can be decomposed into transverse and longitudinal projectors, with scalar functions $\Pi_T$ and $\Pi_L$. Propagating modes satisfy the corresponding dispersion equations. Their residues account for the fact that an in-medium excitation is not a vacuum photon with unchanged normalization.

For a narrow transverse mode, the available invariant mass is $K^2=\omega^2-k^2$. In its rest frame, a massive vector of mass $\sqrt{K^2}$ decays to a Dirac pair with width proportional to $\alpha\eps^2\sqrt{K^2}(1+2m^2/K^2)\sqrt{1-4m^2/K^2}/3$. Converting to the plasma frame gives a time-dilation factor $\sqrt{K^2}/\omega$, and the residue yields eq.~\eqref{eq:plasmonwidth}.

This derivation explains the threshold and dimensions, but does not justify applying the same residue to a longitudinal mode. A full spectral-function calculation consistently includes dispersion, damping, and off-shell contributions. The modern stellar and freeze-in literature provides examples of why this refinement matters \cite{a2309.06465,a1902.08623,a2604.02419}.

\subsection{A solvable freeze-in teaching example}
Consider an equilibrium parent $A$ of mass $M$, internal degeneracy $g_A$, and rest-frame width $\Gamma_A$, producing $N_\chi$ dark particles per decay. Assume Maxwell-Boltzmann statistics, radiation domination, constant $g_*,g_{*s}$, negligible inverse reactions, and no additional sources. This is a generic decay example, not a claim that a vacuum photon decays in the minimal mCP model.

The equilibrium density and thermally averaged decay rate give
\begin{equation}
 \gamma_A=n_A^{\rm eq}\Gamma_A\frac{K_1(M/T)}{K_2(M/T)}
 =\frac{g_AM^2T\Gamma_A}{2\pi^2}K_1(M/T).
\end{equation}
For $x=M/T$,
\begin{equation}
 \frac{\dd Y}{\dd x}
 =\frac{45N_\chi g_A\Gamma_AM_{\rm Pl}}
 {4\pi^4(1.66)g_{*s}\sqrt{g_*}M^2}\,x^3K_1(x).\label{eq:decayfreezein}
\end{equation}
The integral identity
\begin{equation}
 \int_0^\infty x^\mu K_\nu(x)\dd x
 =2^{\mu-1}\Gamma\left(\frac{1+\mu+\nu}{2}\right)
 \Gamma\left(\frac{1+\mu-\nu}{2}\right)
\end{equation}
under its convergence conditions gives $\int x^3K_1(x)\dd x=3\pi/2$. The total yield is finite and concentrated around the epoch when the parent becomes nonrelativistic. This is a useful unit test for a numerical Boltzmann solver before adding more complicated scattering and plasma sources.

\originalfig{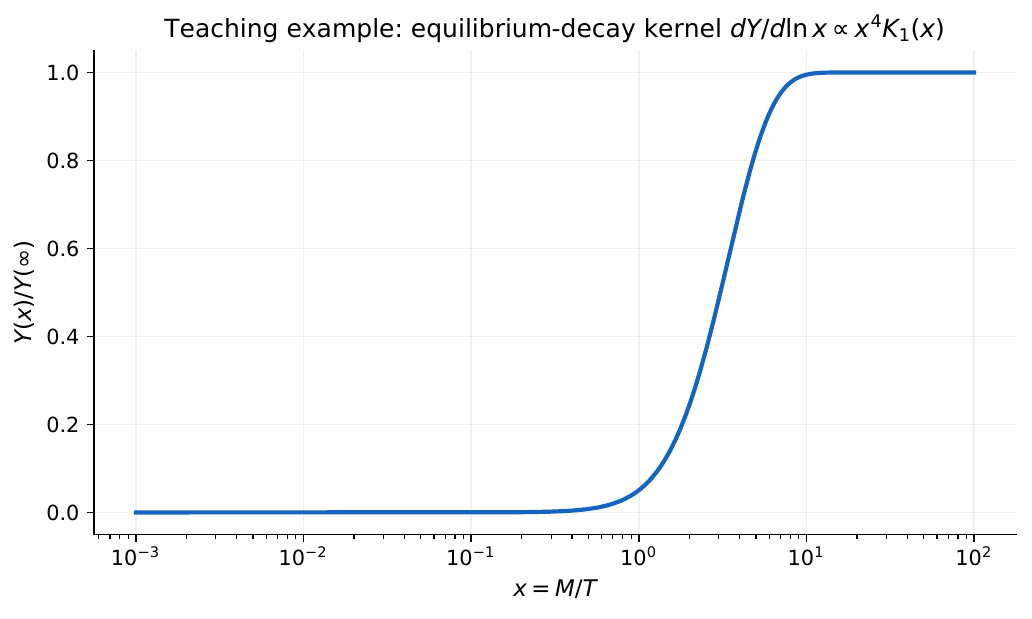}{0.92}{Original normalized yield for the equilibrium-decay example in eq.~\eqref{eq:decayfreezein}. The logarithmic-temperature kernel is $\dd Y/\dd\ln x\propto x^4K_1(x)$. It is a solver benchmark for a specified parent decay, not a calculated relic curve for minimal millicharged dark matter.}{freezeinkernel}

\subsection{Entropy ratios and a dark-radiation example}
For a decoupled relativistic species, comoving entropy conservation implies $g_{*s}T^3a^3=$ constant within each separately equilibrated sector. If a dark photon decouples at a visible temperature where $g_{*s}=g_{*s,d}$ and no later hidden entropy release occurs, then relative to neutrinos after their decoupling,
\begin{equation}
 \frac{T_D}{T_\nu}=\left(\frac{10.75}{g_{*s,d}}\right)^{1/3}.
\end{equation}
The number 10.75 is the usual relativistic entropy count near neutrino decoupling in the simplified standard treatment. For $g_{*s,d}=106.75$, a dark photon gives
\begin{equation}
 \Delta\Neff=\frac87\left(\frac{10.75}{106.75}\right)^{4/3}\simeq0.054.
\end{equation}
This small value does not follow merely from calling the particle hidden. It follows from early decoupling and subsequent visible-sector heating. If hidden charged particles later annihilate into the dark photon, its temperature increases and the example changes. A cosmological constraint must track that entropy transfer rather than reuse the number 0.054 indiscriminately.

\subsection{Capture-annihilation equilibrium}
Set evaporation to zero in eq.~\eqref{eq:capture}, take constant $C,C_A$, and assume $N(0)=0$. Separating variables,
\begin{equation}
 \int_0^{N(t)}\frac{\dd N'}{C-C_A N'^2}=t.
\end{equation}
The integral is $\operatorname{arctanh}(N\sqrt{C_A/C})/\sqrt{CC_A}$, giving eq.~\eqref{eq:equilibrium}. The equilibration time is $\tau=(CC_A)^{-1/2}$. At $t\ll\tau$, $N\simeq Ct$ and $\Gamma_{\rm ann}\simeq C_A C^2t^2/2$; at $t\gg\tau$, annihilation consumes the captured population at rate $C/2$.

These two regimes have different dependence on the dark-matter fraction because capture is usually proportional to the incident density. A neutrino constraint can therefore scale differently with fraction depending on whether equilibrium is reached. Assuming equilibrium at arbitrarily small fraction may be inconsistent. Time-dependent capture or significant evaporation requires solving the full evolution rather than substituting into the saturated formula.

\subsection{Deflection in a controlled electric field}
A particle with longitudinal momentum $p$, speed $v$, and small transverse force $qE$ spends time $L/v$ in a field region of length $L$. Its transverse momentum change is $\Delta p_\perp=qEL/v$, giving
\begin{equation}
 \theta\simeq\frac{qEL}{pv},\qquad
 \Delta x\simeq\frac{qEL^2}{2pv}.\label{eq:deflection}
\end{equation}
After an additional drift distance $D$, the displacement grows by approximately $D\theta$. These formulas assume small bending, negligible energy change from transverse motion, and a uniform static field. A velocity distribution produces a distribution of displacements, and a modulated field produces a frequency-dependent response.

For a slow population, the $1/(pv)$ dependence can enhance deflection, but thermal diffusion and screening may also become important. A collective current calculation must integrate over the phase-space distribution and solve for the fields consistently. The single-particle result is a useful limit of that calculation, not a substitute for it.

\section{Worked examples for a first calculation}\label{app:worked}
\subsection{Example 1: a charge and a mixing parameter}
Suppose a massless hidden $U(1)$ has $g_D=0.1$ and low-energy kinetic mixing $\kappa=10^{-5}$. Taking $e=\sqrt{4\pi\alpha}\simeq0.303$, eq.~\eqref{eq:epskappa} gives $|\eps|\simeq3.3\times10^{-6}$ at leading order. The correction from canonical normalization is negligible for this small mixing.

Now hold $\eps$ fixed and increase $g_D$ by a factor of ten while decreasing $\kappa$ by the same factor. The leading electromagnetic pair-production and scattering rates stay unchanged, but a dark annihilation rate proportional to $\alpha_D^2\propto g_D^4$ increases by four orders of magnitude. The two theories can therefore look identical in a simple beam experiment and radically different cosmologically.

\subsection{Example 2: collider pair production before acceptance}
Consider a photon-mediated $e^+e^-$ collision at $\sqrt{s}=10\GeV$, with $m_\chi=1\GeV$ and $|\eps|=10^{-3}$. Using a fixed $\alpha=1/137.036$ for this illustration, eq.~\eqref{eq:diracpair} gives
\begin{equation}
 \sigma\simeq0.868\,\mathrm{fb}.
\end{equation}
An integrated luminosity of $1\,\mathrm{ab}^{-1}=1000\,\mathrm{fb}^{-1}$ would then produce approximately 868 pairs in this idealized channel before acceptance and selection.

This is not a monophoton event count. Requiring an observed radiated photon introduces an additional emission probability and changes the available pair invariant mass. It is also not the number seen by a small scintillator detector; geometrical acceptance and interaction probability remain to be applied. Running of $\alpha$, radiative corrections, beam effects, and additional channels would be included in a precision prediction.

If the charge is reduced to $10^{-4}$, the elementary pair count decreases by a factor of 100. A downstream single-scatter search would lose another factor of 100 in the thin-target limit. This simple exercise explains why a large invisible production yield can correspond to a very small number of detected events.

\subsection{Example 3: a one-meter water target}
Take an incident Dirac particle with total energy $E=1\GeV$, mass $10\MeV$, and $|\eps|=10^{-3}$. For a free electron, eq.~\eqref{eq:tmax} gives $T_{\max}\simeq910.6\MeV$. Integrating the exact scattering formula above $T_{\min}=1\MeV$ gives
\begin{equation}
 \sigma(T>1\MeV)\simeq2.53\times10^{-31}\,\mathrm{cm}^2.
\end{equation}
The leading soft-recoil approximation with an infinite upper endpoint gives $2.55\times10^{-31}\,\mathrm{cm}^2$, agreeing at the percent level for these selected kinematics. It would be less accurate for a threshold close to $T_{\max}$.

Water has approximately $3.34\times10^{23}$ electrons per cubic centimetre. A one-metre path therefore has optical depth
\begin{equation}
 \tau=n_eL\sigma\simeq8.45\times10^{-6}.
\end{equation}
The probability for at least one above-threshold recoil is about $8.45\times10^{-6}$; the double-hit probability is approximately $\tau^2/2\simeq3.57\times10^{-11}$. These are interaction probabilities before reconstruction and cuts. They do not represent a forecast for a named water detector.

At a MeV threshold, a free-electron treatment is much more defensible than at an eV threshold. Lowering the threshold by a thousand would formally increase the simple integrated cross section by about a thousand, but at that point atomic and detector response must be revisited. One should not carry the approximation into a new regime solely because the algebra is simple.

\originalfig{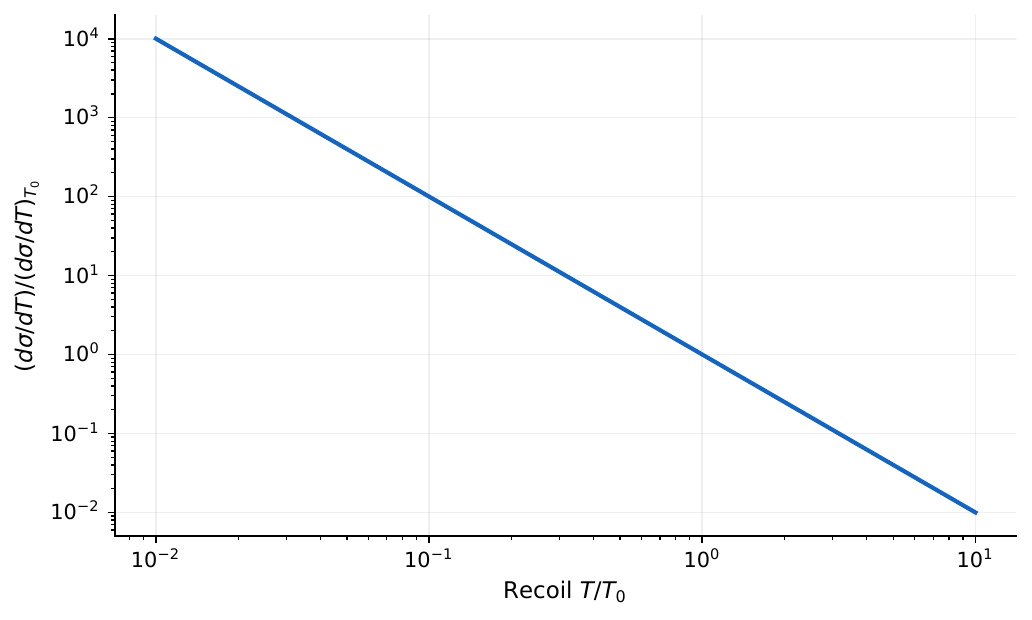}{0.88}{Original normalized soft-recoil spectrum $\dd\sigma/\dd T\propto T^{-2}$. The arbitrary reference energy $T_0$ makes the power law explicit. Atomic binding, screening, the upper endpoint, and detector response are deliberately absent.}{recoilspectrum}

\subsection{Example 4: the same mass in a beam and in the halo}
For nonrelativistic scattering on a free electron, a $1\MeV$ mCP at speed $10^{-3}c$ has a maximum recoil of only about $0.45\eV$. Even a much heavier projectile approaches the limiting maximum $2m_ev^2\simeq1.02\eV$ at that speed. Bound-electron momentum and collective response can relax the stationary-electron endpoint, making electron ionization possible for projectiles with sufficient total kinetic energy. They cannot supply energy absent from the initial state: the $1\MeV$ projectile in this example carries only about $0.5\eV$, insufficient for ordinary silicon band-gap excitation. This distinction shows why both the available kinetic energy and the material response are needed in sub-GeV halo searches.

The same rest mass in a relativistic beam can produce much larger recoils. The incident energy supplies the energy transfer; the rest mass controls thresholds and phase space. Calling both particles ``MeV dark matter'' does not determine their signatures. An atmospheric or accelerator flux can be visible in a detector whose conventional halo threshold would exclude sensitivity to the same rest mass.

\originalfig{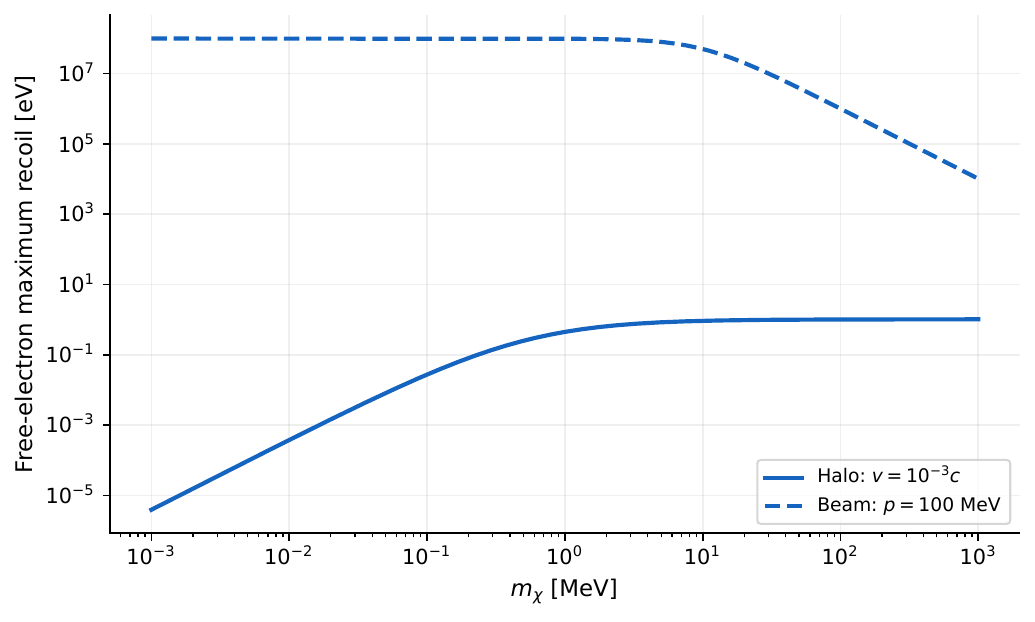}{0.92}{Original free-electron kinematic endpoints for a halo speed $10^{-3}c$ and for a beam momentum of 100 MeV. The target electron is initially stationary. Bound-electron and material effects are not included.}{endpoints}

\subsection{Example 5: four-layer scintillator response}
Assume a toy detector whose mean detected light per layer is $\mu_{\rm pe}=10^5\eps^2$ for a relativistic through-going particle. At $|\eps|=10^{-3}$, $\mu_{\rm pe}=0.1$, so requiring at least one photoelectron in each of four independent layers gives
\begin{equation}
 P_4=(1-e^{-0.1})^4\simeq8.20\times10^{-5}.
\end{equation}
At twice the charge, $\mu_{\rm pe}=0.4$ and $P_4\simeq0.0118$. Including the factor of four in production, the signal increases by approximately 576. In the extreme small-mean limit, the $\eps^{10}$ scaling would predict a factor of $2^{10}=1024$; the difference is the beginning of saturation.

This example is not a calibration of milliQan, MAPP, or FORMOSA. The chosen light yield is illustrative. Its purpose is to demonstrate that a charge-power estimate can fail quantitatively even when every individual ingredient sounds reasonable. Measured response and the actual layer-by-layer geometry should replace the toy model in a real projection.

\subsection{Example 6: one hit, two hits, or three?}
Let $\tau$ be the mean number of detectable scatters along a path. The probabilities are
\begin{align}
 P_{\geq1}&=1-e^{-\tau},\\
 P_{\geq2}&=1-e^{-\tau}(1+\tau),\\
 P_{\geq3}&=1-e^{-\tau}(1+\tau+\tau^2/2).
\end{align}
At small optical depth, these approach $\tau$, $\tau^2/2$, and $\tau^3/6$. At large optical depth, all approach one. Requiring exactly one scatter would instead use $\tau e^{-\tau}$, which decreases when many scatters become likely.

The correct choice depends on the readout. Two scatters separated by less than the spatial or temporal resolution may be merged. A long scintillator bar may integrate many small deposits into one pulse. An event with more scatters than the selection allows can be rejected. Thus the optical depth in this exercise should count resolvable above-threshold interactions, not every microscopic Coulomb encounter.

\originalfig{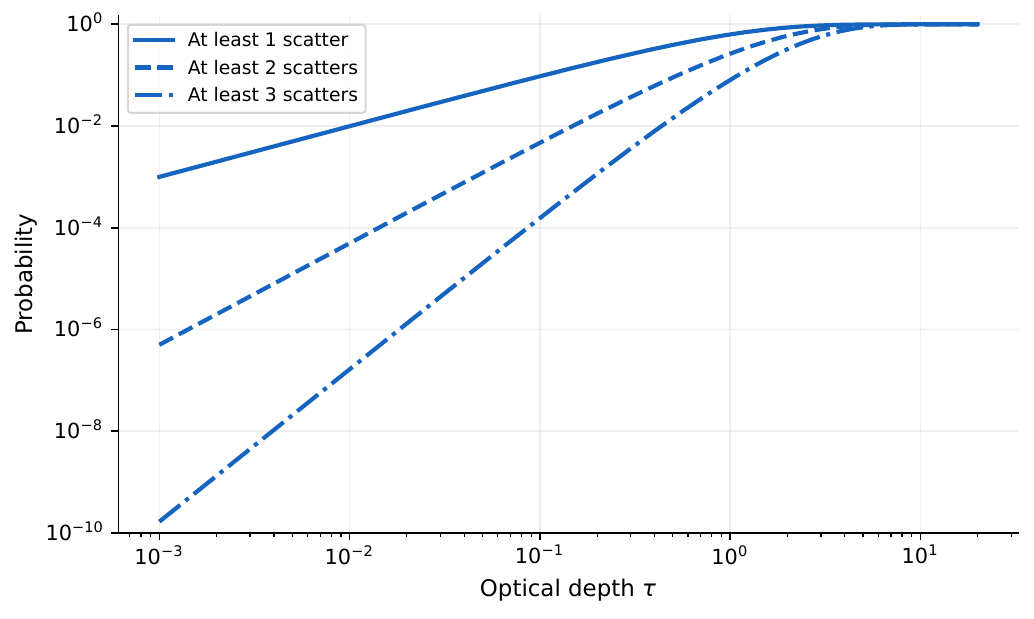}{0.9}{Original Poisson probabilities for at least one, two, and three resolvable scatters. Constant energy, independent interactions, and an unchanging path are assumed. Real multiple-scatter analyses also require spatial and temporal reconstruction.}{scattercounts}

\subsection{Example 7: converting to the electron reference cross section}
For $m_\chi=10\MeV$ and $|\eps|=10^{-12}$, eq.~\eqref{eq:barsigma} gives
\begin{equation}
 \bar\sigma_e\simeq1.27\times10^{-39}\,\mathrm{cm}^2,
\end{equation}
using the reference momentum $Q_0=\alpha m_e$. This is a conventionally normalized free interaction strength. To predict electron counts in silicon, one still needs the halo distribution, density, crystal response, and detector efficiency.

If a published curve assumed all dark matter and the charged species instead contributes a fraction $10^{-4}$ with the same local distribution, the thin-target event rate at fixed charge is reduced by $10^{-4}$. Recovering the same event count would require a charge larger by a factor of 100. That rescaling is conditional: increasing charge by that much may change terrestrial stopping, invalidating the unchanged-distribution assumption.

A massive mediator also changes the momentum dependence. Matching it to the same $\bar\sigma_e$ at $Q_0$ does not make the spectra identical at other momenta. The reference cross section and the interaction form factor must therefore be reported together.

\subsection{Example 8: a relic yield is not a charge}
Suppose a $10\MeV$ particle accounts for $\Omega_\chi h^2=0.12$. Equation~\eqref{eq:omegaY} requires a total particle-plus-antiparticle yield of approximately
\begin{equation}
 Y_\infty=4.38\times10^{-8}.
\end{equation}
This number says nothing by itself about $\eps$. A freeze-out calculation, a freeze-in calculation, an asymmetric production mechanism, or a late decay can all reach that yield with different interactions.

If only one percent of the dark matter is assigned to this species, the target yield is one hundred times smaller. In a simple freeze-in regime with $Y\propto\eps^2$, the charge needed to produce it decreases by a factor of ten. In a simple freeze-out regime with $Y\propto1/\eps^2$, it increases by a factor of ten. The opposite trends arise because the coupling creates the population in one case and destroys it in the other. Neither scaling is universal near thresholds or when dark annihilation dominates.

\subsection{Example 9: a small dark-radiation contribution}
A massless dark photon decoupling while $g_{*s}=106.75$, with no later hidden entropy release, gives $\Delta\Neff\simeq0.0535$ in the instantaneous-decoupling example of appendix~\ref{app:derivations}. If a Dirac mCP later annihilates into that dark photon while the sector remains decoupled, the dark temperature changes and the same number no longer applies.

This example is useful when reading plots with a ``$\Neff$'' shaded region. The shading must refer to a definite hidden particle content and thermal contact history. A direct-charge model without a dark photon and a kinetic-mixing model with one may share laboratory production but not this radiation prediction.

\subsection{Example 10: a supernova flight time}
A particle with $m=0.1\MeV$ and $E=10\MeV$ has $1-v\simeq5\times10^{-5}$. Across 10 kpc, this small speed difference accumulates to approximately 1.63 years relative to light. A mass ten times smaller reduces the leading delay by a factor of 100, to approximately six days. A factor-of-two energy increase reduces it by a factor of four.

A detector should therefore search in an energy-dependent time window if such a straight-line source model applies. A broad spectrum does not arrive as a single delayed pulse. Magnetic deflection can lengthen the path, and scattering can further change both energy and direction. The numerical result is an instructive kinematic scale, not proof that an astrophysical charged flux reaches Earth ballistically.

\subsection{Example 11: laboratory magnetic bending}
For $p_\perp=1\GeV$, $|\eps|=10^{-3}$, and $B=1\mathrm T$, eq.~\eqref{eq:larmor} gives $r_L\simeq3.34\,\mathrm{km}$. Over a 5 m field region, the angular deflection is approximately $L/r_L\simeq1.5\times10^{-3}$ radians. Whether that matters depends on the subsequent drift distance and detector width.

The calculation should use transverse momentum relative to the magnetic field, not necessarily transverse momentum relative to the beam. A field map can bend opposite charge signs in opposite directions, changing the acceptance of a pair. If a detector lies very far downstream, a small angular change near production can produce a substantial displacement. Ignoring fields because the charge is called milli is not a quantitative argument.

\subsection{Example 12: binding and thermal escape}
At a fixed reduced mass of $1\GeV$, the unscreened hydrogenic binding energy scales as $Z^2\eps^2$. For a proton-like $Z=1$ source and $|\eps|=10^{-4}$, the estimate is about $2.7\times10^{-4}\eV$, well below room-temperature $k_BT\simeq0.0259\eV$. A larger nuclear charge increases the idealized binding, but atomic screening and finite-size effects must then be examined.

\originalfig{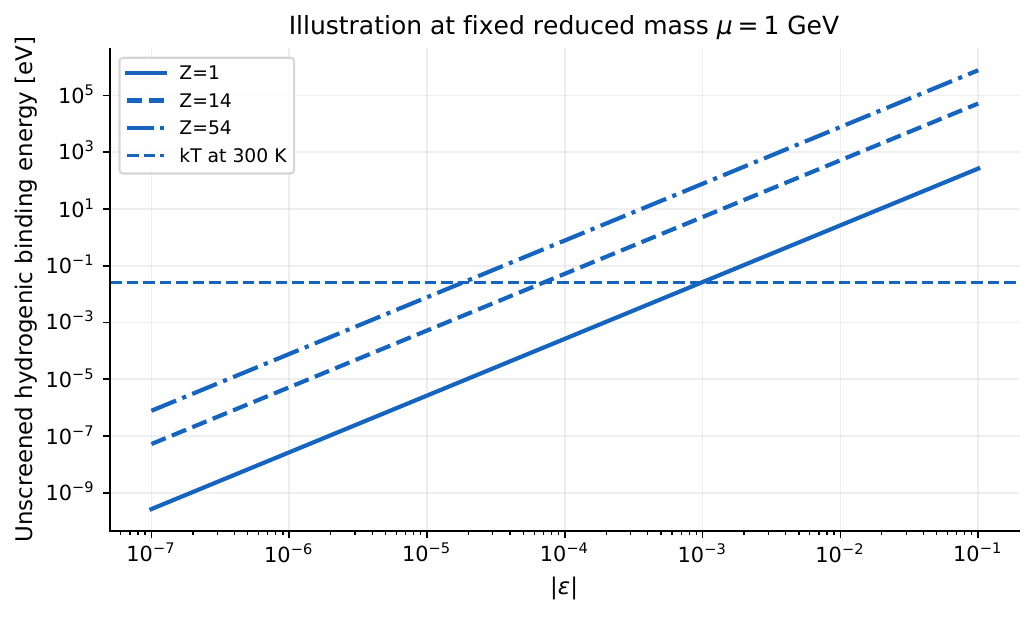}{0.92}{Original unscreened hydrogenic binding estimates at fixed reduced mass $1$ GeV. The dashed blue line marks $k_BT$ at 300 K. This comparison is not a calculation of binding in neutral terrestrial matter: screening, electronic structure, charge sign, and finite nuclear size are omitted.}{binding}

The relevant reduced mass is $m_\chi m_N/(m_\chi+m_N)$, so it changes with both species. Using $m_\chi$ in its place overestimates the binding when the mCP is much heavier than the nucleus. Comparing binding energy with temperature is only a first diagnostic; ionization and capture rates determine whether equilibrium is reached.

\subsection{Example 13: the electric-field scale for pair creation}
Take $E=10\,\mathrm{MV/m}$ and $|\eps|=10^{-8}$. Using the electron critical field to convert units, $eE=m_e^2E/E_{c,e}$, the mass at which the leading Schwinger exponent equals one is
\begin{equation}
 m_\chi=\sqrt{\frac{|\eps|eE}{\pi}}\simeq7.9\times10^{-5}\eV.
\end{equation}
This is a very small mass despite the large laboratory field. It illustrates why cavity Schwinger experiments target an entirely different regime from GeV collider searches.

An exponent of one does not establish an observable event rate. The prefactor, field volume and duration, finite formation length, current transport, detector sensitivity, and background leakage remain necessary. A stronger field changes both the exponential and the prefactor, while a larger volume changes only the latter in the local homogeneous approximation.

\subsection{Example 14: changing the confidence convention}
With zero observed events and exactly zero background, the simple Poisson upper means are 2.303 at 90\% and 2.996 at 95\%. If signal scales as $\eps^4$, their charge boundaries differ by
\begin{equation}
 \left(\frac{2.996}{2.303}\right)^{1/4}\simeq1.068.
\end{equation}
This modest difference should still be labeled correctly. For nonzero data or background, the conversion is not fixed by this ratio. A profile likelihood, nuisance constraints, and the chosen test construction determine it.

Likewise, improving a production normalization by a factor of two improves a fourth-power charge boundary by only $2^{1/4}\simeq1.19$. A claimed order-of-magnitude improvement in charge therefore requires a much larger rate improvement or a change in strategy. Charge reach is a compressed summary of a highly nonlinear detection problem.


\end{document}